\pdfoutput=1
\documentclass{llncs}
\def\IncludeSupplement{}
\usepackage[T1]{fontenc}
\usepackage{amsmath,amssymb,booktabs,array,graphicx}
\usepackage{algorithm,algpseudocode,tikz}
\usepackage{url}
\usepackage{hyperref}

\newcommand{\F}{\mathbb F}
\newcommand{\E}{\mathbb E}
\newcommand{\Var}{\operatorname{Var}}
\newcommand{\Cov}{\operatorname{Cov}}
\newcommand{\wt}{\operatorname{wt}}
\newcommand{\supp}{\operatorname{supp}}
\newcommand{\one}{\mathbf{1}}

\newcommand{\Sblk}{S_{\mathrm{blk}}}
\newcommand{\Stot}{S_{\mathrm{tot}}}
\newcommand{\Sden}{S_{\mathrm{den}}}

\newcommand{\suppnote}[1]{\ifdefined\IncludeSupplement\space#1\fi}
\hypersetup{hidelinks,
pdftitle={Beyond the Error Weight: Sequential Monte Carlo Lower Bounds on HQC's Decoding Failure Rate},
pdfauthor={Yunfan Zhang, Weijun Fang}}
\newcommand{\WkOneBestLogLB}{\(-109.28\)}
\newcommand{\WkOneBestLower}{\(2^{-109.28}\)}

\newcommand{\WkOneBaseBestLower}{\(2^{-123.75}\)}

\newcommand{\WrOneBestLogLB}{\(-110.50\)}
\newcommand{\WrOneBestLower}{\(2^{-110.50}\)}

\newcommand{\WrOneBaseBestLower}{\(2^{-117.68}\)}

\newcommand{\KeyOneSblkMean}{86.29}
\newcommand{\KeyOneSblkMax}{109.74}
\newcommand{\KeyOneStotMean}{2981.38}
\newcommand{\KeyOneStotSd}{10.51}
\newcommand{\KeyOneStotMax}{3052.72}
\newcommand{\PermOneRelPlain}{\(2.96\%\)}
\newcommand{\PermOneRelFixed}{\(0.089\%\)}
\newcommand{\WkThreeBestLogLB}{\(-169.54\)}
\newcommand{\WkThreeBestLower}{\(2^{-169.54}\)}

\newcommand{\WkThreeBaseBestLower}{\(2^{-189.49}\)}

\newcommand{\WrThreeBestLogLB}{\(-169.55\)}
\newcommand{\WrThreeBestLower}{\(2^{-169.55}\)}

\newcommand{\WrThreeBaseBestLower}{\(2^{-190.92}\)}

\newcommand{\KeyThreeSblkMean}{147.53}
\newcommand{\KeyThreeSblkMax}{174.26}

\newcommand{\PermThreeRelPlain}{\(2.26\%\)}
\newcommand{\PermThreeRelFixed}{\(0.051\%\)}
\newcommand{\WkFiveBestLogLB}{\(-235.94\)}
\newcommand{\WkFiveBestLower}{\(2^{-235.94}\)}

\newcommand{\WkFiveBaseBestLower}{\(2^{-258.48}\)}

\newcommand{\WrFiveBestLogLB}{\(-235.08\)}
\newcommand{\WrFiveBestLower}{\(2^{-235.08}\)}

\newcommand{\WrFiveBaseBestLower}{\(2^{-253.78}\)}

\newcommand{\KeyFiveSblkMean}{149.69}
\newcommand{\KeyFiveSblkMax}{168.55}

\newcommand{\PermFiveRelPlain}{\(1.58\%\)}
\newcommand{\PermFiveRelFixed}{\(0.034\%\)}
\newcommand{\PermPairedMinDrop}{\(17.0\)}
\newcommand{\PermPairedMaxDrop}{\(28.1\)}
\newcommand{\PermPairedWeakRhoDropOne}{\(21.9\)}
\newcommand{\PermPairedWeakRhoDropThree}{\(30.4\)}
\newcommand{\PermPairedWeakRhoDropFive}{\(23.5\)}

\begin{document}
\title{Beyond the Error Weight:\\Sequential Monte Carlo Lower Bounds\\on HQC's Decoding Failure Rate}
\titlerunning{Beyond the Error Weight: SMC Lower Bounds on HQC's DFR}
\author{Yunfan Zhang \and Weijun Fang}
\authorrunning{Zhang and Fang}
\institute{School of Cyber Science and Technology, Shandong University, Qingdao 266237, China\\
\email{yunfanzhang@mail.sdu.edu.cn}, \email{fwj@sdu.edu.cn}}
\maketitle
\thispagestyle{plain}
\begin{abstract}
At the target decoding failure rates (DFRs) of \(2^{-127}\), \(2^{-192}\), and
\(2^{-256}\) for Hamming Quasi-Cyclic (HQC, v5.1), direct Monte Carlo
simulation cannot observe a failure. We develop a sequential Monte Carlo (SMC)
method on finite fixed-weight spaces that guides particles through increasing
decoder-margin thresholds, tests terminal failures with the reference decoder
on fresh uniform messages, and converts independent runs into one-sided lower
confidence bounds via a grouped product Markov inequality. Joint SMC over all
five sparse vectors certifies simultaneous \(99\%\) overall DFR lower bounds of
\(2^{-121.38}\), \(2^{-172.72}\), and \(2^{-229.48}\) for HQC-1, HQC-3, and
HQC-5, exceeding the targets by \(5.62\), \(19.28\), and \(26.52\) bits.

To explain why failure rates vary sharply beyond total error weight, we derive
the exact conditional block-weight mean vector and covariance matrix
\(\Sigma\) for fixed keys and fixed encryption randomness. Across \(384\)
uniform draws, the largest single-block variance \(\Sblk=\max_i\Sigma_{ii}\)
ranks conditional DFRs with Spearman correlations \(0.904\)--\(0.965\), versus
\(-0.083\)--\(0.258\) for total-weight variance. Screening \(10^8\) candidates
per set with \(\Sblk\) yields simultaneous \(99\%\) lower bounds reaching
\WkOneBestLower, \WkThreeBestLower, and \WkFiveBestLower\ for weak keys and
\WrOneBestLower, \WrThreeBestLower, and \WrFiveBestLower\ for weak ciphertexts
(\(16.5\)--\(22.5\) bits above the limits), beating same-pool
total-weight-variance and short-interval-density baselines. Finally, one fixed
public coordinate permutation per set preserves total error weight identically
yet collapses \(\Sblk\) dispersion, suppresses these weak instances, and lowers
overall DFR point estimates to \(2^{-130.90}\), \(2^{-198.49}\), and
\(2^{-262.02}\) at \(5\)--\(9\%\) key-encapsulation (KEM) and \(8\)--\(16\%\)
public-key encryption (PKE) overhead; certifying an upper bound remains open.
\end{abstract}

\section{Introduction}\label{sec:intro}

Hamming Quasi-Cyclic (HQC) is a code-based public-key encryption (PKE) and key-encapsulation mechanism (KEM) selected by the U.S.\ National Institute of Standards and Technology (NIST) for standardization~\cite{OriginalHQC2018,HQCCodes2024,NIST2025}. Unlike zero-error schemes such as Classic McEliece, HQC has a nonzero decoding failure rate (DFR). Decryption failures enter security reductions for Fujisaki--Okamoto (FO) transforms~\cite{FO1999,HHK2017} and enable reaction and failure attacks that recover secret-key information~\cite{GJS2016,GuoJohansson2020}. Throughout this paper, HQC refers to the v5.1 specification~\cite{HQC51} and its official v5.1.0 reference implementation~\cite{HQCref}; its three parameter sets HQC-1, HQC-3, and HQC-5 target failure rates below \(2^{-127}\), \(2^{-192}\), and \(2^{-256}\), respectively~\cite[Table~8]{HQC51}.

At these probabilities, direct Monte Carlo simulation cannot distinguish a compliant scheme from a broken one: even \(2^{64}\) independent trials produce zero failures with overwhelming probability whether the true DFR is \(2^{-127}\) or \(2^{-121}\). Analytical models are therefore indispensable, yet HQC's residual noise \(\varepsilon = T(xr_2 + yr_1 + e)\)---where \(T\) truncates cyclic convolutions of sparse secret-key vectors \((x,y)\) and encryption vectors \((r_1,r_2,e)\)---does not have independent coordinates~\cite{Bombar2025,Baldi2025}. Refined models by Bitzer et al.~\cite{Bitzer2026} (adopted as Model~2 in the specification~\cite{HQC51}) and Annechini et al.~\cite{Annechini2026} track the distribution of the total error weight carefully, but map a given error weight to block failures assuming \emph{radial symmetry}---that all placements of errors of that weight are equally likely. Meanwhile, studies of key and ciphertext variation focus either on the scalar variance of the total error weight (Mesnard et al.~\cite{Mesnard2026} for weak keys) or on local short-interval density in \(r_2\) (Guo and Johansson~\cite{GuoJohansson2020} and Guan et al.~\cite{Guan2026} for failure-inducing ciphertexts).

\paragraph{Our approach.}
We study HQC directly at its target parameters with the official reference decoder~\cite{HQCref}. Adapting rare-event splitting and sequential Monte Carlo (SMC)~\cite{AuBeck2001,DelMoral2004,Cerou2012}---used in cryptography for Tardos traitor tracing~\cite{Furon2009} and continuous-noise fully homomorphic encryption correctness~\cite{Ballandras2026}---to finite fixed-weight spaces, we guide particles through fixed decoder-margin thresholds with exact swap kernels, test terminal failures with the real HQC decoder on fresh uniform messages, and obtain exact grouped Markov lower bounds without mixing-time or noise assumptions.

This methodology answers three questions (summarized in Table~\ref{tab:headline}):
\begin{enumerate}
\item \emph{Overall DFR.} Joint SMC over all five sparse vectors certifies simultaneous \(99\%\) overall lower bounds of \(2^{-121.38}\), \(2^{-172.72}\), and \(2^{-229.48}\) for HQC-1/3/5, exceeding the specification limits by \(5.62\), \(19.28\), and \(26.52\) bits.
\item \emph{Block variance, weak keys, and weak ciphertexts.} We derive exact conditional block-weight means and covariances \((\eta,\Sigma)\) for both fixed keys \(K=(x,y)\) and fixed encryption tuples \(\rho=(r_1,r_2,e)\). Across \(384\) unscreened draws, the largest single-block variance \(\Sblk=\max_i\Sigma_{ii}\) ranks conditional DFRs with Spearman correlations \(0.904\)--\(0.965\), vs.\ \(-0.083\)--\(0.258\) for total-weight variance \(\Stot\). Evaluated from short-range autocorrelations, \(\Sblk\) screens \(10^8\) candidates per set in minutes and certifies weak keys and weak ciphertexts \(16.5\)--\(22.5\) bits above the limits, surpassing same-pool total-weight-variance~\cite{Mesnard2026} and short-interval-density~\cite{GuoJohansson2020,Guan2026} baselines (Sections~\ref{sec:weak-keys}--\ref{sec:weak-rho} explain why HQC-5's \(10^8\)-pool bounds remain below its heavily skewed overall mean).
\item \emph{Coordinate permutations and cost.} Bitzer et al.~\cite[Remark~1]{Bitzer2026} noted that per-ciphertext coordinate permutations enforce radial symmetry, viewing radial symmetry as adequate without them. Permuting all decoded coordinates preserves the truncated error weight identically yet breaks intra-block clustering: fixed public permutations collapse \(\Sblk\) dispersion by \(33\)--\(47\times\), suppress weak keys and weak ciphertexts when re-evaluated under the permutation, and lower joint SMC point estimates by about \(10\), \(26\), and \(33\) bits at \(5\)--\(9\%\) KEM and \(8\)--\(16\%\) PKE overhead, isolating spatial clustering as a primary driver of Table~\ref{tab:headline} while leaving a DFR upper bound open.
\end{enumerate}

\begin{table}[tb]
\caption{Summary of HQC results (\(\log_2\) scale; less negative means more failures). Lower-bound (LB) columns use three separate simultaneous \(99\%\) families: overall joint SMC, \(48\) screened keys (Section~\ref{sec:weak-keys}), and \(48\) screened encryption tuples (Section~\ref{sec:weak-rho}). Weak-key and weak-ciphertext (ctxt) columns give strongest \(\Sblk\) bounds from \(10^8\) candidates; last column gives joint SMC point estimates under one fixed permutation.}
\label{tab:headline}
\centering\footnotesize\setlength{\tabcolsep}{4pt}
\begin{tabular}{@{}lrrrrrrr@{}}
\toprule
 & \multicolumn{2}{c}{Spec.~\cite{HQC51}} & \multicolumn{2}{c}{Overall (Joint SMC)} & \multicolumn{2}{c}{Strongest \(\Sblk\) LB} & Fixed perm.\\
\cmidrule(lr){2-3}\cmidrule(lr){4-5}\cmidrule(lr){6-7}\cmidrule(lr){8-8}
 & Limit & Model 2 & Mean & 99\% LB & Weak key & Weak ctxt & Mean\\
\midrule
HQC-1 & \(-127\) & \(-127.9\) & \(-120.95\) & \(-121.38\) & \WkOneBestLogLB & \WrOneBestLogLB & \(-130.90\)\\
HQC-3 & \(-192\) & \(-196.4\) & \(-172.51\) & \(-172.72\) & \WkThreeBestLogLB & \WrThreeBestLogLB & \(-198.49\)\\
HQC-5 & \(-256\) & \(-257.0\) & \(-228.88\) & \(-229.48\) & \WkFiveBestLogLB & \WrFiveBestLogLB & \(-262.02\)\\
\bottomrule
\end{tabular}
\end{table}

\paragraph{Note.}
This paper is a revision of a manuscript submitted to EUROCRYPT 2027 in September 2026. While preparing this version, we became aware of related work by Jang and Kwon~\cite{JangKwon2026}.

\paragraph{Organization.}
Section~\ref{sec:hqc} defines HQC decoding and the three failure probabilities; Section~\ref{sec:smc} develops finite-space SMC and our unified grouped lower bound; Section~\ref{sec:overall} establishes overall DFR bounds with direct Monte Carlo validation; Section~\ref{sec:moments} derives exact block moments and compares summaries on \(384\) unscreened draws; Sections~\ref{sec:weak-keys}--\ref{sec:weak-rho} formalize conditional bounds for selected instances and report weak-key and weak-ciphertext searches; Section~\ref{sec:permutations} evaluates permutations and costs; Section~\ref{sec:conclusion} concludes.

\section{HQC and the Failure Probabilities}\label{sec:hqc}

HQC protects a message with a public binary linear code inside a public-key encryption (PKE) scheme~\cite{OriginalHQC2018,HQCCodes2024,HQC51}. We review the algebraic residual error, the concatenated decoder, and the three failure probabilities studied in this paper.

\subsection{Residual error and block structure}\label{sec:residual}

Index a binary vector over the binary field \(\F_2\) of length \(n\) from \(0\) to \(n-1\). Its \emph{support} \(\supp(\cdot)\) is the set of coordinates equal to \(1\), its Hamming weight \(\wt(\cdot)\) is the size of its support, and the Hamming distance between two vectors is \(d(u,v)=\wt(u+v)\). Addition is bitwise exclusive-or; cyclic multiplication in \(\F_2[X]/(X^n-1)\) places a contribution at \(i+j\bmod n\) for each pair \((i,j)\) from the two supports, cancelling even multiplicities.

The secret key consists of two vectors \(K=(x,y)\), each of weight \(w\). Encryption draws three vectors \(\rho=(r_1,r_2,e)\), each of weight \(w_r\). Throughout this work, all five supports are drawn independently and uniformly among subsets of \(\{0,\ldots,n-1\}\) of their prescribed weights, and the \(k\)-byte message \(m\) is drawn independently and uniformly.

The concatenated encoder maps \(m\) to a codeword \(C(m)\in\F_2^{Bb}\), partitioned into \(B\) inner blocks of \(b\) bits. Write \(T:\F_2^n\to\F_2^{Bb}\) for truncation to the first \(Bb\) coordinates. Given public key \(\mathrm{pk}=(h,s_{\mathrm{pk}})\) with \(s_{\mathrm{pk}}=x+hy\), encryption forms \(u=r_1+hr_2\) and \(v=C(m)+T(s_{\mathrm{pk}}r_2+e)\). Decryption computes \(v+T(uy)\). Because the two copies of \(hyr_2\) cancel, the decoder receives
\begin{equation}
  C(m)+\varepsilon, \qquad
  \varepsilon = T(xr_2+yr_1+e),
  \label{eq:residual}
\end{equation}
where all products are taken over the full ring of length \(n\) prior to truncation~\cite[Sec.~3.6]{HQC51}. Block \(i\in\{0,\ldots,B-1\}\) of \(\varepsilon\) covers the contiguous coordinate subset
\[
  I_i = \{ib, ib+1, \ldots, (i+1)b-1\}\subseteq\{0,\ldots,Bb-1\}.
\]
The public vector \(h\) disappears from~\eqref{eq:residual}, so decoding depends solely on \((K,\rho,m)\).

\subsection{Concatenated decoding and message dependence in ties}\label{sec:code}

An outer Reed--Solomon (RS) code maps \(k\) message bytes to \(B\) bytes with minimum distance \(B-k+1\), so its bounded-distance decoder recovers the transmitted RS codeword whenever at most \(t=(B-k)/2\) inner byte decisions are wrong (Table~\ref{tab:params}). Consequently, message failure implies at least \(t+1\) incorrect inner block decisions.

\begin{table}[tb]
\caption{HQC parameters~\cite[Tables~6--8]{HQC51}: \(k\)-byte messages, \(B\) inner blocks of \(b\) bits in a length-\(n\) ring, weights \(w,w_r\), and outer Reed--Solomon (RS) decoding radius \(t=(B-k)/2\).}
\label{tab:params}
\centering\small
\begin{tabular}{@{}lrrrrrrr@{}}
\toprule
 & \(k\) & \(B\) & \(b\) & \(n\) & \(w\) & \(w_r\) & \(t\) \\
\midrule
HQC-1 & 16 & 46 & 384 & 17\,669 & 67 & 76 & 15\\
HQC-3 & 24 & 56 & 640 & 35\,851 & 101 & 114 & 16\\
HQC-5 & 32 & 90 & 640 & 57\,637 & 132 & 150 & 29\\
\bottomrule
\end{tabular}
\end{table}

Each byte is encoded separately by a duplicated first-order Reed--Muller (RM) code of block length \(b\in\{384,640\}\). Index the \(128\) truth-table rows \(z=(z_0,\ldots,z_6)\in\F_2^7\) with \(z_0\) least significant. A byte specifies \(a=(a_0,\ldots,a_6)\in\F_2^7\) and \(c\in\F_2\), defining the length-\(128\) column \(f(z)=(c+\sum_{\ell=0}^6 a_\ell z_\ell)\bmod 2\), repeated \(b/128\) times. The reference inner RM decoder implements exact minimum-distance decoding via a Walsh--Hadamard transform~\cite{HQCref}, finding the transform entry of largest magnitude (the \emph{peak}) over all linear functionals \(a\in\F_2^7\). Any two distinct RM codewords have Hamming distance \(b\) (complements) or \(b/2\) (distinct \(a\)). Hence if block \(i\) has fewer than \(b/4\) bit errors, every competing codeword is strictly farther from the received block and inner decoding cannot fail; at \(b/4\) bit errors, ties can arise.

Whether a tie fails depends on the transmitted byte. Consider flipping precisely the \(b/4\) bits with \(z_0=z_1=1\) in every copy. Under the reference generator-matrix bit convention~\cite{HQCref}, bytes \(0\), \(1\), and \(128\) encode \(0\), \(1+z_0\), and \(1\), respectively:
\[
\begin{array}{lcccc@{\qquad}l}
 (z_0,z_1) &00&01&10&11&\text{Reference inner decoder}\\
 \hline
 \text{Received if byte }0\text{ sent} &0&0&0&1&0\text{ (correct)}\\
 \text{Received if byte }1\text{ sent} &1&1&0&1&128\text{ (wrong)}
\end{array}
\]
Because the RM code is linear, adding any sent column \(f\) shifts the four nearest codewords to \(f+\{0,z_0,z_1,1+z_0+z_1\}\), which span all four values of \((a_0,a_1)\) while sharing \((a_2,\ldots,a_6)\). The reference decoder breaks ties by choosing the smallest index of this Walsh--Hadamard peak, \(\sum_{\ell=0}^6 2^\ell a_\ell\), selecting \(a_0=a_1=0\). Thus exactly \(2^6=64\) of the \(256\) bytes decode correctly under this error pattern, which we verified exhaustively on all three parameter sets. Because ties break asymmetrically across bytes---in particular, the all-zero message \(m=0\) is strictly favored because byte~\(0\) always wins the smallest-index tie-breaker---and the \(B\) bytes of \(C(m)\) are coupled by the outer RS code, whether a fixed error vector \(\varepsilon\) triggers a decoding failure depends on the full transmitted message \(m\), not on \(\varepsilon\) alone.

\subsection{Overall DFR, weak keys, and weak ciphertexts}\label{sec:probabilities}

Let \(\mathrm{Dec}\) denote the full reference concatenated decoder, and let \(F\) be the failure event \(\mathrm{Dec}(C(m)+\varepsilon)\ne m\). We study three failure probabilities over the same probability space:
\begin{equation}
  Q=\Pr(F),\qquad
  D_K(k_0)=\Pr(F\mid K=k_0),\qquad
  D_\rho(r)=\Pr(F\mid \rho=r).
  \label{eq:dfr}
\end{equation}
Both conditional probabilities still average over fresh uniform messages \(m\), and averaging over the fixed component recovers the overall DFR:
\begin{equation}
  Q = \E_K\bigl[D_K(K)\bigr] = \E_\rho\bigl[D_\rho(\rho)\bigr].
  \label{eq:tower}
\end{equation}

\paragraph{Average versus worst-case messages.}
HQC's PKE correctness definition~\cite[Def.~6.2.1]{HQC51} and Bitzer et al.~\cite{Bitzer2026} allow choosing the worst message per key. Writing \(q(k_0,m)=\Pr_\rho(F\mid K=k_0,m)\), we immediately have
\begin{align}
  Q &= \E_K\E_m[q(K,m)] \le \E_K\bigl[\max_m q(K,m)\bigr], \notag\\
  D_K(k_0) &= \E_m[q(k_0,m)] \le \max_m q(k_0,m).
  \label{eq:worst-msg}
\end{align}
Every lower confidence bound we establish for \(Q\) or \(D_K(k_0)\) therefore applies automatically to the corresponding worst-message PKE correctness error \(\delta_{\mathrm{PKE}}\) entering FO reductions~\cite{HHK2017}; moreover, in the random oracle model, \(Q\) equals the honest FO-KEM encapsulation failure rate.

\paragraph{Weak keys and weak ciphertexts.}
A \emph{weak key} \(k_0\) has \(D_K(k_0)\) far above the overall target, raising failure risk for a fixed long-term key. Symmetrically, we call an encryption tuple \(r=(r_1,r_2,e)\) with high \(D_\rho(r)\) a \emph{weak ciphertext} (failure-inducing encryption randomness), modeling an adversary who screens \(\rho\) offline under limited online queries~\cite{GuoJohansson2020,Guan2026} (in an FO-KEM, hashing binds the target public key \(\mathrm{pk}\), making offline screening of \((m,\mathrm{salt})\) with the public FO salt target-specific; our bounds certify single-query \(D_\rho(r)\), not full key-recovery cost). Weakness is thus an intrinsic property of the conditional DFR itself, distinct from any fast statistic later used to search for such instances.

\section{Sequential Monte Carlo and Lower Confidence Bounds}\label{sec:smc}

This section develops our finite-space SMC estimator and its confidence bound from elementary finite sums and Markov's inequality.

\subsection{A small example}\label{sec:sixbit}

Suppose we draw six independent fair bits and wish to estimate the probability \(1/64\) of obtaining \texttt{000000}. Direct Monte Carlo with eight strings expects only \(1/8\) hits and usually returns zero. Instead, we break the rare event into nested intermediate tests---called \emph{splitting}~\cite{AuBeck2001,Cerou2012}: first require the prefix \texttt{00} (probability \(1/4\)), then \texttt{0000} (conditional probability \(1/4\)), and finally \texttt{000000} (conditional probability \(1/4\)).

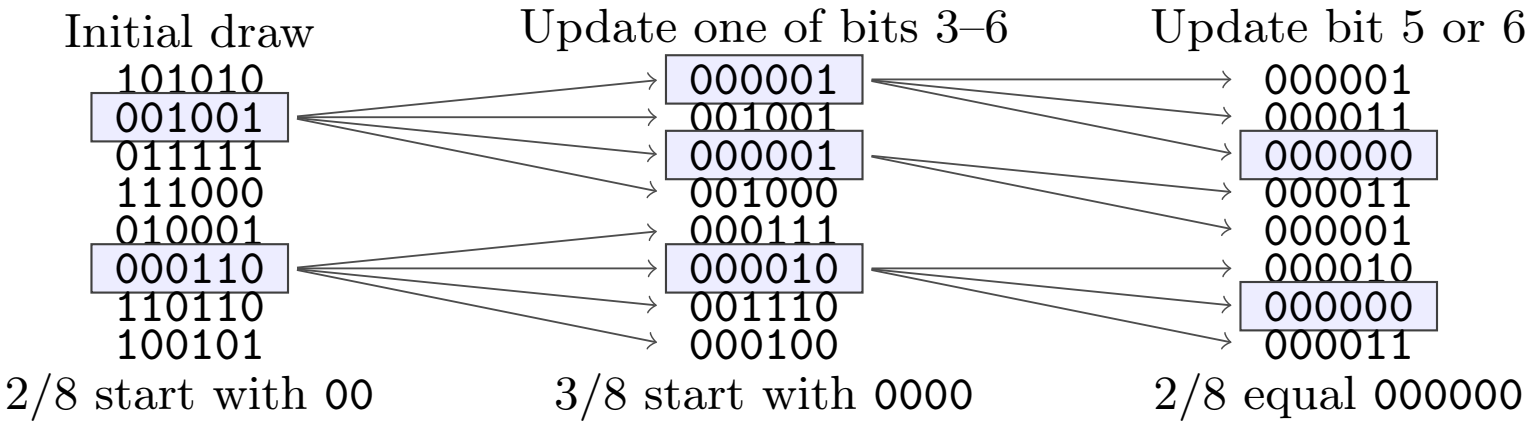
\begin{figure}[tb]
\centering
\begin{tikzpicture}[x=1cm,y=0.25cm,
  bit/.style={font=\footnotesize\ttfamily,inner sep=1pt,minimum width=13mm,minimum height=3.2mm},
  pass/.style={bit,draw=black!75,fill=blue!7,font=\footnotesize\ttfamily\bfseries},
  head/.style={font=\footnotesize,align=center},
  link/.style={->,draw=black!70,line width=0.35pt,shorten <=1.5pt,shorten >=1.5pt}]
\node[head] at (0,0) {Initial draw};
\node[head] at (3.8,0) {Update one of bits 3--6};
\node[head] at (7.6,0) {Update bit 5 or 6};
\foreach \r/\v/\style in {1/101010/bit,2/001001/pass,3/011111/bit,4/111000/bit,
  5/010001/bit,6/000110/pass,7/110110/bit,8/100101/bit}
  \node[\style] (a\r) at (0,-\r-0.3) {\v};
\foreach \r/\v/\style in {1/000001/pass,2/001001/bit,3/000001/pass,4/001000/bit,
  5/000111/bit,6/000010/pass,7/001110/bit,8/000100/bit}
  \node[\style] (b\r) at (3.8,-\r-0.3) {\v};
\foreach \r/\v/\style in {1/000001/bit,2/000011/bit,3/000000/pass,4/000011/bit,
  5/000001/bit,6/000010/bit,7/000000/pass,8/000011/bit}
  \node[\style] (c\r) at (7.6,-\r-0.3) {\v};
\foreach \u/\v in {2/1,2/2,2/3,2/4,6/5,6/6,6/7,6/8}
  \draw[link] (a\u.east) -- (b\v.west);
\foreach \u/\v in {1/1,1/2,1/3,3/4,3/5,6/6,6/7,6/8}
  \draw[link] (b\u.east) -- (c\v.west);
\node[head] at (0,-9.7) {\(2/8\) start with \texttt{00}};
\node[head] at (3.8,-9.7) {\(3/8\) start with \texttt{0000}};
\node[head] at (7.6,-9.7) {\(2/8\) equal \texttt{000000}};
\end{tikzpicture}
\caption{One six-bit SMC run with \(N=8\) particles. Boxed strings pass the current test; arrows trace resampled and updated copies. Multiplying the survival fractions by the final hit fraction yields \((2/8)(3/8)(2/8)=3/128\).}
\label{fig:six}
\end{figure}

Starting from \(N=8\) independent strings (\emph{particles}), suppose two begin with \texttt{00} (Figure~\ref{fig:six}). We record the survival fraction \(2/8\) and fill eight new slots by drawing uniformly with replacement from the two survivors (\emph{resampling}). Because copies share suffixes with their parents, we diversify each copy by choosing one of the last four bit positions uniformly and replacing it with a fresh fair coin flip (\emph{update}). Redrawing an unconstrained suffix bit preserves the uniform distribution conditional on starting with \texttt{00}; forcing that bit to zero would destroy this conditional law. Repeating at prefix \texttt{0000} (survival \(3/8\)) and testing the final string (fraction \(2/8\)) yields the estimate \((2/8)(3/8)(2/8)=3/128\), compared to the truth \(2/128\). A run may overshoot or return zero (if a level has no survivors); both must be retained to preserve unbiasedness.

Why split rather than use importance sampling? Importance sampling tilts the drawing law (e.g., drawing \(0\) with probability \(3/4\)) and reweights hits by likelihood ratios; in HQC, failures arise from diverse sparse patterns across \(B\) blocks, making an explicit tilted density with well-behaved likelihood ratios difficult to construct, whereas splitting uses a decoder progress score directly.

\subsection{General finite-space SMC and unbiasedness}\label{sec:unbiased}

Let \(\Omega\) be a finite state space with probability mass function \(\mu\). Given \(\xi\in\Omega\), a randomized terminal test returns \(Y\in\{0,1\}\) with success probability \(g(\xi)\in[0,1]\); we can execute the test without knowing \(g(\xi)\) analytically. Our target is \(p=\sum_{\xi\in\Omega}\mu(\xi)g(\xi)\).

Assign each state a real-valued \emph{score} \(\Phi(\xi)\) and fix an increasing sequence of \(J\) thresholds \(h_1<\cdots<h_J\), defining nested levels
\[
  A_j = \{\xi\in\Omega : \Phi(\xi)\ge h_j\}, \qquad
  \Omega = A_0 \supseteq A_1 \supseteq \cdots \supseteq A_J,
\]
such that \(g(\xi)=0\) outside \(A_J\). For each level \(j\in\{1,\ldots,J\}\), specify a Markov transition kernel \(M_j\) on \(A_j\) (each row sums to \(1\)) satisfying \emph{invariance} with respect to \(\mu\) restricted to \(A_j\):
\begin{equation}
  \sum_{\xi\in A_j}\mu(\xi)M_j(\xi,\xi') = \mu(\xi')
  \qquad (\xi'\in A_j).
  \label{eq:invariance}
\end{equation}
Whenever \(\mu(A_j)>0\), dividing by \(\mu(A_j)\) shows that \(M_j\) preserves the conditional law \(\mu_j(\xi)=\one_{A_j}(\xi)\mu(\xi)/\mu(A_j)\), where \(\one_{A_j}(\xi)\) (or \(\one\{\cdot\}\)) denotes the \(\{0,1\}\) indicator function. A sufficient check is \emph{detailed balance} (reversibility), \(\mu(\xi)M_j(\xi,\xi')=\mu(\xi')M_j(\xi',\xi)\) for all \(\xi,\xi'\in A_j\) (summing over \(\xi\in A_j\) yields~\eqref{eq:invariance}); composing several invariant kernels sequentially remains invariant even if the composition is not reversible.

\begin{algorithm}[tb]
\caption{Fixed-level SMC on a finite space \((\Omega,\mu)\) with \(N\ge 1\) particles}
\label{alg:smc}
\begin{algorithmic}[1]
\State Draw \(\xi_1^0,\ldots,\xi_N^0\) independently from \(\mu\); set \(W_0\gets 1\).
\For{\(j=1,\ldots,J\)}
  \State \(\mathcal{I}_j \gets \{i\in\{1,\ldots,N\} : \xi_i^{j-1}\in A_j\}\) \Comment{indices of survivors}
  \If{\(\mathcal{I}_j = \varnothing\)} \Return \(0\) \EndIf
  \State \(W_j \gets W_{j-1}\,|\mathcal{I}_j|/N\)
  \For{\(i=1,\ldots,N\), independently}
    \State Draw \(a\) uniformly from \(\mathcal{I}_j\) with replacement; apply \(M_j\) to \(\xi_a^{j-1}\) to obtain \(\xi_i^j\).
  \EndFor
\EndFor
\State Run the terminal test independently on each \(\xi_i^J\) to obtain \(Y_i\in\{0,1\}\).
\State \Return \(X = W_J\bigl(\sum_{i=1}^N Y_i\bigr)/N\).
\end{algorithmic}
\end{algorithm}

The thresholds \(h_1,\ldots,h_J\) and kernels \(M_1,\ldots,M_J\) must be fixed prior to running Algorithm~\ref{alg:smc}: choosing thresholds adaptively from the estimation particles themselves introduces dependence that breaks exact finite-sample unbiasedness. In practice we determine the schedule by an independent \emph{threshold-schedule calibration} run whose particles are discarded. Even though surviving particles within a single run share ancestors and are dependent across levels, the weighted empirical mass
\[
  Z_j(u) = \frac{W_j}{N}\sum_{i=1}^N \one\{\xi_i^j = u\} \qquad (u\in\Omega),
\]
defined as \(0\) after any extinction, satisfies an exact finite-particle unbiasedness identity~\cite{DelMoral2004,Cerou2012}.

\begin{theorem}[Unbiasedness on a finite space]\label{thm:smc}
Fix the levels \(A_1\supseteq\cdots\supseteq A_J\) and kernels \(M_1,\ldots,M_J\) of Algorithm~\ref{alg:smc}. Suppose each \(M_j\) satisfies~\eqref{eq:invariance} and \(g(\xi)=0\) for all \(\xi\notin A_J\). Then for every \(N\ge 1\) and \(0\le j\le J\),
\[
  \E[Z_j(u)] = \mu(u)\one_{A_j}(u) \qquad (u\in\Omega).
\]
In particular, the output \(X\) is nonnegative and satisfies \(\E[X]=p\).
\end{theorem}
\begin{proof}
At \(j=0\), \(Z_0(u)\) is the empirical fraction of \(N\) independent draws from \(\mu\) equal to \(u\), so \(\E[Z_0(u)]=\mu(u)\). For \(j\ge 1\), condition on the history \(\mathcal{F}_{j-1}\) through level \(j-1\) and let \(C=|\mathcal{I}_j|\). For \(u\in A_j\), if \(C>0\), each of the \(N\) resampled slots chooses uniformly among \(\mathcal{I}_j\) and transitions via \(M_j\), giving
\[
  \E[Z_j(u)\mid\mathcal{F}_{j-1}]
  = W_{j-1}\frac{C}{N}\cdot\frac{1}{C}\sum_{i\in \mathcal{I}_j} M_j(\xi_i^{j-1},u)
  = \sum_{\xi\in A_j} Z_{j-1}(\xi)M_j(\xi,u).
\]
If \(C=0\) (including after any earlier extinction, where we set \(\mathcal{I}_j=\varnothing\)), both sides vanish. Taking expectations and using the induction hypothesis with \(A_j\subseteq A_{j-1}\) and~\eqref{eq:invariance} gives \(\E[Z_j(u)]=\mu(u)\); for \(u\notin A_j\), \(Z_j(u)=0\). Finally, given level \(J\) (including extinction), \(\E[X\mid\mathcal{F}_J]\) equals \(\sum_{u\in A_J} Z_J(u)g(u)\). Taking expectations gives \(\E[X]=\sum_{u\in A_J}\mu(u)g(u)=p\) because \(g\) vanishes outside \(A_J\). Nonnegativity holds by construction.\qed
\end{proof}

\paragraph{Mixing versus unbiasedness.}
Even the identity kernel satisfies~\eqref{eq:invariance}, yet leaves particles stuck on their initial states and produces zero in almost every run. Unbiasedness holds regardless of mixing quality; slow mixing inflates variance across runs and can only make the lower bounds of Section~\ref{sec:lower} conservative, never invalid. We diagnose mixing empirically via surviving ancestor counts and relative standard errors.

\subsection{Unified grouped product lower confidence bound}\label{sec:lower}

To certify that an unknown probability \(p\) exceeds a threshold without estimating estimator variance, we combine independent runs via a product and Markov's inequality. To handle rare zero outputs cleanly under a single formula across the entire paper, we group \(R = G\cdot m_{\mathrm{grp}}\) independent runs into \(G\) disjoint groups of \(m_{\mathrm{grp}}\) runs each.

\begin{theorem}[Grouped product lower confidence bound]\label{thm:markov}
Fix \(\delta\in(0,1)\), and let \(\mathcal{H}\) denote all preliminary data (such as threshold-schedule calibration, parameter tuning, or candidate selection introduced in later sections), which may fix positive integers \(G,m_{\mathrm{grp}}\ge 1\) and determine the target probability \(p(\mathcal{H})\in[0,1]\). Suppose that, conditional on \(\mathcal{H}\), the \(R=G\cdot m_{\mathrm{grp}}\) fresh estimation outputs \(X_1,\ldots,X_R\) are mutually independent, nonnegative, and satisfy \(\E[X_r\mid\mathcal{H}]\le p(\mathcal{H})\). Form the \(G\) group means
\[
  \bar X^{(g)} = \frac{1}{m_{\mathrm{grp}}}\sum_{r=(g-1)m_{\mathrm{grp}}+1}^{g\,m_{\mathrm{grp}}} X_r \qquad (g=1,\ldots,G),
\]
and define
\begin{equation}
  L_\delta = \left(\delta\prod_{g=1}^{G} \bar X^{(g)}\right)^{1/G}.
  \label{eq:markov}
\end{equation}
Then \(\Pr\bigl(L_\delta > p(\mathcal{H}) \mid \mathcal{H}\bigr) \le \delta\), and consequently \(\Pr\bigl(L_\delta > p(\mathcal{H})\bigr) \le \delta\).
\end{theorem}
\begin{proof}
Condition on \(\mathcal{H}\). Each group mean \(\bar X^{(g)}\) is nonnegative with \(\E[\bar X^{(g)}\mid\mathcal{H}]\le p(\mathcal{H})\), and the \(G\) group means are mutually independent because they use disjoint subsets of runs. Setting \(P=\prod_{g=1}^G \bar X^{(g)}\), we obtain \(\E[P\mid\mathcal{H}]\le p(\mathcal{H})^G\). If \(p(\mathcal{H})>0\), Markov's inequality with threshold \(a=p(\mathcal{H})^G/\delta\) gives
\[
  \Pr\bigl(L_\delta > p(\mathcal{H})\mid\mathcal{H}\bigr)
  = \Pr(P > a \mid \mathcal{H})
  \le \frac{\E[P\mid\mathcal{H}]}{a} \le \delta.
\]
If \(p(\mathcal{H})=0\), nonnegativity and zero expectation force \(P=0\) almost surely, so \(L_\delta=0\) and the error probability is \(0\). Averaging over \(\mathcal{H}\) completes the proof.\qed
\end{proof}

When all \(G\) group means are positive, taking base-two logarithms gives
\begin{equation}
  \log_2 L_\delta = \frac{1}{G}\sum_{g=1}^G \log_2 \bar X^{(g)} - \frac{\log_2(1/\delta)}{G}.
  \label{eq:penalty}
\end{equation}
Throughout, we report the arithmetic mean \(\bar X=R^{-1}\sum_{r=1}^R X_r\) as our point estimate. Taking \(m_{\mathrm{grp}}=1, G=R\) minimizes the confidence penalty \(\log_2(1/\delta)/R\) (note that \(\log_2 L_\delta\) also lies below \(\log_2\bar X-\log_2(1/\delta)/G\) when positive runs vary, since the geometric mean is smaller than the arithmetic mean). Choosing \(m_{\mathrm{grp}}>1\) trades a slightly larger penalty \(\log_2(1/\delta)/G\) for resilience against occasional zero outputs, since an entire group of \(m_{\mathrm{grp}}\) runs must return zero before \(L_\delta\) vanishes. For any fixed family of \(H\) bounds, setting \(\delta=\alpha/H\) ensures simultaneous \(1-\alpha\) coverage by the union bound, even under shared preliminary data. Every displayed hundredth-bit lower bound \(L_\delta\) is certified directly from exact integer counts\suppnote{(Section~\ref{supp:integers})}.

\section{Overall DFR by Joint SMC}\label{sec:overall}

We instantiate Algorithm~\ref{alg:smc} on HQC's full five-vector state space to estimate the overall failure probability \(Q\) directly.

\subsection{A decoder-driven score and the coverage lemma}\label{sec:score}

To guide SMC toward decoding failures, we need a score \(\Phi(\xi)\) that tracks actual progress toward breaking the concatenated decoder. Total error weight alone cannot distinguish errors spread harmlessly across all \(B\) blocks from errors concentrated enough to overwhelm the outer RS code; even within one block, identical weights can threaten the inner RM decoder very differently depending on where the errors fall.

Instead, we score each block by how much of its decoding margin has been lost. With no errors, the transmitted inner RM codeword beats every competing codeword by \(b/2\) bits (Section~\ref{sec:code}). Let \(\mathcal{C}\) be the \(256\) length-\(b\) RM codewords. When block~\(i\) receives \(v+\varepsilon_i\), the distances to the sent codeword and to the nearest competitor are
\[
  d_i^{\mathrm{sent}} = \wt(\varepsilon_i) = w_i, \qquad
  d_i^{\mathrm{alt}} = \min_{v'\in\mathcal{C},\,v'\ne v} d(v+\varepsilon_i,v')
                     = \min_{v''\in\mathcal{C},\,v''\ne 0} d(\varepsilon_i,v''),
\]
where linearity of \(\mathcal{C}\) eliminates \(v\), so both counts depend solely on the block error \(\varepsilon_i\). The remaining margin is \(d_i^{\mathrm{alt}}-d_i^{\mathrm{sent}}\). Measuring the eroded margin---capping ties and losses at \(b/2\)---and summing only over the \(t+1\) most threatened blocks (the minimum number needed to defeat the outer RS decoder) gives
\begin{equation}
  \phi_i(\varepsilon) = \frac{b}{2} - \bigl[d_i^{\mathrm{alt}} - d_i^{\mathrm{sent}}\bigr]_+, \qquad
  \Phi(\xi) = \sum_{r=1}^{t+1} \phi_{(r)}(\varepsilon),
  \label{eq:score}
\end{equation}
where \([x]_+=\max(x,0)\) and \(\phi_{(1)}\ge\cdots\ge\phi_{(B)}\) are the sorted block scores. Thus \(\Phi(\xi)\) reaches its ceiling \(\theta_*:=(t+1)b/2\) precisely when at least \(t+1\) blocks have lost their entire margin.

\begin{lemma}[Score coverage of decoding failures]\label{lem:cover}
If the reference decoder returns an incorrect message on \((K,\rho,m)\), then \(\Phi(K,\rho) = \theta_* := (t+1)b/2\).
\end{lemma}
\begin{proof}
Because the outer RS decoder corrects up to \(t\) byte errors, message failure requires at least \(t+1\) incorrect inner RM decisions. In each misdecoded block, the chosen competitor has distance at most \(d_i^{\mathrm{sent}}\), so \([d_i^{\mathrm{alt}}-d_i^{\mathrm{sent}}]_+=0\) and \(\phi_i=b/2\). Since \(\phi_i\le b/2\) for every block, the \(t+1\) largest scores sum to \((t+1)b/2=\theta_*\).\qed
\end{proof}

For HQC-1, HQC-3, and HQC-5, \(\theta_* = 16\cdot 192 = 3072\), \(17\cdot 320 = 5440\), and \(30\cdot 320 = 9600\). Reaching \(\Phi(\xi)=\theta_*\) is necessary but not sufficient for failure: to avoid missing any failure, \(\phi_i\) gives full credit \(b/2\) to exact distance ties, yet whether a tie decodes correctly or wrongly depends on the full transmitted message \(m\) (Section~\ref{sec:code}). Neither error weight nor \(\Phi(\xi)\) can therefore decide failure on its own; the terminal test draws a fresh uniform \(k\)-byte message \(m\) per particle and runs the unmodified reference decoder.

\paragraph{Fast evaluation.}
Each \(\phi_i\) evaluates in \(O(128\log 128)\) operations via a Walsh--Hadamard transform: folding the \(b/128\) copies of \(\varepsilon_i\) into \(128\) counters and writing \(M_i^*=\max_{a\ne 0}|n_0(a)-n_1(a)|\)---where \(n_0(a)\) and \(n_1(a)\) count bit errors on the two truth-table halves split by \(a\cdot z\bmod 2\)---yields \(\phi_i = \min\{w_i+M_i^*,\,b/2\}\) (the all-ones codeword at distance \(b-w_i\) cannot beat \(\min_{a\ne 0}\) when \(w_i<b/2\), and hits the cap \(b/2\) when \(w_i\ge b/2\)). Because \(w_i\) and every Walsh sum share the same parity, \(\phi_i\) and \(\Phi(\xi)\) are always even integers.

\subsection{Fixed-weight sweeps and overall lower confidence bounds}\label{sec:joint-theorem}

Let \(\mathcal{S}_q = \{v\in\F_2^n : \wt(v)=q\}\) denote the uniform weight-\(q\) support space. The full joint state space is \(\Omega_{\mathrm{all}} = \mathcal{S}_w^2 \times \mathcal{S}_{w_r}^3\) with uniform law \(\mu_{\mathrm{all}}\). To preserve \(\mu_{\mathrm{all}}\) restricted to \(A_j=\{\xi:\Phi(\xi)\ge h_j\}\), an update \(M_j\) performs \(\kappa\) \emph{sweeps} of Algorithm~\ref{alg:sweep} with all five components free (\(\mathcal{V}_{\mathrm{free}}=\{x,y,r_1,r_2,e\}\)).

\begin{algorithm}[tb]
\caption{One fixed-weight sweep at threshold \(h_j\) over free components \(\mathcal{V}_{\mathrm{free}}\)}
\label{alg:sweep}
\begin{algorithmic}[1]
\Require State \(\xi=(x,y,r_1,r_2,e)\) with \(\Phi(\xi)\ge h_j\) and free subset \(\mathcal{V}_{\mathrm{free}}\subseteq\{x,y,r_1,r_2,e\}\).
\For{each component \(v\in\mathcal{V}_{\mathrm{free}}\) in order \(x,y,r_1,r_2,e\)}
  \State Pick one occupied coordinate (\(1\)) and one unoccupied coordinate (\(0\)) of \(v\) independently and uniformly.
  \State Form \(\xi'\) by swapping these two bits in \(v\) and updating \(\varepsilon\) incrementally.
  \If{\(\Phi(\xi')\ge h_j\)}
    \State \(\xi \gets \xi'\)
  \EndIf
\EndFor
\State \Return \(\xi\)
\end{algorithmic}
\end{algorithm}

\begin{theorem}[Simultaneous overall DFR lower bounds via joint SMC]\label{thm:overall}
Fix an error budget \(\alpha\in(0,1)\). For each parameter set \(c\in\{\text{HQC-1},\allowbreak \text{HQC-3},\allowbreak \text{HQC-5}\}\), let \(\mathcal{H}_c\) be the preliminary data fixing particle count \(N_c\), sweeps per level \(\kappa_c\), fixed threshold list \(h_1^{(c)}<\cdots<h_{J_c}^{(c)}=\theta_*^{(c)}\), and run count \(R_c\ge 1\). Conditional on \(\mathcal{H}_c\), execute \(R_c\) fresh independent runs (independent of \(\mathcal{H}_c\)) of Algorithm~\ref{alg:smc} on \((\Omega_{\mathrm{all}},\mu_{\mathrm{all}})\) using \(\kappa_c\) sweeps of Algorithm~\ref{alg:sweep} with \(\mathcal{V}_{\mathrm{free}}=\{x,y,r_1,r_2,e\}\), where the terminal test draws an independent uniform \(k\)-byte message \(m\) for each final particle \(\xi_i^{J_c}\) and returns \(Y_i=\one\{\mathrm{Dec}(C(m)+\varepsilon(\xi_i^{J_c}))\ne m\}\). Then:
\begin{enumerate}
\item Every single run output \(X_{c,r}\) is nonnegative and satisfies \(\E[X_{c,r}\mid\mathcal{H}_c] = Q_c\).
\item Defining \(L_c\) by~\eqref{eq:markov} with \(m_{\mathrm{grp}}=1\), \(G=R_c\), and \(\delta=\alpha/3\),
\[
  \Pr\Bigl(\forall c\in\{\text{HQC-1},\text{HQC-3},\text{HQC-5}\},\ Q_c \ge L_c\Bigr) \ge 1 - \alpha.
\]
\end{enumerate}
\end{theorem}
\begin{proof}
For a single component \(v\) of weight \(w_v\), exchanging one occupied bit with one unoccupied bit proposes any single-swap neighbor \(\xi'\in A_j\) with symmetric probability \(1/[w_v(n-w_v)]\), while rejected proposals remain at \(\xi\). Under the uniform law \(\mu_{\mathrm{all}}\), \(\mu_{\mathrm{all}}(\xi)=\mu_{\mathrm{all}}(\xi')\), so each single-component move satisfies detailed balance on \(A_j\). Composing the five moves within a sweep and \(\kappa_c\) sweeps per level preserves \(\mu_{\mathrm{all}}\) restricted to \(A_j\), verifying~\eqref{eq:invariance}. Because the terminal test draws an independent uniform message per particle, \(g(\xi)=\Pr_m(\mathrm{Dec}(C(m)+\varepsilon(\xi))\ne m)\), which vanishes outside \(A_{J_c}\) by Lemma~\ref{lem:cover}. Theorem~\ref{thm:smc} therefore yields \(\E[X_{c,r}\mid\mathcal{H}_c]=\sum_{\xi\in\Omega_{\mathrm{all}}}\mu_{\mathrm{all}}(\xi)g(\xi)=Q_c\). Applying Theorem~\ref{thm:markov} with \(m_{\mathrm{grp}}=1\) and \(\delta=\alpha/3\) to each parameter set and taking a union bound over the three sets proves simultaneous \(1-\alpha\) coverage.\qed
\end{proof}

The exact same invariance and unbiasedness argument applies when holding a fixed key \(K=k_0\) (with reduced state space \(\mathcal{S}_{w_r}^3\) and \(\mathcal{V}_{\mathrm{free}}=\{r_1,r_2,e\}\)) or a fixed encryption tuple \(\rho=r\) (with state space \(\mathcal{S}_w^2\) and \(\mathcal{V}_{\mathrm{free}}=\{x,y\}\)), yielding unbiased \emph{conditional SMC} estimates of \(D_K(k_0)\) and \(D_\rho(r)\), respectively. In all conditional SMC studies below, each instance receives its own independent calibration run (\(N_{\mathrm{cal}}=2000\), \(\kappa=15\), \(\tau=15\%\); if calibration loses all particles before \(\theta_*\), remaining even integers up to \(\theta_*\) are appended deterministically without restarting, and all calibration particles are discarded), followed by \(R=64\) formal runs (\(N=4000,\kappa=15\)) grouped as \(G=8, m_{\mathrm{grp}}=8\) in Theorem~\ref{thm:markov}.

\subsection{Configuration selection and formal results}\label{sec:tune}

Three settings trade statistical efficiency against runtime: particles \(N\), sweeps \(\kappa\), and calibration survival target \(\tau\)~\cite{Zuev2012,DauChopin2022}. Each complete joint run attempts \(N\kappa J\) bit-swap proposals per vector (\(5N\kappa J\) total). An independent calibration run (\(128\) particles, \(6\) sweeps) starts at \(h_0=-2\), sorts scores in descending order, and sets each threshold to the larger of the previous threshold plus \(2\) and descending rank \(1+\lfloor 128\tau\rfloor\) up to \(\theta_*\) (restarting if empty); only the fixed list is retained.

To compare settings at a matched budget, we fixed \(2{,}048\cdot 1{,}024\cdot 30\cdot J_0\) proposals per vector (\(1{,}024\) reference runs at \(N=2048,\kappa=30\) with initial \(\tau=30\%\) lengths \(J_0=80,131,164\)), allowing \(R(J)=\lfloor 2{,}048\cdot 1{,}024\cdot 30\cdot J_0/(N\kappa J)\rfloor\) runs. Across all \(27\) combinations of \(N\in\{4096,\allowbreak 8192,\allowbreak 16384\}\), \(\kappa\in\{15,30,60\}\), and \(\tau\in\{15\%,30\%,50\%\}\), \(972\) exploratory runs (\(2\) lists per \(\tau\), \(6\) runs each) ranked settings by the sample mean \(\overline{\log_2 X}\) minus \(\log_2(1/\delta)/R(J)\) at \(\delta=1/300\) (for simultaneous \(99\%\) coverage across three parameter sets; Table~\ref{tab:sensitivity}): raising \(\tau\) from \(15\%\) to \(50\%\) gained a median of \(10.31\) bits on HQC-5. Then \(384\) independent confirmation runs on fresh lists for finalist \((N,\kappa)\) pairs selected \((8192,30,15\%)\) for HQC-1 (where sensitivity is \(\le 0.42\) bits), \((4096,60,50\%)\) for HQC-3, and \((8192,60,50\%)\) for HQC-5. None of these \(1{,}356\) runs entered the formal bounds.

\begin{table}[tb]
\caption{Configuration-selection sensitivity across the \(27\) joint SMC settings at fixed proposal budget. Each entry shows the median change in predicted \(\log_2\) bound (bits) when raising one factor from its lowest to highest tested level across all nine combinations of the other two factors, with the count of increases in parentheses.}
\label{tab:sensitivity}
\centering\footnotesize\renewcommand{\arraystretch}{0.92}
\begin{tabular}{@{}lccc@{}}
\toprule
 & Particles \(N\) & Sweeps \(\kappa\) & Survival target \(\tau\) \\
 & \(4096\to 16384\) & \(15\to 60\) & \(15\%\to 50\%\) \\
\midrule
HQC-1 & \(+0.38\) (6/9) & \(+0.42\) (7/9) & \(+0.26\) (8/9)\\
HQC-3 & \(+0.87\) (7/9) & \(+1.06\) (7/9) & \(+0.77\) (9/9)\\
HQC-5 & \(+2.91\) (8/9) & \(+8.57\) (9/9) & \(+10.31\) (9/9)\\
\bottomrule
\end{tabular}
\end{table}

\begin{table}[tb]
\caption{Formal joint SMC runs for HQC overall DFR (all \(644\) runs positive). RSE: relative standard error \(\mathrm{SE}(\bar X)/\bar X\) across the \(R\) runs; Anc.: median surviving level-\(0\) ancestors at level \(J\); Fail\%: median level-\(J\) decoding failure fraction; \(\log_2 L_\delta\): rounded-down simultaneous \(99\%\) bounds (Theorem~\ref{thm:overall}, \(\delta=1/300\)).}
\label{tab:formal}
\centering\footnotesize\renewcommand{\arraystretch}{0.92}
\begin{tabular}{@{}lrrrrrrrrrr@{}}
\toprule
 & \(N\) & \(\kappa\) & \(\tau\) & \(J\) & \(R\) & RSE & Anc. & Fail\% & \(\log_2\bar X\) & \(\log_2 L_\delta\)\\
\midrule
HQC-1 & 8192 & 30 & 15\% & 51 & 401 & 4.1\% & 27 & 3.88\% & \(-120.95\) & \(-121.38\)\\
HQC-3 & 4096 & 60 & 50\% & 204 & 164 & 3.9\% & 12 & 5.65\% & \(-172.51\) & \(-172.72\)\\
HQC-5 & 8192 & 60 & 50\% & 265 & 79 & 9.1\% & 7 & 1.31\% & \(-228.88\) & \(-229.48\)\\
\bottomrule
\end{tabular}
\end{table}

Using a fresh threshold schedule and independent streams for each parameter set, we executed \(401\), \(164\), and \(79\) formal joint runs (\(644\) total; Table~\ref{tab:formal}). The simultaneous \(99\%\) overall lower bounds are \(2^{-121.38}\), \(2^{-172.72}\), and \(2^{-229.48}\), exceeding the specification limits (\(2^{-127},2^{-192},2^{-256}\)) by \(5.62\), \(19.28\), and \(26.52\) bits, and exceeding Model~2 predictions (\(2^{-127.9},2^{-196.4},2^{-257.0}\)) by \(6.52\), \(23.68\), and \(27.52\) bits (Table~\ref{tab:headline}). By~\eqref{eq:worst-msg}, the same lower bounds apply to HQC's worst-message PKE correctness error. Note that HQC-5's upward trend in Table~\ref{tab:sensitivity} and low ancestor count (\(\text{Anc.}=7\)) indicate that its true overall DFR may be even higher than \(2^{-228.88}\), while the simultaneous \(99\%\) lower bound \(2^{-229.48}\) remains exact by Theorem~\ref{thm:overall} regardless of mixing.

\subsection{Validation against direct Monte Carlo}\label{sec:validation}

Because no exact analytical value is available at \(2^{-121}\)--\(2^{-230}\), we validated our sampler, incremental score engine, and decoder interface against independent direct Monte Carlo across three regimes\ifdefined\IncludeSupplement\ (Section~\ref{supp:validation})\fi. First, keeping the HQC-1 ring, code, and reference decoder, we raised the weights to \((w,w_r)=(80,89)\) so failures become directly observable (as in Annechini et al.~\cite{Annechini2026}): direct Monte Carlo observed \(2{,}209\) failures in \(1{,}048{,}576\) trials (\(0.21067\%\pm 0.00448\%\)), matching \(256\) joint SMC runs (\(N=8192,\kappa=30,\tau=30\%\)) at \(0.21052\%\pm 0.00049\%\) within \(0.03\) combined standard errors. Second, at the specified weights for HQC-1/3/5, \(65{,}536\) direct trials agreed with \(128\) SMC runs (\(N=512,\kappa=30\)) on reaching the fourth threshold of an independently calibrated schedule (\(2784,4886,8808\)) within \(0.53\) combined standard errors. Third, using elevated weights \((80,89)\), \((122,135)\), and \((157,175)\) across all three parameter sets, we ran six conditional checks covering fixed-key (\(\mathcal{V}_{\mathrm{free}}=\{r_1,r_2,e\}\)) and fixed-tuple (\(\mathcal{V}_{\mathrm{free}}=\{x,y\}\)) SMC (\(262{,}144\) direct trials vs.\ \(64\) SMC runs at \(N=2048,\kappa=15,\tau=15\%\) each; \(1{,}572{,}864\) direct trials total), differing by at most \(1.77\) combined standard errors (HQC-5 fixed tuple: \(0.23537\%\) vs.\ \(0.21807\%\)). These checks cannot detect an error shared with the upstream decoder or certify mixing at \(2^{-230}\), but confirm close statistical agreement across both joint and conditional regimes.

\section{Exact Block Moments and Single-Block Variance Screening}\label{sec:moments}

Why do HQC's actual decoding failure rates far exceed models that treat errors of a given weight as uniformly placed, and how strongly do conditional failure probabilities vary across keys and encryption tuples? Mesnard et al.~\cite{Mesnard2026} derived exact bit-pair covariances for a fixed secret key to study the variance of the scalar total syndrome weight. We keep track of which inner decoding blocks contain each bit pair, obtaining exact block-weight means and covariances for both fixed keys and fixed encryption randomness.

\subsection{Exact conditional block moments}\label{sec:exact-moments}

Convert each binary error bit into a sign \(Z_u = (-1)^{\varepsilon[u]}\in\{\pm 1\}\), so that \(\varepsilon[u]=(1-Z_u)/2\) and exclusive-or becomes sign multiplication. For a uniform weight-\(q\) vector \(V\in\mathcal{S}_q\) and any fixed subset \(U\subseteq\{0,\ldots,n-1\}\) of size \(d\), counting intersections of size \(j=|U\cap\supp(V)|\) yields the parity expectation
\begin{equation}
  \psi_q(d) = \E\Bigl[(-1)^{\sum_{u\in U} V[u]}\Bigr]
  = \frac{1}{\binom{n}{q}}\sum_{j=0}^{q}(-1)^j\binom{d}{j}\binom{n-d}{q-j},
  \label{eq:parity}
\end{equation}
with out-of-range binomial coefficients set to zero. For a fixed binary vector \(f\in\F_2^n\), define its cyclic support autocorrelation \(A_f(\ell)=\sum_{i=0}^{n-1}f[i]f[i+\ell\bmod n]\). In the cyclic product \(fV\), bit \(u\) is the parity of \(V\) on \(U_u=\{u-i\bmod n:f[i]=1\}\). Multiplying the signs at \(u\) and \(u+\ell\) cancels the \(A_f(\ell)\) shared coordinates, leaving symmetric difference size \(2(\wt(f)-A_f(\ell))\). Thus the one- and two-bit sign moments of \(fV\) are
\[
  b_f = \psi_q(\wt(f)), \qquad
  c_f(\ell) = \psi_q\bigl(2(\wt(f)-A_f(\ell))\bigr).
\]
In \(\varepsilon=T(xr_2+yr_1+e)\), write \((f_1,f_2)\) for the two fixed convolution factors and \(q\) for the weight of each random factor, setting \(\gamma=b_{f_1}b_{f_2}\) and \(\chi(\ell)=c_{f_1}(\ell)c_{f_2}(\ell)\). The additive vector \(e\) contributes sign factors \(a_u\) and \(a_{uv}\) (with \(a_{uu}=1\)) summarized below:
\[
\begin{array}{c|ccll}
 \text{Conditioned on} & (f_1,f_2) & q & a_u & a_{uv}\ (u\ne v)\\
 \hline
 K=(x,y) & (x,y) & w_r & \psi_{w_r}(1) & \psi_{w_r}(2)\\
 \rho=(r_1,r_2,e) & (r_2,r_1) & w & (-1)^{e[u]} & (-1)^{e[u]+e[v]}
\end{array}
\]

\begin{proposition}[Exact conditional block moments]\label{prop:moments}
Let \(I_0,\ldots,I_{B-1}\subseteq\{0,\ldots,Bb-1\}\) be any partition into \(B\) disjoint \(b\)-bit blocks, and let \(w_i=\sum_{u\in I_i}\varepsilon[u]\) be the error weight in block \(i\). Under either fixed-\(K\) or fixed-\(\rho\) conditioning, the exact mean vector \(\eta\) and covariance matrix \(\Sigma\) of \((w_0,\ldots,w_{B-1})\) are
\begin{align}
  \eta_i &= \frac{1}{2}\sum_{u\in I_i}(1 - \gamma a_u), \notag\\
  \Sigma_{ij} &= \frac{1}{4}\sum_{u\in I_i}\sum_{v\in I_j}
     \bigl(\chi(v-u\bmod n)\,a_{uv} - \gamma^2 a_u a_v\bigr).
  \label{eq:moments}
\end{align}
\end{proposition}
\begin{proof}
Independence of the random vectors gives \(\E[Z_u]=\gamma a_u\) and \(\E[Z_u Z_v]=\chi(v-u\bmod n)a_{uv}\) for all \(u,v\) (including \(u=v\) since \(\chi(0)=a_{uu}=1\)). Substituting \(\varepsilon[u]=(1-Z_u)/2\) gives \(\Cov(\varepsilon[u],\varepsilon[v])=(\E[Z_u Z_v]-\E[Z_u]\E[Z_v])/4\), and summing over \(I_i\) and \(I_j\) yields~\eqref{eq:moments}.\qed
\end{proof}

We verified~\eqref{eq:moments} against exhaustive enumeration over all \(61{,}128\) exact support combinations on miniature rings of lengths \(7,8,9,11\) under both conditionings, matching to within \(10^{-12}\).

Under fixed-\(K\) conditioning, every block has identical mean \(\eta_i=\frac{b}{2}(1-\gamma\psi_{w_r}(1))\) independent of the key, so keys' exact block moments differ purely through \(\Sigma\). Writing \(\alpha_1=\psi_{w_r}(1)\), \(\alpha_2=\psi_{w_r}(2)\), and \(m_i(d)=|\{(u,v)\in I_i\times I_i:(v-u)\bmod n=d\}|\) for the intra-block lag multiplicity on \(d\in\{0,\ldots,n-1\}\),~\eqref{eq:moments} gives
\begin{equation}
  \Sigma_{ii}(K) = \frac{b(1-\alpha_2)}{4} - \frac{\gamma^2\alpha_1^2 b^2}{4}
    + \frac{\alpha_2}{4}\sum_{d=0}^{n-1} m_i(d)\,\chi(d).
  \label{eq:lag-mult}
\end{equation}
For HQC's contiguous blocks \(I_i=\{ib,\ldots,(i+1)b-1\}\), every block is a translate of block~\(0\), so setting \(\tilde d=\min(d,n-d)\) gives \(m_i(d)=b-\tilde d\) for \(\tilde d<b\) and \(0\) otherwise. Consequently, \emph{all \(B\) blocks share the exact same variance} \(\Sigma_{00}(K)=\cdots=\Sigma_{B-1,B-1}(K)\), driven exclusively by short-range autocorrelations \(A_x(d), A_y(d)\) at lags \(1\le d<b\). Under fixed-\(\rho\) conditioning, each \(1\) of \(e\) inside block \(i\) shifts \(\eta_i\) upward by \(\gamma\) and flips the sign of its bit covariances with other bits in the block.

\subsection{Why largest single-block variance beats total error-weight variance}\label{sec:uniform-cohort}

Given the exact matrix \(\Sigma\), we compare two scalar summaries: (i)~\emph{total-weight variance} \(\Stot=\Var(\wt(xr_2+yr_1+e))\) over the full ring (studied by Mesnard et al.~\cite{Mesnard2026}; the truncated variance \(\sum_{i,j}\Sigma_{ij}\) over the \(Bb\) decoded bits gives nearly identical rankings, differing by less than \(0.002\)); and (ii)~\emph{largest single-block variance}
\begin{equation}
  \Sblk := \max_{0\le i < B} \Sigma_{ii},
  \label{eq:sblk}
\end{equation}
measuring intra-block error-weight dispersion directly (equaling the common block variance \(\Sigma_{00}(K)\) for every fixed key on contiguous blocks).

No second-moment summary can determine joint tail probabilities in full generality: even identical covariance matrices can correspond to opposite multi-block tails (e.g., three bits uniform on \(\{000,011,101,110\}\) vs.\ \(\{111,100,010,001\}\) share identical means and zero pairwise covariances yet reach \(111\) with probability \(0\) vs.\ \(1/4\)), and within-block error placement matters for RM decoding. We therefore evaluate how accurately each summary ranks conditional DFRs empirically on \emph{unscreened} instances.

For each parameter set, we drew \(64\) secret keys and \(64\) encryption tuples independently and uniformly (\(384\) cases total, no screening). Applying the conditional SMC calibration and estimation settings of Section~\ref{sec:joint-theorem} (\(24{,}576\) formal runs total) with \(\delta=0.01/384\) yielded positive simultaneous \(99\%\) lower bounds for all \(384\) cases\ifdefined\IncludeSupplement\ (detailed in Section~\ref{supp:uniform})\fi. Within each group of \(64\) cases, we computed the Spearman rank correlation \(r_{\mathrm{S}}\) (the correlation between sorted rank orders) between each moment summary and the arithmetic SMC estimate, as well as the odd-versus-even split correlation across disjoint halves of the \(64\) runs.

\begin{table}[tb]
\caption{Spearman rank correlations \(r_{\mathrm{S}}\) with estimated conditional DFR across \(64\) uniform draws per row (\(384\) cases, \(24{,}576\) runs). Median gives \(\log_2\) median DFR; Total is \(\sum_{i,j}\Sigma_{ij}\); Block is \(\Sblk=\max_i\Sigma_{ii}\); Odd vs.\ even compares disjoint \(32\)-run halves.}
\label{tab:ranks}
\centering\footnotesize\renewcommand{\arraystretch}{0.92}
\begin{tabular}{@{}llrrrr@{}}
\toprule
 & Fixed & Median & Total & Block (\(\Sblk\)) & Odd vs.\ even\\
\midrule
HQC-1 & Key   & \(-129.20\) & \(0.230\)  & \(\mathbf{0.923}\) & \(0.998\)\\
      & Tuple & \(-129.31\) & \(-0.083\) & \(\mathbf{0.965}\) & \(0.997\)\\
HQC-3 & Key   & \(-195.69\) & \(0.037\)  & \(\mathbf{0.913}\) & \(0.997\)\\
      & Tuple & \(-194.89\) & \(0.028\)  & \(\mathbf{0.904}\) & \(0.994\)\\
HQC-5 & Key   & \(-259.63\) & \(0.220\)  & \(\mathbf{0.956}\) & \(0.982\)\\
      & Tuple & \(-259.23\) & \(0.258\)  & \(\mathbf{0.907}\) & \(0.979\)\\
\bottomrule
\end{tabular}
\end{table}

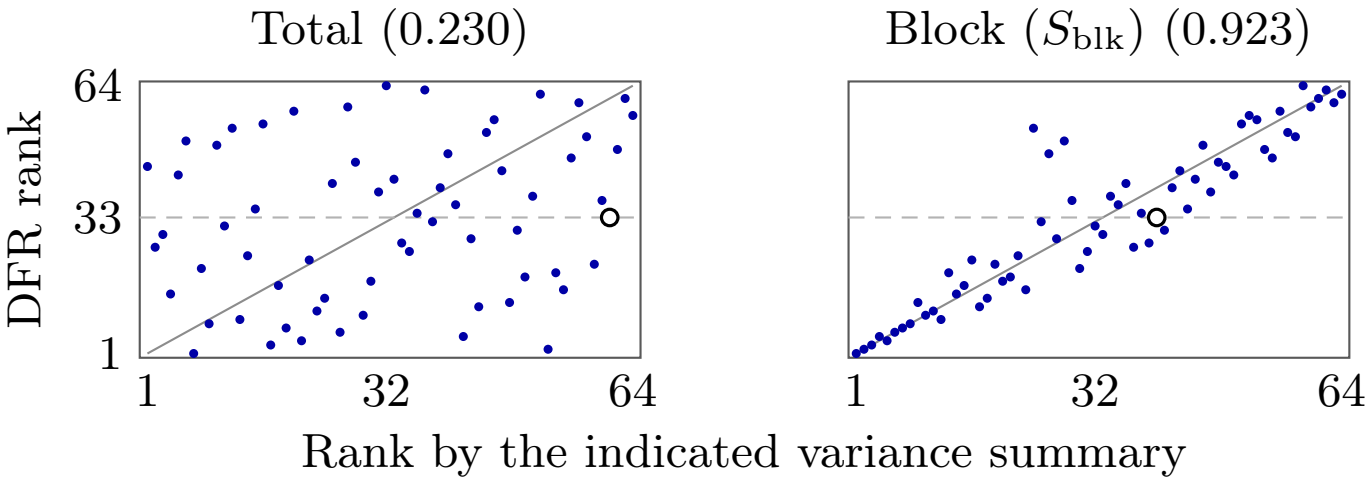
\begin{figure}[!htbp]
\centering
\def\rankTotal{7/1,53/2,17/3,21/4,42/5,26/6,19/7,9/8,13/9,29/10,23/11,44/12,48/13,24/14,4/15,55/16,18/17,30/18,50/19,54/20,8/21,59/22,22/23,14/24,35/25,2/26,34/27,43/28,3/29,49/30,11/31,38/32,61/33,36/34,15/35,41/36,60/37,51/38,31/39,39/40,25/41,33/42,5/43,47/44,1/45,28/46,56/47,40/48,62/49,10/50,6/51,58/52,45/53,12/54,16/55,46/56,64/57,20/58,27/59,57/60,63/61,52/62,37/63,32/64}
\def\rankBlock{1/1,2/2,3/3,5/4,4/5,6/6,7/7,8/8,12/9,10/10,11/11,17/12,9/13,18/14,14/15,23/16,15/17,20/18,21/19,13/20,30/21,19/22,16/23,22/24,31/25,37/26,39/27,27/28,33/29,41/30,32/31,25/32,40/33,38/34,44/35,35/36,29/37,34/38,47/39,42/40,36/41,45/42,50/43,43/44,49/45,48/46,55/47,26/48,54/49,46/50,28/51,58/52,57/53,24/54,51/55,53/56,52/57,56/58,60/59,63/60,61/61,64/62,62/63,59/64}
\def\rankEigenvalue{9/1,1/2,13/3,2/4,14/5,6/6,5/7,23/8,11/9,35/10,32/11,22/12,18/13,10/14,36/15,3/16,28/17,21/18,34/19,50/20,40/21,27/22,37/23,42/24,20/25,19/26,12/27,7/28,39/29,16/30,33/31,41/32,17/33,8/34,38/35,30/36,58/37,53/38,4/39,46/40,45/41,44/42,25/43,52/44,43/45,31/46,24/47,60/48,26/49,49/50,61/51,15/52,29/53,63/54,48/55,47/56,59/57,56/58,57/59,55/60,62/61,51/62,54/63,64/64}

\begin{tikzpicture}[font=\footnotesize,x=1.45pt,y=0.80pt]
\foreach \offset/\name/\corr/\pairs in
  {0/Total/0.230/\rankTotal,92/Block ($\Sblk$)/0.923/\rankBlock}{
  \begin{scope}[shift={(\offset,0)}]
  \node[above] at (32.5,67) {\name\ (\(\corr\))};
  \draw[black!65] (0,0) rectangle (65,65);
  \draw[black!45] (1,1)--(64,64);
  \draw[black!30,densely dashed] (0,33)--(65,33);
  \foreach \t in {1,32,64}{\node[below] at (\t,0) {\t};}
  \edef\drawpairs{\pairs}
  \foreach \u/\v in \drawpairs {
    \ifnum\v=33
      \draw[black,fill=white,line width=.6pt] (\u,\v) circle (1.55pt);
    \else
      \fill[blue!65!black] (\u,\v) circle (.85pt);
    \fi
  }
  \end{scope}
}
\foreach \t in {1,33,64}{\node[left] at (0,\t) {\t};}
\node[rotate=90] at (-15,32.5) {DFR rank};
\node at (78.5,-23) {Rank by the indicated variance summary};
\end{tikzpicture}
\caption{Rankings of the same \(64\) uniformly drawn HQC-1 keys by conditional DFR estimate versus Total variance and Block variance (\(\Sblk\)). Rank \(1\) is smallest. The open circle highlights the key ranked 33rd by DFR, placed at rank \(61\) by Total versus rank \(40\) by \(\Sblk\).}
\label{fig:rank-scatter}
\end{figure}

Table~\ref{tab:ranks} and Figure~\ref{fig:rank-scatter} reveal a decisive separation. Across all six parameter-and-conditioning groups, total error-weight variance correlates poorly with conditional DFR (\(-0.083\) to \(0.258\); full-ring \(\Stot\) differs by less than \(0.002\)). By contrast, largest single-block variance \(\Sblk\) achieves Spearman correlations between \(0.904\) and \(0.965\) in every row; resampling the \(64\) cases with replacement \(10{,}000\) times keeps the correlation lead \(r_{\mathrm{S}}(\Sblk)-r_{\mathrm{S}}(\text{Total})\) strictly above \(+0.40\) in the middle \(95\%\) of draws across all six groups\ifdefined\IncludeSupplement\ (Section~\ref{supp:uniform})\fi. Notice also how strongly rare high-DFR keys skew the average: the median conditional DFR for uniform HQC-1 keys is \(2^{-129.20}\), nearly \(8\) bits below the overall lower bound \(2^{-121.38}\) (point estimate \(2^{-120.95}\)), with even wider \(23\)- and \(31\)-bit median-to-mean gaps on HQC-3 and HQC-5; indeed, a single key among the \(64\) uniform HQC-1 draws contributed \(97.12\%\) of the sample sum.

\subsection{Fast screening via short-range autocorrelations}\label{sec:fast-screen}

Beyond its superior correlation, \(\Sblk\) can be evaluated directly from short-range pairs. For a fixed key, write \(g_K(0)=(1-\gamma^2\alpha_1^2)/4\) and \(g_K(d)=(\alpha_2\chi(d)-\gamma^2\alpha_1^2)/4\) (\(1\le d<n\)), with zero-overlap baseline \(g_{\mathrm{base}}=(\alpha_2\psi_{w_r}(2w)^2-\gamma^2\alpha_1^2)/4\) whenever \(A_x(d)=A_y(d)=0\). Then~\eqref{eq:lag-mult} simplifies to
\[
  \Sblk(K) = \Sigma_{00}(K)
  = b\,g_K(0) + b(b-1)g_{\mathrm{base}}
    + 2\!\!\sum_{\substack{1\le d<b\\A_x(d)+A_y(d)>0}}\!\!(b-d)\bigl(g_K(d)-g_{\mathrm{base}}\bigr).
\]
Sorting \(\supp(x)\) and \(\supp(y)\) and scanning a cyclic sliding window of width \(b\) visits only pairs separated by fewer than \(b\) positions---roughly \(96\)--\(192\) pairs per key vector (\(124\)--\(248\) per encryption vector) across HQC-1/3/5---and looks up \(g_K(d)-g_{\mathrm{base}}\) from a precomputed table of exact parity values~\eqref{eq:parity}. For fixed \(\rho=(r_1,r_2,e)\), defining \(g_\rho(d)=(\chi(d)-\gamma^2)/4\) (with \(\chi(0)=1\)), the same sliding window computes the shared single-block convolution variance \(v_0(r_1,r_2)=b\,g_\rho(0)+2\sum_{d=1}^{b-1}(b-d)g_\rho(d)\) and the inner sums \(P(u)=\sum_{s=0}^{b-1}g_\rho(|u-s|)\) from prefix sums of \(g_\rho\); each block~\(i\) with additive error offsets \(E_i=\{u\in\{0,\ldots,b-1\}:e[ib+u]=1\}\) then updates exact \(\Sigma_{ii}(\rho)=v_0(r_1,r_2)-4\sum_{u\in E_i}P(u)+4\sum_{u,s\in E_i}g_\rho(|u-s|)\) in \(O(|E_i|^2)\) operations (average \(|E_i|\in[1.65,2.04]\)). On \(65\) CPU threads, this evaluates \(10^8\) encryption tuples in \(29\)--\(61\) seconds and \(10^8\) keys (simultaneously computing exact full-ring \(\Stot\)) in \(1.3\)--\(5.1\) minutes.

\section{Weak Keys and Conditional DFR}\label{sec:weak-keys}

We now formalize the conditional SMC procedure for fixed keys and fixed encryption tuples, establish a simultaneous lower-bound theorem for selected instances, and apply single-block variance screening \(\Sblk\) to discover extreme weak keys across HQC-1, HQC-3, and HQC-5.

\subsection{Conditional SMC protocol and lower bounds for selected instances}\label{sec:cond-theorem}

Although conditional SMC shares the score \(\Phi(\xi)\) and fixed-weight update structure of Section~\ref{sec:overall}, it operates on reduced state spaces with frozen components and requires three strictly separated random streams.

\paragraph{Three-stage conditional protocol.}
To prevent selection bias from invalidating confidence statements, every conditional study separates randomness into three independent stages:
\emph{Stage~1 (Screening, \(\mathcal{U}_{\mathrm{scr}}\)):} for each parameter set, draw \(M\) independent candidates from \(\mathcal{S}_w^2\) or \(\mathcal{S}_{w_r}^3\) and select an ordered shortlist \((c_1,\ldots,c_H)\) via deterministic ranking rules (e.g., top-\(8\) by \(\Sblk\) and top-\(8\) by a same-pool baseline).
\emph{Stage~2 (Per-instance calibration, \(\mathcal{U}_{\mathrm{cal}}\)):} because conditional DFRs span dozens of bits, each selected \(c_\ell\) receives an independent calibration run (Section~\ref{sec:joint-theorem}) fixing \(h_1^{(\ell)}<\cdots<h_{J_\ell}^{(\ell)}=\theta_*^{(\ell)}\).
\emph{Stage~3 (Formal estimation, \(\mathcal{U}_{\mathrm{est}}\)):} given \((\mathcal{U}_{\mathrm{scr}},\mathcal{U}_{\mathrm{cal}})\), execute \(R=64\) independent runs of Algorithm~\ref{alg:smc} per \(c_\ell\) with \(N=4000\), \(\kappa=15\), and \(\mathcal{V}_{\mathrm{free}}\) from Table~\ref{tab:modes}, testing fresh uniform messages at level \(J_\ell\). Table~\ref{tab:modes} contrasts all three sampling regimes.

\begin{table}[tb]
\caption{Comparison of the three SMC estimation regimes (Config.: configuration, Scr.: screening, cal.: calibration, est.: estimation; \(\perp\) denotes statistical independence). Every terminal particle receives a fresh uniform \(k\)-byte message and is tested by the reference decoder.}
\label{tab:modes}
\centering\footnotesize
\setlength{\tabcolsep}{4pt}
\begin{tabular}{@{}llll@{}}
\toprule
 & Overall (\(Q\)) & Weak key (\(D_K\)) & Weak ctxt (\(D_\rho\))\\
\midrule
Fixed input & None & \(K=(x,y)\) & \(\rho=(r_1,r_2,e)\)\\
State space \(\Omega\) & \(\mathcal{S}_w^2\times\mathcal{S}_{w_r}^3\) & \(\mathcal{S}_{w_r}^3\) & \(\mathcal{S}_w^2\)\\
Free \(\mathcal{V}_{\mathrm{free}}\) & \(x,y,r_1,r_2,e\) & \(r_1,r_2,e\) & \(x,y\) (\(e\) fixed)\\
Streams & Config./cal.\(\perp\)est. & Scr.\(\perp\)cal.\(\perp\)est. & Scr.\(\perp\)cal.\(\perp\)est.\\
Grouping & \(m_{\mathrm{grp}}=1,\,G=R\) & \(G=8,\,m_{\mathrm{grp}}=8\) & \(G=8,\,m_{\mathrm{grp}}=8\)\\
\bottomrule
\end{tabular}
\end{table}

\begin{theorem}[Conditional DFR lower bounds for selected instances]\label{thm:conditional}
Fix target error level \(\alpha\in(0,1)\) and grouping \(R=G\cdot m_{\mathrm{grp}}\). Under the three-stage conditional protocol with independent streams \(\mathcal{U}_{\mathrm{scr}}\), \(\mathcal{U}_{\mathrm{cal}}\), and \(\mathcal{U}_{\mathrm{est}}\), let \(\mathcal{H}=(\mathcal{U}_{\mathrm{scr}},\mathcal{U}_{\mathrm{cal}})\) determine an ordered tuple \((c_1,\ldots,c_H)\) of \(H\) selected instances (possibly spanning multiple parameter sets, each a fixed key or a fixed encryption tuple) together with their threshold schedules, and write \(D(c_\ell)\) for the conditional DFR (\(D_K(c_\ell)\) or \(D_\rho(c_\ell)\)). For each \(\ell\in\{1,\ldots,H\}\):
\begin{enumerate}
\item Every formal conditional SMC run \(X_{\ell,r}\) (\(1\le r\le R\)) is nonnegative and satisfies \(\E[X_{\ell,r}\mid\mathcal{H}] = D(c_\ell)\).
\item Computing \(L_\ell\) via~\eqref{eq:markov} with \(\delta=\alpha/H\) guarantees simultaneous \(1-\alpha\) coverage across all \(H\) selected instances:
\[
  \Pr\Bigl(\forall \ell\in\{1,\ldots,H\},\ D(c_\ell) \ge L_\ell\Bigr) \ge 1 - \alpha.
\]
\end{enumerate}
\end{theorem}
\begin{proof}
Condition on \(\mathcal{H}\), which fixes every selected instance \(c_\ell\) and its threshold schedule \(h_1^{(\ell)}<\cdots<h_{J_\ell}^{(\ell)}=\theta_*^{(\ell)}\). On the reduced uniform state space \(\Omega_K=\mathcal{S}_{w_r}^3\) (for fixed key \(K=c_\ell\)) or \(\Omega_\rho=\mathcal{S}_w^2\) (for fixed tuple \(\rho=c_\ell\), where fixed \(e\) enters \(\varepsilon\) deterministically), each single-component bit swap in \(\mathcal{V}_{\mathrm{free}}\) is symmetric on \(A_j^{(\ell)}\) and satisfies detailed balance for the uniform law on \(\Omega_K\) or \(\Omega_\rho\). Composing the moves in Algorithm~\ref{alg:sweep} over \(\kappa\) sweeps therefore preserves the conditional uniform law at every level \(j\). By Lemma~\ref{lem:cover}, the terminal failure probability \(g_{c_\ell}(\xi)=\Pr_m(\mathrm{Dec}(C(m)+\varepsilon(c_\ell,\xi))\ne m)\) vanishes outside \(A_{J_\ell}^{(\ell)}\), so Theorem~\ref{thm:smc} yields \(\E[X_{\ell,r}\mid\mathcal{H}]=D(c_\ell)\). Because the \(R\) estimation runs use fresh independent randomness from \(\mathcal{U}_{\mathrm{est}}\perp\mathcal{H}\), Theorem~\ref{thm:markov} gives \(\Pr(L_\ell > D(c_\ell)\mid\mathcal{H})\le \alpha/H\). Taking a union bound over \(\ell=1,\ldots,H\) and averaging over \(\mathcal{H}\) establishes simultaneous coverage \(1-\alpha\).\qed
\end{proof}

\begin{remark}[Why the union bound divides by \(H\) rather than \(M\)]
Screening \(M=10^8\) candidates does \emph{not} require dividing \(\alpha\) by \(M\): Theorem~\ref{thm:conditional} conditions on Stage~1 before estimation begins, fixing \(D(c_1),\ldots,D(c_H)\) so selection cannot bias formal estimates; simultaneous coverage over all \(H\) bounds also validates highlighting the strongest bound \(\max_\ell L_\ell\). Conversely, Theorem~\ref{thm:conditional} bounds those \(H\) conditional DFRs rather than the overall average \(Q\) (certified independently by Theorem~\ref{thm:overall}).
\end{remark}

\subsection{Weak keys and comparison with total-weight variance}\label{sec:weak-key-results}

For each of HQC-1, HQC-3, and HQC-5, we screened \(M=10^8\) independent uniform keys, simultaneously recording the top \(8\) keys by single-block variance \(\Sblk(K)=\Sigma_{00}(K)\) and the top \(8\) keys from the \emph{exact same} \(10^8\) pool ranked by full-ring total error-weight variance \(\Stot(K)\)---the key-dependent variance studied by Mesnard et al.~\cite{Mesnard2026}. This yields a single matched family of \(H=48\) distinct keys evaluated under identical parameters, decoder, and SMC budgets (\(R=64\), \(G=8\), \(m_{\mathrm{grp}}=8\), \(\delta=0.01/48\), penalty \(1.53\) bits).

Across the \(10^8\) pools, \(\Sblk(K)\) ranged up to \KeyOneSblkMax\ (mean \KeyOneSblkMean) for HQC-1, \KeyThreeSblkMax\ (mean \KeyThreeSblkMean) for HQC-3, and \KeyFiveSblkMax\ (mean \KeyFiveSblkMean) for HQC-5. Crucially, the two criteria select completely disjoint keys: the strongest \(\Sblk\) weak keys exhibit only moderate total-weight variances far below the upper tail (HQC-1 pool, mean \(\pm\) standard deviation (SD): \KeyOneStotMean\(\pm\)\KeyOneStotSd, pool max \KeyOneStotMax), whereas the top \(\Stot\) keys have modest single-block variances within the bulk of the distribution.

\begin{table}[tb]
\caption{Weak keys from \(10^8\) independent keys per set (sorted by decreasing \(\log_2 L_\delta\); positions \(1\)--\(3\) and \(8\); all \(48\) in supplement). Left: \(\Sblk(K)=\Sigma_{00}(K)\). Right: same-pool \(\Stot(K)\)~\cite{Mesnard2026}. Bounds use Theorem~\ref{thm:conditional} (\(G=8, m_{\mathrm{grp}}=8\), \(\delta=0.01/48\), simultaneous \(99\%\)).}
\label{tab:weak-keys}
\centering\footnotesize\renewcommand{\arraystretch}{0.92}
\setlength{\tabcolsep}{3.6pt}
\begin{tabular}{@{}lr rrrr rrrr@{}}
\toprule
 & & \multicolumn{4}{c}{\(\Sblk\) weak keys (Top-8 of \(10^8\))} & \multicolumn{4}{c}{\(\Stot\) same-pool baseline (Top-8)}\\
\cmidrule(lr){3-6}\cmidrule(lr){7-10}
 & \# & \(\Sblk\) & \(\Stot\) & \(\log_2\bar X\) & \(\log_2 L_\delta\) & \(\Sblk\) & \(\Stot\) & \(\log_2\bar X\) & \(\log_2 L_\delta\)\\
\midrule
HQC-1 & 1 & 109.74 & 3010.5 & \(-107.74\) & \(-109.28\) & 91.24 & 3043.6 & \(-122.20\) & \(-123.75\)\\
 & 2 & 105.84 & 3016.0 & \(-109.43\) & \(-110.97\) & 88.96 & 3043.9 & \(-125.33\) & \(-126.89\)\\
 & 3 & 109.73 & 2982.6 & \(-109.76\) & \(-111.31\) & 87.80 & 3044.4 & \(-125.66\) & \(-127.22\)\\
 & 8 & 106.63 & 2998.3 & \(-113.80\) & \(-115.33\) & 85.83 & 3043.4 & \(-129.16\) & \(-130.70\)\\
\addlinespace[2pt]
HQC-3 & 1 & 172.96 & 6532.3 & \(-167.96\) & \(-169.54\) & 152.50 & 6623.1 & \(-187.85\) & \(-189.49\)\\
 & 2 & 173.01 & 6528.7 & \(-169.99\) & \(-171.59\) & 150.06 & 6626.7 & \(-190.63\) & \(-192.21\)\\
 & 3 & 173.28 & 6543.5 & \(-172.57\) & \(-174.14\) & 153.34 & 6626.7 & \(-190.91\) & \(-192.46\)\\
 & 8 & 173.10 & 6538.4 & \(-177.30\) & \(-178.86\) & 146.39 & 6626.3 & \(-196.96\) & \(-198.52\)\\
\addlinespace[2pt]
HQC-5 & 1 & 166.67 & 11020.6 & \(-233.98\) & \(-235.94\) & 150.83 & 11085.1 & \(-256.89\) & \(-258.48\)\\
 & 2 & 168.55 & 11012.7 & \(-235.91\) & \(-237.56\) & 149.27 & 11088.8 & \(-257.70\) & \(-259.27\)\\
 & 3 & 166.69 & 10957.1 & \(-239.68\) & \(-241.35\) & 150.86 & 11084.8 & \(-258.69\) & \(-260.32\)\\
 & 8 & 166.19 & 10988.8 & \(-244.05\) & \(-245.74\) & 147.41 & 11084.5 & \(-262.27\) & \(-263.94\)\\
\bottomrule
\end{tabular}
\end{table}

Table~\ref{tab:weak-keys} summarizes the certified conditional DFR lower bounds (full \(48\)-key table in \ifdefined\IncludeSupplement Section~\ref{supp:screened}\else the supplement\fi). Under \(\Sblk\), the strongest weak keys reach simultaneous \(99\%\) lower bounds of \WkOneBestLower, \WkThreeBestLower, and \WkFiveBestLower---\(17.7\), \(22.5\), and \(20.1\) bits above the specification limits and \(19.9\)--\(26.2\) bits above the unscreened medians of Table~\ref{tab:ranks}. Same-pool \(\Stot\) keys reach only \WkOneBaseBestLower, \WkThreeBaseBestLower, and \WkFiveBaseBestLower\ (\(14.5\), \(20.0\), and \(22.5\) bits weaker), with all eight \(\Sblk\) keys beating all eight \(\Stot\) keys on every set; even within \(\Stot\), the highest-DFR keys are those with larger \(\Sblk\). On HQC-1/3, the strongest \(\Sblk\) keys also exceed the overall joint SMC means (\(-120.95,-172.51\)). On HQC-5, the strongest \(\Sblk\) key (\(-235.94\) lower bound, \(-233.98\) mean) lies below the overall mean (\(-228.88\)) for two reasons: first, HQC-5's \(31\)-bit median-to-mean gap (Table~\ref{tab:ranks}) lets \(Q=\E_K[D_K(K)]\) be dominated by keys rarer than \(10^{-8}\) (reached directly by joint SMC across \(265\) levels) and by multi-block off-diagonal correlations across \(t+1=30\) failing blocks; second, while \(\bar X\) is unbiased and \(L_\delta\) is exact, lighter conditional settings (\((N,\kappa,\tau)=(4000,15,15\%)\) vs.\ \((8192,60,50\%)\); Table~\ref{tab:sensitivity}) induce right-skewed run dispersion (\(\mathrm{RSE}=35.9\%\) on key \#1) where \(64\) runs can under-sample rare modes. Overall, summing pairwise covariances across all \(n\) positions cancels intra-block positive correlations against longer lags, whereas \(\Sblk\) isolates short-range clustering within each RM block directly.

\section{Weak Ciphertexts (Screened Encryption Randomness)}\label{sec:weak-rho}

We next invert the conditioning: holding an encryption-randomness tuple \(\rho=(r_1,r_2,e)\) fixed while drawing the secret key \(K=(x,y)\) and message \(m\) uniformly at random. Under the same three-stage protocol and Theorem~\ref{thm:conditional}, we screen \(10^8\) encryption tuples per parameter set using \(\Sblk(\rho)=\max_i\Sigma_{ii}(\rho)\) and compare against the short-interval density baseline of Guo and Johansson~\cite{GuoJohansson2020} and Guan et al.~\cite{Guan2026}.

\subsection{Conditional instantiation and multi-block mechanism}\label{sec:rho-mech}

In the fixed-\(\rho\) instantiation of Theorem~\ref{thm:conditional} (Table~\ref{tab:modes}), the state space is \(\Omega_\rho = \mathcal{S}_w^2\) with uniform law over secret keys \((x,y)\); Algorithm~\ref{alg:sweep} updates \(\mathcal{V}_{\mathrm{free}}=\{x,y\}\) while keeping \((r_1,r_2,e)\) frozen. The additive error \(e\) remains fixed in \(\varepsilon=T(xr_2+yr_1+e)\), shifting block means \(\eta_i\) and flipping covariance signs inside each block according to Proposition~\ref{prop:moments}.

How does maximizing \(\Sblk(\rho)=\max_i\Sigma_{ii}(\rho)\) over a large candidate pool behave? Write \(v_0(r_1,r_2)\) for the shared single-block variance of the convolution noise \(xr_2+yr_1\) alone. From Section~\ref{sec:fast-screen}, each block \(i\) satisfies \(\Sigma_{ii}(\rho)=v_0(r_1,r_2)-4\sum_{u\in E_i}P(u)+4\sum_{u,s\in E_i}g_\rho(|u-s|)\), and any block containing zero ones of \(e\) attains \(\Sigma_{ii}(\rho)=v_0(r_1,r_2)\) directly. Across all \(3\times 10^8\) encryption tuples screened across HQC-1, HQC-3, and HQC-5, we verified that the top \(8\) candidates selected by \(\max_i\Sigma_{ii}(\rho)\) coincide \emph{identically} (8/8 overlap in every parameter set) with the top \(8\) ranked by \(v_0(r_1,r_2)\) and by the average block variance \(B^{-1}\sum_{i=0}^{B-1}\Sigma_{ii}(\rho)\). Thus \(\Sblk(\rho)\) never overfits a single block via isolated sign flips of \(e\); instead, it selects \((r_1,r_2)\) pairs whose short-range autocorrelations simultaneously inflate the error-weight variance of \emph{all \(B\) inner decoding blocks}---precisely the same mechanism that drives weak keys in Section~\ref{sec:weak-keys}.

\subsection{Weak ciphertexts and comparison with density-interval screening}\label{sec:weak-rho-results}

Guo and Johansson~\cite{GuoJohansson2020} introduced decryption-failure attacks against HQC by searching for encryption randomness whose vector \(r_2\) contains an unusually dense short cyclic interval; Guan et al.~\cite{Guan2026} formalized this filter under resource constraints, identifying classical reference window lengths \(\ell_1 = 29\), \(49\), and \(65\) for HQC-1, HQC-3, and HQC-5, respectively~\cite[Table~4]{Guan2026}.

For a direct comparison at identical pool size and SMC budget, we screened \(M=10^8\) independent uniform encryption tuples \(\rho=(r_1,r_2,e)\) per parameter set, simultaneously selecting the top \(8\) candidates ranked by \(\Sblk(\rho)\) and the top \(8\) from the \emph{exact same} pool ranked by the short-interval density statistic \(\Sden(\rho)\): the maximum number of ones \(c\) of \(r_2\) inside any cyclic window of length at most \(\ell_1\), breaking ties by smallest tightest span (inclusive coordinate length \(\le \ell_1\)) enclosing those \(c\) ones (and draw index). This forms a matched simultaneous \(99\%\) confidence family of \(H=48\) distinct tuples evaluated with Theorem~\ref{thm:conditional} (\(R=64\), \(G=8\), \(m_{\mathrm{grp}}=8\), \(\delta=0.01/48\), penalty \(1.53\) bits).

\begin{table}[tb]
\caption{Weak ciphertexts \(\rho=(r_1,r_2,e)\) from \(10^8\) draws per set (sorted by decreasing \(\log_2 L_\delta\); positions \(1\)--\(3\) and \(8\); all \(48\) in supplement). Left: \(\Sblk(\rho)\). Right: same-pool \(\Sden(\rho)\) on \(r_2\) (\(\ell_1=29,49,65\); \((c,\text{sp})\) gives max count and tightest span)~\cite{GuoJohansson2020,Guan2026}. Bounds use Theorem~\ref{thm:conditional} (\(G=8, m_{\mathrm{grp}}=8\), \(\delta=0.01/48\), simultaneous \(99\%\)).}
\label{tab:weak-rho}
\centering\footnotesize\renewcommand{\arraystretch}{0.92}
\setlength{\tabcolsep}{3.4pt}
\begin{tabular}{@{}lr rrrr rrrr@{}}
\toprule
 & & \multicolumn{4}{c}{\(\Sblk\) weak ciphertexts (Top-8 of \(10^8\))} & \multicolumn{4}{c}{\(\Sden\) same-pool baseline (Top-8)}\\
\cmidrule(lr){3-6}\cmidrule(lr){7-10}
 & \# & \(\Sblk\) & \((c,\text{sp})\) & \(\log_2\bar X\) & \(\log_2 L_\delta\) & \((c,\text{sp})\) & \(\Sblk\) & \(\log_2\bar X\) & \(\log_2 L_\delta\)\\
\midrule
HQC-1 & 1 & 109.93 & (3,24) & \(-108.96\) & \(-110.50\) & (7,24) & 100.06 & \(-116.12\) & \(-117.68\)\\
 & 2 & 108.36 & (4,28) & \(-110.30\) & \(-111.84\) & (7,28) & 92.67 & \(-122.54\) & \(-124.09\)\\
 & 3 & 108.36 & (3,15) & \(-110.74\) & \(-112.28\) & (7,26) & 92.51 & \(-123.13\) & \(-124.67\)\\
 & 8 & 105.96 & (3,17) & \(-115.16\) & \(-116.70\) & (7,28) & 87.01 & \(-128.64\) & \(-130.18\)\\
\addlinespace[2pt]
HQC-3 & 1 & 173.81 & (3,33) & \(-167.95\) & \(-169.55\) & (7,32) & 155.27 & \(-189.36\) & \(-190.92\)\\
 & 2 & 172.98 & (3,26) & \(-169.30\) & \(-170.94\) & (7,30) & 152.03 & \(-191.45\) & \(-193.00\)\\
 & 3 & 172.47 & (3,14) & \(-169.77\) & \(-171.31\) & (7,27) & 154.64 & \(-191.82\) & \(-193.37\)\\
 & 8 & 172.60 & (3,39) & \(-177.40\) & \(-179.00\) & (7,33) & 146.54 & \(-195.90\) & \(-197.50\)\\
\addlinespace[2pt]
HQC-5 & 1 & 166.75 & (3,54) & \(-233.19\) & \(-235.08\) & (7,34) & 151.93 & \(-252.02\) & \(-253.78\)\\
 & 2 & 166.46 & (3,10) & \(-233.36\) & \(-235.17\) & (7,35) & 155.87 & \(-252.79\) & \(-254.48\)\\
 & 3 & 166.71 & (4,28) & \(-237.82\) & \(-239.68\) & (7,34) & 156.31 & \(-253.73\) & \(-255.31\)\\
 & 8 & 166.53 & (3,15) & \(-242.77\) & \(-244.40\) & (7,36) & 152.62 & \(-257.09\) & \(-259.05\)\\
\bottomrule
\end{tabular}
\end{table}

Table~\ref{tab:weak-rho} reports the certified bounds (full \(48\)-tuple table in \ifdefined\IncludeSupplement Section~\ref{supp:screened}\else the supplement\fi). The strongest \(\Sblk\) weak ciphertexts reach simultaneous \(99\%\) bounds of \WrOneBestLower, \WrThreeBestLower, and \WrFiveBestLower, mirroring the weak-key bounds of Section~\ref{sec:weak-keys} (with the same HQC-5 gap below the overall mean, for the same tail-skewness and conditional-budget reasons) and beating the strongest \(\Sden\) baseline tuples (\WrOneBaseBestLower, \WrThreeBaseBestLower, \WrFiveBaseBestLower) by \(7.2\), \(21.4\), and \(18.7\) bits. Even within \(\Sden\), the lone HQC-1 tuple reaching \(-117.68\) is the one with elevated \(\Sblk=100.06\), whereas the densest \((8,26)\) tuple (outside positions \(1\)--\(3\), listed in the supplement) had \(\Sblk=89.95\) and bound \(-127.74\).

\paragraph{Unifying and extending density-interval screening.}
A dense interval of length \(\ell_1<b\) inside \(r_2\) is a special case of short-range autocorrelation: packing \(c\) ones within span \(\ell_1\) forces \(\binom{c}{2}\) pairs of ones into lags \(d<\ell_1<b\), raising \(A_{r_2}(d)\) and hence \(\Sblk(\rho)\). However, restricting attention to a single narrow window in \(r_2\) overlooks two far more abundant sources of block variance: (i) multiple separated clusters or periodic spacings within distance \(b\) in \(r_2\), and (ii) joint reinforcement between \(r_1\) and \(r_2\) through \(\chi(d)=c_{r_2}(d)c_{r_1}(d)\). Indeed, across all \(24\) screened \(\Sblk\) weak ciphertexts (\(8\) per set), short-interval counts in \(r_2\) remain ordinary (\(c=2\)--\(5\) in length \(\ell_1\), vs.\ \(c=7\)--\(8\) for \(\Sden\)), yet conditional DFRs are dramatically higher across all three security levels.

Two fairness qualifications apply to this comparison. First, Guan et al.'s reference window lengths \(\ell_1\) were optimized for much larger offline attack budgets than \(M=10^8\), and \(\Sden\) inspects only \(r_2\) at lower per-candidate cost than evaluating \(\Sblk(\rho)\) over both \(r_1\) and \(r_2\). Second, dense-interval filters in Guo and Johansson~\cite{GuoJohansson2020} also aim to concentrate key-recovery leakage per observed failure, whereas \(\Sblk(\rho)\) directly maximizes single-query conditional failure probability \(D_\rho(r)\). Our bounds measure single-query conditional probabilities on completed \(10^8\) searches and do not extrapolate to larger searches or full key-recovery cost.

\section{Coordinate Permutations and Implementation Cost}\label{sec:permutations}

Sections~\ref{sec:overall}--\ref{sec:weak-rho} established that HQC's actual DFR exceeds weight-based models and varies sharply across keys and ciphertexts due to intra-block short-range error correlations. Because permuting the \(Bb\) decoded coordinates leaves the truncated error weight \(\wt(\varepsilon)\) identically unchanged while altering how errors group into RM blocks, coordinate permutations offer both a direct test of whether block-level placement drives these failures and a candidate countermeasure.

\subsection{Permuted code layouts and random permutations}\label{sec:perm-theory}

Let \(\pi\) be a bijection (\emph{coordinate permutation} or \emph{layout}) on \(\{0,\ldots,Bb-1\}\) acting on a length-\(Bb\) vector \(u\) by \((\pi(u))[\pi(j)]=u[j]\), so \((\pi^{-1}(z))[j]=z[\pi(j)]\). In the permuted scheme suggested by Bitzer et al.~\cite[Remark~1]{Bitzer2026}, the sender places bit \(j\) of \(C(m)\) at truncated coordinate \(\pi(j)\), forming \(v=\pi(C(m))+T(s_{\mathrm{pk}}r_2+e)\), and the receiver applies \(\pi^{-1}\) to \(v+T(uy)\) before decoding. After cancellation of \(hyr_2\), the decoder receives
\[
  C(m)+\varepsilon^{(\pi)}, \qquad \varepsilon^{(\pi)} = \pi^{-1}(\varepsilon),
\]
whose total weight equals \(\wt(\varepsilon)\), while inner block \(i\in\{0,\ldots,B-1\}\) now reads the permuted coordinate set \(I_i^{(\pi)}=\{\pi(ib+r):0\le r<b\}\). Because a public bijection \(\pi\) acts solely on the public codeword \(C(m)\) inside \(v\), it leaves \((h,s_{\mathrm{pk}},u)\) and HQC's quasi-cyclic syndrome decoding (QCSD) and chosen-plaintext indistinguishability (IND-CPA) security reduction unchanged. Moreover, neither Lemma~\ref{lem:cover}, Theorems~\ref{thm:overall} and~\ref{thm:conditional}, nor Proposition~\ref{prop:moments} relies on the blocks being contiguous intervals; replacing \(\varepsilon\) by \(\varepsilon^{(\pi)}\) and \(I_i\) by \(I_i^{(\pi)}\) extends all four results verbatim to any fixed layout \(\pi\), defining \(Q^{(\pi)}\), \(D_K^{(\pi)}\), \(D_\rho^{(\pi)}\), \(\Sigma^{(\pi)}\), \(\Sblk^{(\pi)}=\max_i\Sigma_{ii}^{(\pi)}\), and intra-block lag multiplicities \(m_i^{(\pi)}(d)=|\{(u,v)\in I_i^{(\pi)}\times I_i^{(\pi)}:(v-u)\bmod n=d\}|\) in~\eqref{eq:lag-mult}.

\begin{proposition}[Uniform placement under a random permutation]\label{prop:perm}
Let \(\varepsilon\in\F_2^{Bb}\) be any random error vector (jointly over \((K,\rho)\) or conditional on a fixed key \(K=k_0\)), and let \(\Pi\) be a uniformly random permutation of \(\{0,\ldots,Bb-1\}\) independent of \(\varepsilon\). For every \(a\) with \(\Pr(\wt(\varepsilon)=a)>0\), conditional on \(\wt(\varepsilon)=a\), the permuted error \(\Pi^{-1}(\varepsilon)\) is uniformly distributed over all \(\binom{Bb}{a}\) weight-\(a\) vectors in \(\F_2^{Bb}\).
\end{proposition}
\begin{proof}
Fix any pattern \(e_0\in\F_2^{Bb}\) of weight \(a\). For any target weight-\(a\) pattern \(e_1\), exactly \(a!\,(Bb-a)!\) of the \((Bb)!\) permutations \(\Pi\) satisfy \(\Pi^{-1}(e_0)=e_1\) (equivalently mapping \(\supp(e_1)\) onto \(\supp(e_0)\)), giving probability \(a!(Bb-a)!/(Bb)!=\binom{Bb}{a}^{-1}\) independent of \(e_0\). Averaging over \(\varepsilon\) conditional on \(\wt(\varepsilon)=a\) proves the claim.\qed
\end{proof}

Proposition~\ref{prop:perm} guarantees radial symmetry unconditionally, reducing a DFR upper bound to bounding the tail of \(\wt(\varepsilon)\); it does not validate weight approximations in Model~2 or establish a DFR upper bound by itself.

Sampling a fresh permutation for every ciphertext requires seed expansion and runtime shuffling at both sender and receiver. Can a single \emph{fixed public permutation} \(\pi\), chosen once and stored by all parties with zero ciphertext expansion, suppress the block-level clustering mechanism? Proposition~\ref{prop:perm} does not apply to a fixed \(\pi\), because the layout is known to every adversary and every error maps deterministically. Yet~\eqref{eq:lag-mult} explains what changes at the second-moment level: the original contiguous blocks concentrate all \(b(b-1)\) ordered intra-block pairs onto the \(2(b-1)\) short cyclic lags \(1\le \tilde d<b\) (where \(\tilde d=\min(d,n-d)\)) with triangular weights \(m_i(d)=b-\tilde d\) up to \(b-1\) and average multiplicity \(b/2\) over those active lags. A typical fixed permutation \(\pi\) spreads the same \(b(b-1)\) pairs across nearly all \(n-1\) nonzero ring lags, reducing the average multiplicity over active lags to about \(b(b-1)/(n-1)\approx 8.3\), \(11.4\), and \(7.1\) for HQC-1, HQC-3, and HQC-5. Although blocks are no longer translates of one another (so \(\Sigma_{00}^{(\pi)},\ldots,\Sigma_{B-1,B-1}^{(\pi)}\) vary slightly across blocks), no short-range autocorrelation peak can concentrate inside any block.

\subsection{Dispersion collapse and paired conditional tests}\label{sec:perm-paired}

To test this mechanism empirically with the layout fully known during screening, we evaluated \(\Sblk^{(\pi)}(K)=\max_i\Sigma_{ii}^{(\pi)}(K)\) across the same \(2\times 10^6\) independently drawn keys per parameter set under four layouts: the original contiguous order and three fixed public permutations \(\pi_1,\pi_2,\pi_3\) sampled uniformly once in advance per parameter set.

\begin{table}[!htbp]
\caption{Dispersion of the largest single-block variance \(\Sblk^{(\pi)}(K)=\max_i\Sigma_{ii}^{(\pi)}(K)\) across the same \(2\times 10^6\) independent keys per parameter set under the original contiguous layout and three fixed public permutations \(\pi_1,\pi_2,\pi_3\) (SD: standard deviation; Rel.\ SD \(=\) SD\(/\)Mean).}
\label{tab:perm-dispersion}
\centering\footnotesize\renewcommand{\arraystretch}{0.90}
\begin{tabular}{@{}llrrrr@{}}
\toprule
 & Layout & Mean & Std.\ dev. & Rel.\ SD & Max\\
\midrule
HQC-1 & Original & 86.287 & 2.55688 & 2.9632\% & 105.110\\
 & Fixed \(\pi_1\) & 86.648 & 0.07744 & 0.0894\% & 87.321\\
 & Fixed \(\pi_2\) & 86.646 & 0.07723 & 0.0891\% & 87.279\\
 & Fixed \(\pi_3\) & 86.647 & 0.07734 & 0.0893\% & 87.202\\
\addlinespace[2pt]
HQC-3 & Original & 147.530 & 3.33406 & 2.2599\% & 168.512\\
 & Fixed \(\pi_1\) & 147.900 & 0.07556 & 0.0511\% & 148.444\\
 & Fixed \(\pi_2\) & 147.899 & 0.07527 & 0.0509\% & 148.481\\
 & Fixed \(\pi_3\) & 147.900 & 0.07538 & 0.0510\% & 148.480\\
\addlinespace[2pt]
HQC-5 & Original & 149.688 & 2.36870 & 1.5824\% & 166.032\\
 & Fixed \(\pi_1\) & 149.970 & 0.05070 & 0.0338\% & 150.415\\
 & Fixed \(\pi_2\) & 149.970 & 0.05065 & 0.0338\% & 150.391\\
 & Fixed \(\pi_3\) & 149.970 & 0.05061 & 0.0337\% & 150.351\\
\bottomrule
\end{tabular}
\end{table}

\begin{figure}[!htbp]
\centering
\includegraphics[width=0.76\textwidth]{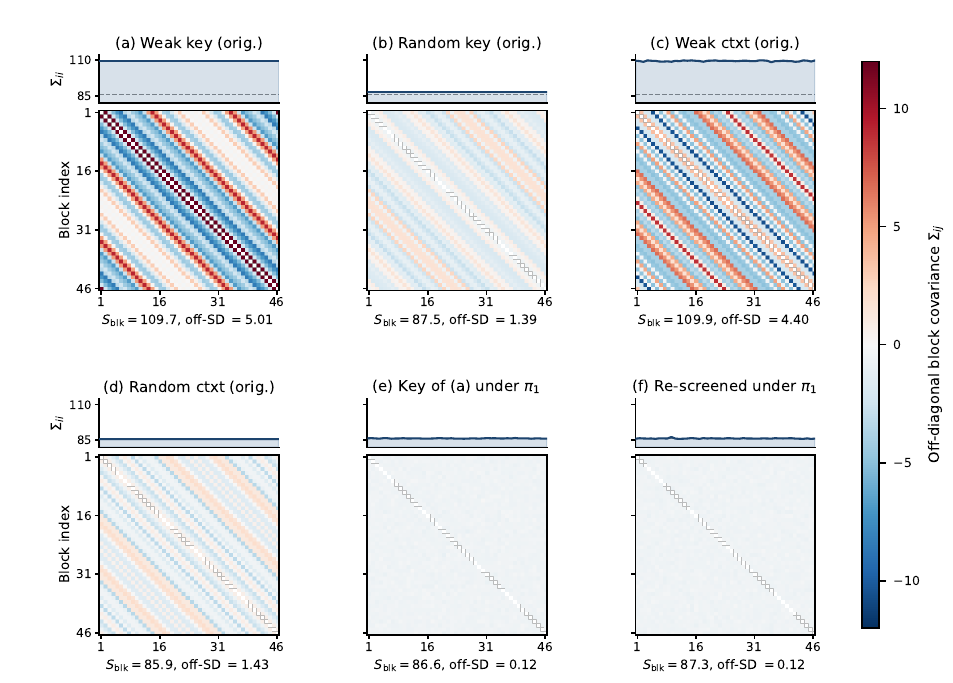}
\caption{Exact block covariances \(\Sigma^{(\pi)}\) (off-diagonal, scale \([-12,12]\); off-SD is the off-diagonal standard deviation; axes show \(1\)-based block indices) with aligned diagonal variances \(\Sigma_{ii}^{(\pi)}\) above each panel (dashed: HQC-1 mean \(86.29\)). Top: (a) Stage~1 top-\(\Sblk\) weak key, (b) random key, (c) Stage~1 top-\(\Sblk\) weak ciphertext. Bottom: (d) random ciphertext, (e) key of (a) under \(\pi_1\), (f) the key of largest \(\Sblk^{(\pi_1)}\) among the \(2\times 10^6\) keys of Table~\ref{tab:perm-dispersion} under \(\pi_1\).}
\label{fig:covariance}
\end{figure}

Table~\ref{tab:perm-dispersion} shows a sharp collapse: across HQC-1/3/5, relative standard deviations drop from \PermOneRelPlain, \PermThreeRelPlain, and \PermFiveRelPlain\ to about \PermOneRelFixed, \PermThreeRelFixed, and \PermFiveRelFixed\ under \(\pi_1,\pi_2,\pi_3\) (\(33\)--\(47\times\) lower), with every permuted \(2\times 10^6\)-key maximum barely above the mean (the \(0.3\)--\(0.4\) upward shift in the mean comes from taking the maximum over \(B\) slightly unequal blocks). Figure~\ref{fig:covariance} visualizes this mechanism directly on HQC-1: compared with random controls~(b,d), the Stage~1 top-\(\Sblk\) weak key~(a) and weak ciphertext~(c) from Sections~\ref{sec:weak-keys}--\ref{sec:weak-rho} show both elevated diagonal block variances \(\Sigma_{ii}\) and strong off-diagonal bands. Panel~(e) is that same weak key under \(\pi_1\). Panel~(f) is the key of largest \(\Sblk^{(\pi_1)}\) among the \(2\times 10^6\) keys of Table~\ref{tab:perm-dispersion} under \(\pi_1\). Both the elevated diagonals and the off-diagonal bands vanish in~(e) and~(f).

Next, fixing \(\pi_1\), we ran paired conditional SMC (\(R=64\), \(N=4000,\kappa=15\) per layout, comparing arithmetic means) on nine instances per parameter set chosen before SMC: (i) the four keys with highest Stage-1 \(\Sblk\) score from \(10^8\) (Section~\ref{sec:weak-keys}), (ii) the top three keys from a renewed \(\Sblk^{(\pi_1)}\) search over \(2\times 10^6\) keys under \(\pi_1\) (an unstructured \(\pi_1\) lacks Section~\ref{sec:fast-screen}'s short-range window, though the \(33\)--\(47\times\) SD collapse already keeps extreme quantiles tightly concentrated), (iii) one random key, and (iv) the Stage-1 top-\(\Sblk\) ciphertext from \(10^8\) (Section~\ref{sec:weak-rho}; original means \(-108.96\), \(-167.95\), \(-238.34\)).

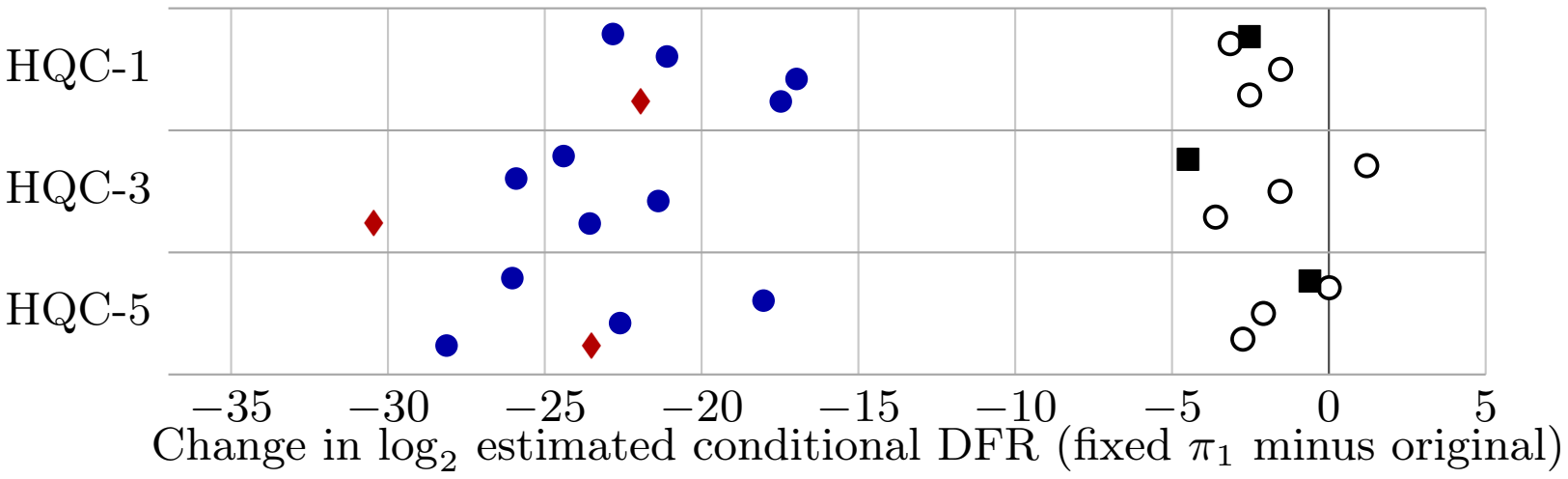
\begin{figure}[!htbp]
\centering
\begin{tikzpicture}[x=0.2150cm,y=.22cm,font=\small]
\foreach \x in {-35,-30,-25,-20,-15,-10,-5,0,5}{
  \draw[black!22] (\x,0) -- (\x,11.4);
  \node[below] at (\x,0) {\(\x\)};
}
\draw[black!70] (0,0) -- (0,11.4);
\foreach \y/\name in {9.5/1,5.7/3,1.9/5} \node[anchor=east] at (-37,\y) {HQC-\name};
\foreach \y in {0,3.8,7.6,11.4} \draw[black!35] (-37,\y) -- (5,\y);
  \fill[blue!65!black] (-22.827,10.60) circle (2.2pt);
  \fill[blue!65!black] (-21.103,9.90) circle (2.2pt);
  \fill[blue!65!black] (-16.972,9.20) circle (2.2pt);
  \fill[blue!65!black] (-17.474,8.50) circle (2.2pt);
  \draw[black,fill=white,line width=.7pt] (-3.146,10.30) circle (2.1pt);
  \draw[black,fill=white,line width=.7pt] (-1.538,9.50) circle (2.1pt);
  \draw[black,fill=white,line width=.7pt] (-2.525,8.70) circle (2.1pt);
  \node[inner sep=0pt] at (-2.528,10.50) {\(\scriptstyle\blacksquare\)};
  \node[inner sep=0pt,red!70!black] at (-21.934,8.50) {\(\scriptstyle\blacklozenge\)};
  \fill[blue!65!black] (-24.399,6.80) circle (2.2pt);
  \fill[blue!65!black] (-25.912,6.10) circle (2.2pt);
  \fill[blue!65!black] (-21.381,5.40) circle (2.2pt);
  \fill[blue!65!black] (-23.566,4.70) circle (2.2pt);
  \draw[black,fill=white,line width=.7pt] (1.207,6.50) circle (2.1pt);
  \draw[black,fill=white,line width=.7pt] (-1.557,5.70) circle (2.1pt);
  \draw[black,fill=white,line width=.7pt] (-3.613,4.90) circle (2.1pt);
  \node[inner sep=0pt] at (-4.487,6.70) {\(\scriptstyle\blacksquare\)};
  \node[inner sep=0pt,red!70!black] at (-30.447,4.70) {\(\scriptstyle\blacklozenge\)};
  \fill[blue!65!black] (-26.034,3.00) circle (2.2pt);
  \fill[blue!65!black] (-18.025,2.30) circle (2.2pt);
  \fill[blue!65!black] (-22.598,1.60) circle (2.2pt);
  \fill[blue!65!black] (-28.131,0.90) circle (2.2pt);
  \draw[black,fill=white,line width=.7pt] (0.011,2.70) circle (2.1pt);
  \draw[black,fill=white,line width=.7pt] (-2.086,1.90) circle (2.1pt);
  \draw[black,fill=white,line width=.7pt] (-2.740,1.10) circle (2.1pt);
  \node[inner sep=0pt] at (-0.603,2.90) {\(\scriptstyle\blacksquare\)};
  \node[inner sep=0pt,red!70!black] at (-23.504,0.90) {\(\scriptstyle\blacklozenge\)};
\node at (-15.0,-2.3) {Change in \(\log_2\) estimated conditional DFR (fixed \(\pi_1\) minus original)};
\end{tikzpicture}
\caption{Paired conditional DFR changes under fixed public permutation \(\pi_1\) minus the original layout (\(\log_2\) ratio of arithmetic means over \(64\) runs each). Filled blue circles: four keys with highest Stage-1 \(\Sblk\) score from \(10^8\); open circles: top three keys re-screened under \(\pi_1\) from \(2\times 10^6\); black square: independently drawn random key; red diamond: Stage-1 top-\(\Sblk\) weak ciphertext from \(10^8\). Vertical offsets separate nearby points.}
\label{fig:paired}
\end{figure}

In Figure~\ref{fig:paired}, all \(12\) original-layout weak keys dropped by \PermPairedMinDrop\ to \PermPairedMaxDrop\ bits under \(\pi_1\), and the three Stage-1 top-\(\Sblk\) ciphertexts dropped by \PermPairedWeakRhoDropOne, \PermPairedWeakRhoDropThree, and \PermPairedWeakRhoDropFive\ bits---all returning near the fixed-layout overall means (\(-130.90\), \(-198.49\), \(-262.02\); Table~\ref{tab:fixed-joint} below). Renewed screening under \(\pi_1\) stayed tightly clustered around \(-130.8\), \(-198.4\), and \(-262.1\) (including two small upward moves of \(+1.21\) and \(+0.01\) bits from already-low original estimates). Because these cases include selected extremes, the decrease count is not a population fraction; \(\pi_1\)-aware ciphertext screening remains open.

\subsection{Overall DFR under one fixed public layout}\label{sec:perm-overall}

We then applied joint SMC (Theorem~\ref{thm:overall}) directly under the fixed layout \(\pi_1\) for all three parameter sets, keeping the same \((N,\kappa,\tau)\) settings from Table~\ref{tab:formal}, calibrating fresh threshold schedules (\(J=54,209,269\)), and allocating \(R=379,160,78\) runs under the same nominal proposal budget. We also validated the permuted-layout engine against direct Monte Carlo at elevated weights \((80,89)\), \((122,135)\), and \((157,175)\) (\(262{,}144\) trials vs.\ \(64\) SMC runs each; largest difference \(1.83\) combined standard errors, on HQC-3: \(0.12093\%\) vs.\ \(0.13360\%\)\ifdefined\IncludeSupplement; Table~\ref{tab:direct-extra}\fi). Taking \(\delta=1/300\) gives a separate simultaneous \(99\%\) confidence family for the three fixed-layout lower bounds.

\begin{table}[tb]
\caption{Overall joint SMC: original layout vs.\ fixed public permutation \(\pi_1\) (\(\log_2\) arithmetic means; Change = Fixed minus Original; RSE and simultaneous \(99\%\) bounds at \(\delta=1/300\) refer to \(\pi_1\)).}
\label{tab:fixed-joint}
\centering\footnotesize\renewcommand{\arraystretch}{0.92}
\begin{tabular}{@{}lrrrrrr@{}}
\toprule
 & Limit & Original & Fixed (\(\pi_1\)) & Change & RSE & 99\% LB\\
\midrule
HQC-1 & \(-127\) & \(-120.95\) & \(-130.90\) & \(-9.95\)  & \(1.08\%\) & \(-130.96\)\\
HQC-3 & \(-192\) & \(-172.51\) & \(-198.49\) & \(-25.98\) & \(2.22\%\) & \(-198.60\)\\
HQC-5 & \(-256\) & \(-228.88\) & \(-262.02\) & \(-33.14\) & \(4.27\%\) & \(-262.24\)\\
\bottomrule
\end{tabular}
\end{table}

Table~\ref{tab:fixed-joint} shows large reductions in the unbiased point estimates across all three security levels: \(9.95\) bits (about \(10^3\times\)) for HQC-1, \(25.98\) bits for HQC-3, and \(33.14\) bits for HQC-5, placing all three point estimates \(2.1\)--\(5.0\) bits below the specification's radial-symmetry Model~2 estimates (reflecting conservative upper-bounding steps in Model~2, including tie handling, though our SMC estimates cannot certify an upper bound) and below their targets, with tight relative standard errors (\(1.08\%\)--\(4.27\%\)).

\subsection{Implementation cost for KEM and PKE}\label{sec:performance}

Although a fixed public permutation adds zero ciphertext bytes, both sides must permute \(Bb\) bits in constant time. Because \(\pi\) is public, both our 256-bit vector-instruction (AVX2) Bene\v{s} bit-permutation network~\cite{Benes1964} (\(48.5\), \(102.1\), \(155.5\)~KiB of masks and offsets for HQC-1/3/5---modest on servers, non-trivial on constrained targets) and fixed lookup tables make only secret-independent memory accesses. We compared both against two fresh-permutation prototypes expanding a public \(32\)-byte seed with AES-256 counter mode (AES-256-CTR) into a Fisher--Yates shuffle (via lookup tables or byte-expanded swaps). A Fisher--Yates shuffle avoids secret-dependent timing leakage only for a \emph{public} seed (adding \(32\) ciphertext bytes unless derived solely from public FO salt), and a \(256\)-bit seed spans at most \(2^{256}\ll(Bb)!\) layouts, so Proposition~\ref{prop:perm} covers the idealized uniform model rather than these pseudorandom-generator (PRG) prototypes. Benchmarks ran on one Intel Xeon Gold~6133 core (GCC~8.5, OpenSSL~1.1.1k), rotating over \(16\) keys with balanced within-batch order and verifying outputs outside timed intervals\ifdefined\IncludeSupplement\ (Section~\ref{supp:timing})\fi.

\begin{table}[tb]
\caption{AVX2 KEM and standalone PKE timings on Xeon Gold~6133: median \(\mu\mathrm{s}\) for original unpermuted HQC (Orig.) and median within-batch overhead (KEM: \(72\) batches for Orig./Fixed-Network, \(36\) per Fresh variant; PKE: \(120\) matched batches of \(128\) calls; Fixed Tables benchmarked for PKE only).}
\label{tab:timings}
\centering\footnotesize
\renewcommand{\arraystretch}{0.90}
\setlength{\tabcolsep}{4pt}
\begin{tabular}{@{}lllrrrrr@{}}
\toprule
 & & & & \multicolumn{2}{c}{Fixed} & \multicolumn{2}{c}{Fresh}\\
\cmidrule(lr){5-6}\cmidrule(lr){7-8}
 & Scheme & Operation & Orig.\ (\(\mu\mathrm{s}\)) & Network & Tables & Tables & Swaps\\
\midrule
HQC-1 & KEM & Encapsulate & 58.55  & 9.08\%  & ---     & 163.46\% & 132.44\%\\
      &     & Decapsulate & 143.45 & 7.47\%  & ---     &  92.52\% &  62.95\%\\
      & PKE & Encrypt     & 48.36  & 12.78\% & 53.50\% & 207.44\% & 168.54\%\\
      &     & Decrypt     & 40.12  & 14.97\% & 64.77\% & 284.79\% & 201.91\%\\
\addlinespace[2pt]
HQC-3 & KEM & Encapsulate & 133.96 & 7.31\%  & ---     & 150.47\% & 128.42\%\\
      &     & Decapsulate & 314.30 & 6.50\%  & ---     &  94.40\% &  63.13\%\\
      & PKE & Encrypt     & 115.72 & 10.80\% & 45.29\% & 184.76\% & 158.67\%\\
      &     & Decrypt     & 77.00  & 16.04\% & 68.33\% & 334.33\% & 236.14\%\\
\addlinespace[2pt]
HQC-5 & KEM & Encapsulate & 266.12 & 5.36\%  & ---     & 120.53\% &  97.73\%\\
      &     & Decapsulate & 614.49 & 4.87\%  & ---     &  77.68\% &  50.39\%\\
      & PKE & Encrypt     & 241.56 &  7.98\% & 34.88\% & 141.96\% & 123.27\%\\
      &     & Decrypt     & 159.97 & 11.82\% & 52.78\% & 263.54\% & 184.90\%\\
\bottomrule
\end{tabular}
\end{table}

Table~\ref{tab:timings} separates KEM and PKE costs: a fixed Bene\v{s} network adds \(4.87\%\)--\(9.08\%\) for KEM and \(7.98\%\)--\(16.04\%\) for PKE (vs.\ \(34.88\%\)--\(68.33\%\) for fixed PKE tables). Fresh per-call swaps remain far costlier: \(97.73\%\)--\(132.44\%\) for KEM encapsulation, \(50.39\%\)--\(63.13\%\) for decapsulation (which reuses the layout during re-encryption), and \(123.27\%\)--\(236.14\%\) for standalone PKE.

\subsection{Security interpretation and limits}\label{sec:perm-limits}

These results establish two findings and one boundary. First, because permuting the \(Bb\) decoded coordinates preserves \(\wt(\varepsilon)\) bit-for-bit, the \(10\)--\(33\) bit reduction in our unbiased joint SMC point estimates isolates \emph{block-level spatial clustering} as a primary driver of why unpermuted HQC exceeds its limits. Second, a fixed public Bene\v{s} permutation adds zero ciphertext bytes, incurs \(5\)--\(9\%\) KEM overhead, and suppresses the second-moment clustering captured by \(\Sblk\) even when public during screening. Third, \emph{neither a lower point estimate nor a smaller one-sided lower bound proves a DFR upper bound}: our finite-sample guarantee cannot exclude rare failure modes missed by the Markov chain, higher-order correlations tailored to a specific \(\pi\), or variation across choices of \(\pi\). Certifying that permuted HQC meets its target DFR remains open.

\section{Conclusion and Open Problems}\label{sec:conclusion}

HQC's DFR cannot be predicted from total error weight alone. Using fixed-level SMC with the official reference decoder on fresh uniform messages, we certified simultaneous \(99\%\) overall DFR lower bounds of \(2^{-121.38}\), \(2^{-172.72}\), and \(2^{-229.48}\) for HQC-1/3/5, exceeding the specification limits by \(5.62\), \(19.28\), and \(26.52\) bits. Exact block moments explain this gap: the largest single-block variance \(\Sblk=\max_i\Sigma_{ii}\) ranks unscreened conditional DFRs with Spearman correlations \(0.904\)--\(0.965\), screens \(10^8\) candidates per set in minutes, and certifies weak keys (up to \WkOneBestLower, \WkThreeBestLower, \WkFiveBestLower) and weak ciphertexts (up to \WrOneBestLower, \WrThreeBestLower, \WrFiveBestLower) surpassing same-pool \(\Stot\)~\cite{Mesnard2026} and \(\Sden\)~\cite{GuoJohansson2020,Guan2026} baselines. Permuting the \(Bb\) decoded coordinates preserves \(\wt(\varepsilon)\) yet collapses \(\Sblk\) dispersion, suppresses paired weak instances, and lowers overall DFR point estimates by about \(10\), \(26\), and \(33\) bits at \(5\)--\(9\%\) KEM overhead.

\paragraph{Open problems.}
Three questions remain: (1) deriving \emph{upper} confidence bounds via SMC near \(2^{-127}\)--\(2^{-256}\) by controlling variance and mixing; (2) establishing whether a fixed public permutation admits an analytical DFR upper bound like a fresh random permutation (Proposition~\ref{prop:perm}), or admits higher-order structure beyond block covariances; and (3) turning the monotonicity between \(\Sblk\) and conditional DFR into a quantitative analytical link from block covariances to decoding failure probabilities.

\section*{Disclosure}
During the preparation of this work, the authors used ChatGPT (GPT5.5, GPT5.6, GPT6 Astra, and GPT6.2 Astra), Gemini 4 Neon, and Grok 4.7 for language polishing, assistance with code implementation, and assistance in checking mathematical proofs and derivations. All AI-assisted output was carefully reviewed, verified, tested where applicable, refined, and substantially modified by the authors. The authors are responsible for the correctness and originality of all content.

\ifdefined\IncludeSupplement
\clearpage
\appendix
\renewcommand{\theHsection}{app.\Alph{section}}
\section*{Supplementary material}
\section{Checking the calculations}\label{supp:checks}
\subsection{When the six-bit estimate is zero}\label{supp:six}
Here is one way to reproduce the zero probabilities in the
six-bit example without simulation. Let \(C\) count the strings
passing the first test. It has the binomial law with eight
trials and success probability \(1/4\). If \(C=0\) the estimate
is zero. Given \(C=c>0\), the four bits after the prefix in
each survivor are independent fair bits, also independent
across survivors. Thus all \(16^c\) ordered lists of suffixes
are equally likely.
\par

For each suffix, list the possible results of an update.
For example, with one bit redrawn there are eight equally
likely choices of position and new bit. Classify each result
as a rejection at the second test or as a survivor with
\(i=0,1,2\) ones in its last two bits. Averaging the resulting
four probabilities over the \(c\) parents gives the law for
one new slot, since its parent is chosen uniformly. Conditional
on the list of parents, the eight slots are independent.
Their four counts therefore have a multinomial distribution.
When summing over possible parent lists we can combine lists
that give the same four probabilities.
\par

Let \(n_i\) denote the number of survivors of type \(i\) and
let \(d=n_0+n_1+n_2\). If \(d=0\) the estimate is again zero.
Otherwise the probability that a single final slot gives six
zeros is \(q=(n_0r_0+n_1r_1+n_2r_2)/d\), where \(r_i\) is the
chance of getting two zeros from a parent of type \(i\).
The three values \((r_0,r_1,r_2)\) are \((1,0,0)\) with no
update, \((1/2,1/4,0)\) with one bit redrawn, and
\((1/4,1/4,1/4)\) with both bits redrawn. In particular,
the middle rule turns \(01\) or \(10\) into \(00\) only
if we pick the bit equal to one and redraw it as zero.
The conditional probability of a zero estimate is
\((1-q)^8\). Averaging over the counts, parent lists and
\(C\), including the two ways to stop early, gives the
values in Section~\ref{sec:unbiased}.
\par

\subsection{Why we sample a whole message}\label{supp:ties}
Our tie in Section~\ref{sec:code} is resolved correctly for
\(64/256=1/4\) of the sent bytes. Could we simulate such a
tie by declaring the byte correct with probability \(1/4\)?
Lemma~6.2 of the specification~\cite{HQC51} considers a uniform
sent byte and an independent error that is uniform given its
weight. Fix a received block with \(r\) columns tied at minimum
distance. Suppose we are told that one of them was sent.
Each of the \(r\) columns is then equally likely to have been
sent, since each requires an error of the same weight. A
deterministic choice among them based only on the received block
is correct with probability \(1/r\) under those conditions.
Our example fixes one error pattern, so we counted the correct
decisions directly.
\par

Even an exact probability of a correct decision for each block
would leave a second question. Which blocks are wrong on the
\emph{same} message, and which bytes does the outer decoder see?
For HQC-1, varying a 16-byte message produces only \(256^{16}\)
different lists of 46 transmitted bytes, out of the \(256^{46}\)
lists that independent uniform bytes could produce. The individual
probabilities alone cannot justify treating the 46 decisions
as independent. We draw one
message for the entire word and run both decoding stages.
This also lets us use the error as generated, without assuming
that it is uniform given its weight.
\par

\subsection{Random draws and implementation tests}
The probability calculations in Sections~\ref{sec:smc}
and~\ref{sec:overall} assume independent random draws whenever
the algorithm calls for them. The simulations use reproducible
pseudorandom streams. For joint SMC we derive the seed of
each PCG64 stream with SHAKE256 from a master seed, a parameter
or case identifier, the purpose of the stream and a run index.
Separate streams supply the final messages and the particle
simulation. Calibration runs use a different master seed. These
choices let us repeat a run by its index even if the order
of execution changes. They do not prove independence of the
pseudorandom outputs.
\par

In a joint run NumPy's PCG64 generator supplies the draws for
initial supports, copying and the seeds for the updates. Each
level takes one 64-bit seed for a C++ \texttt{mt19937\_64}
generator shared by the successive moves at that level.
To draw an index from \(0,\ldots,d-1\), the update discards
words less than \(2^{64}\bmod d\) and takes the remainder
of the first remaining word modulo \(d\). The retained range
has length divisible by \(d\), so each residue occurs equally
often. When drawing a zero position, we repeat this draw over
all \(n\) positions until we hit a zero. Once the proposed swap
has been tested against the score threshold, either outcome
completes the move.
\par

A rejected swap is easy to implement incorrectly. A change
to \(x\), for instance, can affect many bits of \(x r_2\)
and hence several block scores. We recomputed the error by
cyclic multiplication and the score by direct signed sums
after proposing each of 360 swaps. We used six starting particles
for each of the six configurations, the three parameter sets
with and without a fixed permutation.
For each particle and vector we tested two swaps. Setting the
threshold equal to the proposed score had to accept that swap.
Setting it two points above the proposed score had to reject
the swap and restore the entire particle, byte for byte. All
360 tests passed. These are tests of the two branches in
the code. In 183 of the 360 tests the input particle already
met the assigned threshold.
\par

We then used the same 360 pairs of states to test moves
starting on or above the threshold, as required by
Algorithm~\ref{alg:sweep}. For each pair we set the threshold
to the lower of the two scores. Both directions must then
succeed. For the 286 pairs with different scores we also
started at the higher score and set the threshold equal to
it. The move to the lower score must then be rejected.
All 720 accepted moves and all 286 rejections produced
the expected state, including the stored error and score.
\par

We also replayed the first joint estimation run in
Table~\ref{tab:formal} for each parameter set, using its original
thresholds and random streams in the implementation used for
the permutation experiments. At every one of the \(51+204+265=520\)
levels, we recovered the recorded counts of survivors, accepted
moves per vector and distinct initial ancestors. Each replay
gave the same failure count and the same SHA-256 digest of the
sent and decoded messages as the original. The replays check
reproducibility. We counted each original run only once.
\par

To test the moment formulas we used rings of length
\(7,8,9,11\) and block lengths \(2,2,3,3\), respectively.
The triples \((\wt(x),\wt(r_1),\wt(e))\) were \((2,1,1)\),
\((2,2,2)\), \((2,1,2)\) and \((1,2,1)\) in the same order.
Here \(y\) has the weight of \(x\) and \(r_2\) that of \(r_1\).
For each ring we fixed one key and enumerated every possible
encryption tuple. We then fixed one encryption tuple and
enumerated every key. Across the eight tests we generated
61,128 errors with multiplicities. The replication data give
the fixed supports for these small rings. We compared the enumerated
block means, block covariances and full weight variances with
their formulas. The largest absolute difference was below
\(10^{-12}\) in floating-point arithmetic. An independent
calculation with rational numbers gave exact agreement, using
the weight of \(e\) in its own factor of~\eqref{eq:parity}.
At full size we checked the block summation separately. For six block pairs in each of the two conditional
experiments for each of the four parameter sets, we summed
the bit covariances term by term. All 48 comparisons agreed
within \(2\cdot10^{-9}\).
\par

\subsection{From integer counts to a log lower bound}\label{supp:integers}
For a run with \(N\) particles and \(J\) levels, the counts
alone suffice to recover \(X\). Let \(c_j\) count survivors at
level \(j\) and let \(f\) count incorrect messages at the end.
Then \(X=f\prod_{j=1}^{J} c_j/N^{J+1}\). If the run stops
because nobody survives, \(X=0\) regardless of the missing
counts. We keep zeros when forming means and products. In
particular, a zero product gives a zero bound and has no finite
logarithm.
\par

To round a positive lower bound down to \(0.01\) bit, we first
write \(\delta\prod_{r=1}^R X_r=u/v\) with positive integers
\(u,v\). This also works for the product of group averages in
Theorem~\ref{thm:markov}, with \(G=8\). We use a floating-point
logarithm to suggest an integer \(k\) and check that
\[
       2^{kR}\,v^{100}\ \le\ u^{100}\ <\ 2^{(k+1)R}\,v^{100}.
\]
Moving negative powers of two to the other side makes both
comparisons integer comparisons. Taking logarithms gives
\(k/100\le\log_2 L_\delta<(k+1)/100\). Thus even if the
suggested \(k\) is wrong, the check tells us which way to
adjust it.
\par

\section{Further results for the joint estimator}\label{supp:validation}
\subsection{Checks where direct simulation is possible}
The first 32 joint runs in the increased-weight HQC-1 check
used \(32\cdot8192=262{,}144\) initial particles. They gave
\(0.21091\%\) with a standard error of \(0.00171\) percentage
points. The difference from direct sampling was \(0.05\)
combined standard errors. The 256-run result in
Section~\ref{sec:validation} includes all 32. The two estimates
therefore describe the same experiment at different stages.
Extending the run count reduced the estimated standard error of
SMC. The uncertainty in the comparison now comes almost entirely
from direct sampling.
\par

For the additional comparisons we increased the weights enough
to observe failures while keeping the ring and both codes fixed.
We first ran 4096 direct trials at each of the ten settings.
The counts ranged from one to twelve failures. At a rate of
one failure per thousand, for example, 262,144 trials would
give about 262 failures and a relative standard error of
roughly \(1/\sqrt{262}\), or \(6\%\). We fixed this larger
budget for each comparison and excluded the preliminary
trials from the estimates.
\par

For the nine additional checks in Table~\ref{tab:direct-extra}
we tested the error computation before starting the comparison.
For each setting we took 32 particles, recomputed their errors
by a separate routine and compared the results bit for bit.
We repeated the comparison after two sweeps, giving 576 checks.
We also verified on 288 inputs that recompiling for the
increased weights left the decoded messages unchanged.
These tests use separate draws from the ones in the table.
\par

\begin{table}[tb]
\caption{Checks at the increased weights in
Section~\ref{sec:validation}. Each row uses 262,144 direct
trials and 64 SMC runs with 2048 particles and \(J\) levels.
The Hits column counts failures in direct sampling. Both DFRs are in
percent, with standard errors in percentage points. The last
column is SMC minus direct, divided by their combined standard
error. Public uses joint sampling
with the fixed permutation for that parameter set. The other
rows hold a single key or tuple fixed and use no permutation.}
\label{tab:direct-extra}
\centering
\small
\setlength{\tabcolsep}{3.5pt}
\begin{tabular}{@{}llrrrrrrr@{}}
\toprule
& Test & \(J\) & Hits & Direct & SE & SMC & SE & Gap\\
\midrule
HQC-1 & Key & 3 & 586 & 0.22354 & 0.00922 & 0.21221 & 0.00248 & \(-1.19\)\\
& Tuple & 3 & 572 & 0.21820 & 0.00911 & 0.21596 & 0.00245 & \(-0.24\)\\
& Public & 3 & 553 & 0.21095 & 0.00896 & 0.20938 & 0.00230 & \(-0.17\)\\
\midrule
HQC-3 & Key & 4 & 360 & 0.13733 & 0.00723 & 0.13174 & 0.00185 & \(-0.75\)\\
& Tuple & 3 & 367 & 0.14000 & 0.00730 & 0.13503 & 0.00181 & \(-0.66\)\\
& Public & 3 & 317 & 0.12093 & 0.00679 & 0.13360 & 0.00145 & \(+1.83\)\\
\midrule
HQC-5 & Key & 3 & 625 & 0.23842 & 0.00953 & 0.22667 & 0.00270 & \(-1.19\)\\
& Tuple & 3 & 617 & 0.23537 & 0.00946 & 0.21807 & 0.00252 & \(-1.77\)\\
& Public & 3 & 590 & 0.22507 & 0.00926 & 0.21777 & 0.00231 & \(-0.76\)\\
\bottomrule
\end{tabular}
\end{table}
\par

For a fraction \(\hat p\) of failures in \(m\) independent
direct trials, we estimate the standard error by
\(\sqrt{\hat p(1-\hat p)/m}\). For \(R\) SMC outputs we use
\[
 \widehat{\mathrm{SE}}(\bar X)
 =\sqrt{\frac{\sum_{r=1}^R(X_r-\bar X)^2}{R(R-1)}} .
\]
Eight of the ten SMC estimates were below their direct
counterparts. We report signed differences so that a pattern
of errors in one direction would be visible. The signed
gaps in Table~\ref{tab:direct-extra} are diagnostics.
Neither a small gap nor a small estimated standard error
is a proof that the implementation is unbiased.
\par

\subsection{Choosing settings under a fixed budget}
How reliable was the choice of survival target?
Consider HQC-3 with \(N=4096\) and \(\kappa=60\).
In Table~\ref{tab:grid}, \(30\%\) led \(50\%\) by about
\(0.22\) bits. In Table~\ref{tab:retest}, \(50\%\) led
\(30\%\) by about \(0.34\) bits. We calculated these differences
before rounding the entries. Both rounds use the same rule
for predicting a log lower bound at a fixed budget. A small
lead on one set of runs is a fragile basis for predicting
which choice will perform best on the next.
\par

{\setlength{\tabcolsep}{9pt}\begin{table}[tb]
\caption{Predicted log lower bounds in the first round of
tuning, before the independent retest. Each entry averages
two predictions, each based on six runs. The columns vary
the target survival fraction \(\tau\). Bold type marks the
largest prediction within each parameter set. No entry
carries a confidence guarantee.}
\label{tab:grid}
\centering
\small
\begin{tabular}{@{}lrrrrr@{}}
\toprule
 & \(N\) & \(\kappa\) & \(15\%\) & \(30\%\) & \(50\%\)\\
\midrule
HQC-1 & 4096 & 15 & \(-122.32\) & \(-121.51\) & \(-121.49\)\\
 &  & 30 & \(-121.63\) & \(-121.49\) & \(-120.99\)\\
 &  & 60 & \(-121.19\) & \(-120.77\) & \(-121.11\)\\
 & 8192 & 15 & \(-122.44\) & \(-121.35\) & \(-121.85\)\\
 &  & 30 & \(-121.05\) & \(-120.89\) & \(\mathbf{-120.54}\)\\
 &  & 60 & \(-120.94\) & \(-120.93\) & \(-120.89\)\\
 & 16384 & 15 & \(-121.21\) & \(-120.55\) & \(-121.06\)\\
 &  & 30 & \(-120.82\) & \(-121.11\) & \(-121.03\)\\
 &  & 60 & \(-121.26\) & \(-121.20\) & \(-121.00\)\\
\midrule
HQC-3 & 4096 & 15 & \(-177.51\) & \(-174.95\) & \(-173.67\)\\
 &  & 30 & \(-174.50\) & \(-173.74\) & \(-173.00\)\\
 &  & 60 & \(-173.57\) & \(\mathbf{-172.58}\) & \(-172.80\)\\
 & 8192 & 15 & \(-175.95\) & \(-173.64\) & \(-172.74\)\\
 &  & 30 & \(-173.30\) & \(-172.88\) & \(-172.73\)\\
 &  & 60 & \(-173.42\) & \(-172.59\) & \(-172.77\)\\
 & 16384 & 15 & \(-176.56\) & \(-173.44\) & \(-172.79\)\\
 &  & 30 & \(-172.98\) & \(-172.86\) & \(-172.72\)\\
 &  & 60 & \(-173.03\) & \(-172.68\) & \(-172.85\)\\
\midrule
HQC-5 & 4096 & 15 & \(-254.23\) & \(-239.51\) & \(-237.09\)\\
 &  & 30 & \(-243.81\) & \(-239.74\) & \(-231.54\)\\
 &  & 60 & \(-236.58\) & \(-230.94\) & \(-229.24\)\\
 & 8192 & 15 & \(-251.16\) & \(-239.30\) & \(-234.16\)\\
 &  & 30 & \(-240.07\) & \(-234.39\) & \(-231.82\)\\
 &  & 60 & \(-233.00\) & \(-229.64\) & \(\mathbf{-228.42}\)\\
 & 16384 & 15 & \(-243.86\) & \(-236.59\) & \(-233.55\)\\
 &  & 30 & \(-241.40\) & \(-233.06\) & \(-229.44\)\\
 &  & 60 & \(-231.82\) & \(-228.74\) & \(-229.26\)\\
\bottomrule
\end{tabular}
\end{table}
\par
}
{\setlength{\tabcolsep}{9pt}\begin{table}[tb]
\caption{New predictions for the finalists. Each entry uses
two new lists of thresholds and 16 runs per list.
Within each column the two HQC-5 settings use the same lists.
Bold type marks the setting taken to the formal experiment.}
\label{tab:retest}
\centering
\small
\begin{tabular}{@{}lrrrrr@{}}
\toprule
 & \(N\) & \(\kappa\) & \(15\%\) & \(30\%\) & \(50\%\)\\
\midrule
HQC-1 & 8192 & 30 & \(\mathbf{-121.03}\) & \(-121.19\) & \(-121.28\)\\
HQC-3 & 4096 & 60 & \(-173.24\) & \(-173.12\) & \(\mathbf{-172.77}\)\\
HQC-5 & 8192 & 60 & \(-232.64\) & \(-229.72\) & \(\mathbf{-229.35}\)\\
 & 16384 & 30 & \(-236.60\) & \(-231.67\) & \(-230.09\)\\
\bottomrule
\end{tabular}
\end{table}
\par
}
\subsection{Dependence and the cost of a confidence guarantee}
\begin{figure}[tb]
\centering
\def\traceOneAccept{%
(0.0196078,84.4547526) (0.0392157,77.7503255) (0.0588235,72.6210124) (0.0784314,68.5978190)
(0.0980392,64.6990560) (0.1176471,60.4770508) (0.1372549,57.3337402) (0.1568627,54.2872721)
(0.1764706,51.7832845) (0.1960784,49.7488607) (0.2156863,47.7963053) (0.2352941,46.2579753)
(0.2549020,44.4004720) (0.2745098,43.3051758) (0.2941176,41.8806152) (0.3137255,40.8433431)
(0.3333333,39.8137207) (0.3529412,38.4724121) (0.3725490,37.4832357) (0.3921569,36.5170898)
(0.4117647,35.5726725) (0.4313725,34.6486003) (0.4509804,33.7385254) (0.4705882,32.8417969)
(0.4901961,32.2746582) (0.5098039,31.4172363) (0.5294118,30.8535156) (0.5490196,30.3261719)
(0.5686275,29.5444336) (0.5882353,29.0333659) (0.6078431,28.5719401) (0.6274510,28.1162923)
(0.6470588,27.7109375) (0.6666667,27.2858887) (0.6862745,26.9654134) (0.7058824,26.7434896)
(0.7254902,26.3391113) (0.7450980,26.1529134) (0.7647059,25.9500326) (0.7843137,25.7218424)
(0.8039216,25.4918620) (0.8235294,25.2389323) (0.8431373,24.9526367) (0.8627451,24.6809082)
(0.8823529,24.3382975) (0.9019608,23.9291992) (0.9215686,23.4715983) (0.9411765,22.9472656)
(0.9607843,22.2675781) (0.9803922,21.3959961) (1.0000000,20.3141276)
}
\def\traceOneAncestors{%
(0.0196078,10.3003526) (0.0392157,9.8470573) (0.0588235,9.4553272) (0.0784314,9.1848753)
(0.0980392,8.8610869) (0.1176471,8.3966048) (0.1372549,8.2094534) (0.1568627,7.9772799)
(0.1764706,7.8201790) (0.1960784,7.7210992) (0.2156863,7.5999128) (0.2352941,7.5313815)
(0.2549020,7.3750394) (0.2745098,7.3487282) (0.2941176,7.2573878) (0.3137255,7.2191685)
(0.3333333,7.1699250) (0.3529412,7.0552824) (0.3725490,7.0112273) (0.3921569,6.9541963)
(0.4117647,6.8948178) (0.4313725,6.8201790) (0.4509804,6.7548875) (0.4705882,6.6865005)
(0.4901961,6.6724253) (0.5098039,6.5849625) (0.5294118,6.5698556) (0.5490196,6.5235620)
(0.5686275,6.4262648) (0.5882353,6.3923174) (0.6078431,6.3398500) (0.6274510,6.3037807)
(0.6470588,6.2479275) (0.6666667,6.1898246) (0.6862745,6.1292830) (0.7058824,6.1085245)
(0.7254902,6.0000000) (0.7450980,6.0000000) (0.7647059,5.9772799) (0.7843137,5.9307373)
(0.8039216,5.9068906) (0.8235294,5.8579810) (0.8431373,5.8073549) (0.8627451,5.7548875)
(0.8823529,5.6724253) (0.9019608,5.6147098) (0.9215686,5.5235620) (0.9411765,5.3923174)
(0.9607843,5.2479275) (0.9803922,5.0874628) (1.0000000,4.7548875)
}
\def\traceThreeAccept{%
(0.0049020,92.3292643) (0.0098039,88.0127360) (0.0147059,85.3990885) (0.0196078,83.0502116)
(0.0245098,81.3552246) (0.0294118,79.3320312) (0.0343137,77.9934082) (0.0392157,76.3584391)
(0.0441176,75.0172526) (0.0490196,74.0413005) (0.0539216,72.7645264) (0.0588235,71.4851074)
(0.0637255,70.5481771) (0.0686275,69.3126628) (0.0735294,68.0896403) (0.0784314,66.8763428)
(0.0833333,65.9835612) (0.0882353,65.1138916) (0.0931373,64.5240885) (0.0980392,63.6714681)
(0.1029412,62.8323975) (0.1078431,61.9897054) (0.1127451,61.1630859) (0.1176471,60.6066488)
(0.1225490,59.8194987) (0.1274510,59.2895101) (0.1323529,58.4944255) (0.1372549,57.9816081)
(0.1421569,57.4568278) (0.1470588,56.9527995) (0.1519608,56.4457194) (0.1568627,55.9426676)
(0.1617647,55.4580892) (0.1666667,54.9801432) (0.1715686,54.4921468) (0.1764706,53.9952799)
(0.1813725,53.5180257) (0.1862745,53.0468750) (0.1911765,52.5888672) (0.1960784,52.1309001)
(0.2009804,51.6622314) (0.2058824,51.2301432) (0.2107843,50.7819824) (0.2156863,50.3112793)
(0.2205882,49.8706868) (0.2254902,49.4554036) (0.2303922,49.2353516) (0.2352941,48.8110758)
(0.2401961,48.5841471) (0.2450980,48.3815918) (0.2500000,47.9524740) (0.2549020,47.5420329)
(0.2598039,47.3314616) (0.2647059,47.1205241) (0.2696078,46.7156169) (0.2745098,46.5049642)
(0.2794118,46.3064372) (0.2843137,45.9127604) (0.2892157,45.7085368) (0.2941176,45.5037842)
(0.2990196,45.3146159) (0.3039216,44.9277751) (0.3088235,44.5213623) (0.3137255,44.3426107)
(0.3186275,43.9632568) (0.3235294,43.7692871) (0.3284314,43.4121501) (0.3333333,43.2124430)
(0.3382353,42.8622233) (0.3431373,42.6566569) (0.3480392,42.5028483) (0.3529412,42.1255697)
(0.3578431,41.9455566) (0.3627451,41.7664795) (0.3676471,41.6044108) (0.3725490,41.4137370)
(0.3774510,41.0603841) (0.3823529,40.8870036) (0.3872549,40.7245280) (0.3921569,40.5473633)
(0.3970588,40.3868408) (0.4019608,40.2157389) (0.4068627,39.8793538) (0.4117647,39.7187907)
(0.4166667,39.5388997) (0.4215686,39.3875326) (0.4264706,39.2224528) (0.4313725,39.0551758)
(0.4362745,38.9026286) (0.4411765,38.7384033) (0.4460784,38.5851644) (0.4509804,38.4222412)
(0.4558824,38.2905680) (0.4607843,38.1325684) (0.4656863,37.9922282) (0.4705882,37.8467204)
(0.4754902,37.6899414) (0.4803922,37.5559489) (0.4852941,37.3986003) (0.4901961,37.2621257)
(0.4950980,37.1470947) (0.5000000,36.9912109) (0.5049020,36.8496501) (0.5098039,36.7152913)
(0.5147059,36.6026204) (0.5196078,36.4874268) (0.5245098,36.3647461) (0.5294118,36.2385661)
(0.5343137,36.1519368) (0.5392157,36.0246989) (0.5441176,35.9689941) (0.5490196,35.8393555)
(0.5539216,35.7820231) (0.5588235,35.6771647) (0.5637255,35.5797933) (0.5686275,35.5065918)
(0.5735294,35.4071452) (0.5784314,35.3479004) (0.5833333,35.2719320) (0.5882353,35.2055664)
(0.5931373,35.1421712) (0.5980392,35.0944417) (0.6029412,35.0463053) (0.6078431,35.0421956)
(0.6127451,34.9832357) (0.6176471,34.9918620) (0.6225490,34.9960124) (0.6274510,34.9818929)
(0.6323529,34.9652100) (0.6372549,34.9670817) (0.6421569,34.9971517) (0.6470588,35.0221354)
(0.6519608,35.0552572) (0.6568627,35.1129964) (0.6617647,35.1536458) (0.6666667,35.2379150)
(0.6715686,35.2714030) (0.6764706,35.3199056) (0.6813725,35.3386230) (0.6862745,35.3857829)
(0.6911765,35.4481201) (0.6960784,35.5249837) (0.7009804,35.5643717) (0.7058824,35.6062419)
(0.7107843,35.6777751) (0.7156863,35.7343750) (0.7205882,35.7346191) (0.7254902,35.7812500)
(0.7303922,35.8138835) (0.7352941,35.7914225) (0.7401961,35.8402507) (0.7450980,35.8393148)
(0.7500000,35.8218180) (0.7549020,35.8081462) (0.7598039,35.7745768) (0.7647059,35.7368978)
(0.7696078,35.6996663) (0.7745098,35.6694743) (0.7794118,35.5895589) (0.7843137,35.4762777)
(0.7892157,35.3918050) (0.7941176,35.2920329) (0.7990196,35.2095133) (0.8039216,35.1155599)
(0.8088235,34.9910075) (0.8137255,34.8857422) (0.8186275,34.7264404) (0.8235294,34.5680339)
(0.8284314,34.4304606) (0.8333333,34.2968343) (0.8382353,34.1394450) (0.8431373,33.9801432)
(0.8480392,33.8059896) (0.8529412,33.6333822) (0.8578431,33.4547933) (0.8627451,33.2364502)
(0.8676471,33.0558268) (0.8725490,32.8497721) (0.8774510,32.6168213) (0.8823529,32.3887939)
(0.8872549,32.1627197) (0.8921569,31.9250895) (0.8970588,31.6663818) (0.9019608,31.4195557)
(0.9068627,31.1583252) (0.9117647,30.8754883) (0.9166667,30.5636393) (0.9215686,30.2745768)
(0.9264706,29.9831950) (0.9313725,29.6598714) (0.9362745,29.3257243) (0.9411765,28.9578451)
(0.9460784,28.5985107) (0.9509804,28.1776123) (0.9558824,27.7604574) (0.9607843,27.2969157)
(0.9656863,26.8177083) (0.9705882,26.2762858) (0.9754902,25.6699626) (0.9803922,25.0459798)
(0.9852941,24.3005371) (0.9901961,23.4420573) (0.9950980,22.4183350) (1.0000000,21.1442871)
}
\def\traceThreeAncestors{%
(0.0049020,10.7095147) (0.0098039,10.1202379) (0.0147059,9.7895336) (0.0196078,9.5097750)
(0.0245098,9.3128830) (0.0294118,9.0874628) (0.0343137,8.9425145) (0.0392157,8.7747871)
(0.0441176,8.6438562) (0.0490196,8.5410966) (0.0539216,8.4157418) (0.0588235,8.3037807)
(0.0637255,8.2191685) (0.0686275,8.1137422) (0.0735294,8.0056245) (0.0784314,7.9128893)
(0.0833333,7.8392038) (0.0882353,7.7615512) (0.0931373,7.7108064) (0.0980392,7.6293566)
(0.1029412,7.5660540) (0.1078431,7.5077946) (0.1127451,7.4429435) (0.1176471,7.3923174)
(0.1225490,7.3309169) (0.1274510,7.2900188) (0.1323529,7.2288187) (0.1372549,7.1898246)
(0.1421569,7.1497471) (0.1470588,7.0980321) (0.1519608,7.0552824) (0.1568627,7.0223678)
(0.1617647,6.9886847) (0.1666667,6.9541963) (0.1715686,6.9188632) (0.1764706,6.8826430)
(0.1813725,6.8454901) (0.1862745,6.8073549) (0.1911765,6.7813597) (0.1960784,6.7414670)
(0.2009804,6.7142455) (0.2058824,6.6724253) (0.2107843,6.6438562) (0.2156863,6.6147098)
(0.2205882,6.5698556) (0.2254902,6.5545889) (0.2303922,6.5235620) (0.2352941,6.4918531)
(0.2401961,6.4757334) (0.2450980,6.4594316) (0.2500000,6.4262648) (0.2549020,6.3923174)
(0.2598039,6.3750394) (0.2647059,6.3575520) (0.2696078,6.3219281) (0.2745098,6.3037807)
(0.2794118,6.2854022) (0.2843137,6.2667865) (0.2892157,6.2479275) (0.2941176,6.2288187)
(0.2990196,6.2094534) (0.3039216,6.1898246) (0.3088235,6.1497471) (0.3137255,6.1292830)
(0.3186275,6.1085245) (0.3235294,6.0874628) (0.3284314,6.0660892) (0.3333333,6.0443941)
(0.3382353,6.0223678) (0.3431373,6.0112273) (0.3480392,6.0000000) (0.3529412,5.9541963)
(0.3578431,5.9541963) (0.3627451,5.9307373) (0.3676471,5.9068906) (0.3725490,5.9068906)
(0.3774510,5.8826430) (0.3823529,5.8579810) (0.3872549,5.8579810) (0.3921569,5.8454901)
(0.3970588,5.8328900) (0.4019608,5.8201790) (0.4068627,5.8073549) (0.4117647,5.7813597)
(0.4166667,5.7813597) (0.4215686,5.7548875) (0.4264706,5.7414670) (0.4313725,5.7279205)
(0.4362745,5.7279205) (0.4411765,5.7004397) (0.4460784,5.7004397) (0.4509804,5.6724253)
(0.4558824,5.6724253) (0.4607843,5.6438562) (0.4656863,5.6438562) (0.4705882,5.6147098)
(0.4754902,5.6147098) (0.4803922,5.5849625) (0.4852941,5.5849625) (0.4901961,5.5545889)
(0.4950980,5.5545889) (0.5000000,5.5545889) (0.5049020,5.5235620) (0.5098039,5.4918531)
(0.5147059,5.4918531) (0.5196078,5.4918531) (0.5245098,5.4918531) (0.5294118,5.4594316)
(0.5343137,5.4594316) (0.5392157,5.4262648) (0.5441176,5.4262648) (0.5490196,5.4262648)
(0.5539216,5.3923174) (0.5588235,5.3923174) (0.5637255,5.3923174) (0.5686275,5.3575520)
(0.5735294,5.3575520) (0.5784314,5.3575520) (0.5833333,5.3219281) (0.5882353,5.3219281)
(0.5931373,5.3219281) (0.5980392,5.2854022) (0.6029412,5.2854022) (0.6078431,5.2479275)
(0.6127451,5.2479275) (0.6176471,5.2479275) (0.6225490,5.2094534) (0.6274510,5.2094534)
(0.6323529,5.2094534) (0.6372549,5.1699250) (0.6421569,5.1699250) (0.6470588,5.1292830)
(0.6519608,5.1292830) (0.6568627,5.1292830) (0.6617647,5.0874628) (0.6666667,5.0874628)
(0.6715686,5.0660892) (0.6764706,5.0443941) (0.6813725,5.0443941) (0.6862745,5.0000000)
(0.6911765,5.0000000) (0.6960784,5.0000000) (0.7009804,4.9541963) (0.7058824,4.9068906)
(0.7107843,4.9068906) (0.7156863,4.9068906) (0.7205882,4.8579810) (0.7254902,4.8579810)
(0.7303922,4.8073549) (0.7352941,4.8073549) (0.7401961,4.7548875) (0.7450980,4.7004397)
(0.7500000,4.7004397) (0.7549020,4.6724253) (0.7598039,4.6438562) (0.7647059,4.5849625)
(0.7696078,4.5849625) (0.7745098,4.5235620) (0.7794118,4.4594316) (0.7843137,4.4594316)
(0.7892157,4.4594316) (0.7941176,4.3923174) (0.7990196,4.3923174) (0.8039216,4.3923174)
(0.8088235,4.3219281) (0.8137255,4.3219281) (0.8186275,4.2479275) (0.8235294,4.2479275)
(0.8284314,4.2479275) (0.8333333,4.1699250) (0.8382353,4.1699250) (0.8431373,4.1699250)
(0.8480392,4.0874628) (0.8529412,4.0874628) (0.8578431,4.0874628) (0.8627451,4.0000000)
(0.8676471,4.0000000) (0.8725490,4.0000000) (0.8774510,4.0000000) (0.8823529,4.0000000)
(0.8872549,4.0000000) (0.8921569,4.0000000) (0.8970588,3.9068906) (0.9019608,3.9068906)
(0.9068627,3.9068906) (0.9117647,3.9068906) (0.9166667,3.9068906) (0.9215686,3.9068906)
(0.9264706,3.8073549) (0.9313725,3.8073549) (0.9362745,3.8073549) (0.9411765,3.8073549)
(0.9460784,3.8073549) (0.9509804,3.8073549) (0.9558824,3.8073549) (0.9607843,3.7004397)
(0.9656863,3.7004397) (0.9705882,3.7004397) (0.9754902,3.7004397) (0.9803922,3.7004397)
(0.9852941,3.7004397) (0.9901961,3.7004397) (0.9950980,3.5849625) (1.0000000,3.5849625)
}
\def\traceFiveAccept{%
(0.0037736,93.8750000) (0.0075472,89.8732096) (0.0113208,87.4764404) (0.0150943,84.5070801)
(0.0188679,82.4401042) (0.0226415,80.8367106) (0.0264151,79.1995036) (0.0301887,77.8138021)
(0.0339623,76.6690267) (0.0377358,75.7438558) (0.0415094,74.8236491) (0.0452830,73.6963704)
(0.0490566,72.7875977) (0.0528302,71.6842855) (0.0566038,70.8017985) (0.0603774,69.9135335)
(0.0641509,69.0470378) (0.0679245,68.1939697) (0.0716981,67.3120117) (0.0754717,66.4739176)
(0.0792453,65.8428548) (0.0830189,64.9929199) (0.0867925,64.1726888) (0.0905660,63.5475260)
(0.0943396,62.7306315) (0.0981132,62.1161296) (0.1018868,61.5390625) (0.1056604,60.9277344)
(0.1094340,60.3493652) (0.1132075,59.7673747) (0.1169811,59.1627604) (0.1207547,58.5841878)
(0.1245283,58.2007650) (0.1283019,57.8291829) (0.1320755,57.2606608) (0.1358491,56.8937174)
(0.1396226,56.4983724) (0.1433962,55.9539388) (0.1471698,55.5715739) (0.1509434,55.0336914)
(0.1547170,54.6542562) (0.1584906,54.1121419) (0.1622642,53.7642822) (0.1660377,53.2307129)
(0.1698113,52.8760173) (0.1735849,52.5120036) (0.1773585,52.1638590) (0.1811321,51.8242187)
(0.1849057,51.2977295) (0.1886792,50.9676107) (0.1924528,50.6194661) (0.1962264,50.2846273)
(0.2000000,49.9386393) (0.2037736,49.7694906) (0.2075472,49.4460856) (0.2113208,49.1024170)
(0.2150943,48.7779541) (0.2188679,48.2775472) (0.2226415,47.9645182) (0.2264151,47.6204020)
(0.2301887,47.3132324) (0.2339623,46.9827881) (0.2377358,46.6763509) (0.2415094,46.3673910)
(0.2452830,46.0434977) (0.2490566,45.7390951) (0.2528302,45.4257406) (0.2566038,45.1149902)
(0.2603774,44.8012288) (0.2641509,44.4915771) (0.2679245,44.1873372) (0.2716981,43.8972168)
(0.2754717,43.5885010) (0.2792453,43.2857259) (0.2830189,42.9959310) (0.2867925,42.7125244)
(0.2905660,42.4145101) (0.2943396,42.1228027) (0.2981132,41.8264567) (0.3018868,41.5275879)
(0.3056604,41.2447103) (0.3094340,40.9715169) (0.3132075,40.6984456) (0.3169811,40.4064941)
(0.3207547,40.1190186) (0.3245283,39.8399658) (0.3283019,39.5852865) (0.3320755,39.2898763)
(0.3358491,39.1537272) (0.3396226,38.8840332) (0.3433962,38.7610270) (0.3471698,38.6076253)
(0.3509434,38.4897461) (0.3547170,38.3494466) (0.3584906,38.2308350) (0.3622642,38.0933024)
(0.3660377,37.9559326) (0.3698113,37.6848958) (0.3735849,37.5536296) (0.3773585,37.2874756)
(0.3811321,37.1607259) (0.3849057,37.0297038) (0.3886792,36.8935140) (0.3924528,36.7556559)
(0.3962264,36.6456706) (0.4000000,36.5101725) (0.4037736,36.3817952) (0.4075472,36.2534587)
(0.4113208,35.9971924) (0.4150943,35.8799642) (0.4188679,35.7465413) (0.4226415,35.6213379)
(0.4264151,35.4929606) (0.4301887,35.3744303) (0.4339623,35.2360433) (0.4377358,35.1112467)
(0.4415094,34.9860026) (0.4452830,34.8693848) (0.4490566,34.7546794) (0.4528302,34.6356608)
(0.4566038,34.5048421) (0.4603774,34.3786621) (0.4641509,34.2643229) (0.4679245,34.1416423)
(0.4716981,34.0246582) (0.4754717,33.7831217) (0.4792453,33.6548258) (0.4830189,33.5359701)
(0.4867925,33.4187826) (0.4905660,33.3248698) (0.4943396,33.1988525) (0.4981132,33.0766195)
(0.5018868,32.9655762) (0.5056604,32.8374430) (0.5094340,32.7253418) (0.5132075,32.6147461)
(0.5169811,32.5053304) (0.5207547,32.3895671) (0.5245283,32.2818604) (0.5283019,32.1662191)
(0.5320755,32.0661621) (0.5358491,31.9641113) (0.5396226,31.8561198) (0.5433962,31.7518311)
(0.5471698,31.6489665) (0.5509434,31.5306396) (0.5547170,31.4259440) (0.5584906,31.3350830)
(0.5622642,31.2288005) (0.5660377,31.1130371) (0.5698113,31.0253092) (0.5735849,30.9184163)
(0.5773585,30.8297526) (0.5811321,30.7445068) (0.5849057,30.6384277) (0.5886792,30.5524089)
(0.5924528,30.4685059) (0.5962264,30.4227702) (0.6000000,30.3015137) (0.6037736,30.2415365)
(0.6075472,30.1503906) (0.6113208,30.1033936) (0.6150943,30.0332438) (0.6188679,30.0456136)
(0.6226415,29.9940186) (0.6264151,29.9482015) (0.6301887,29.8890381) (0.6339623,29.8941650)
(0.6377358,29.8301595) (0.6415094,29.8435465) (0.6452830,29.8048503) (0.6490566,29.8369548)
(0.6528302,29.7910970) (0.6566038,29.8368734) (0.6603774,29.8606771) (0.6641509,29.9107259)
(0.6679245,29.9370524) (0.6716981,30.0873617) (0.6754717,30.1942139) (0.6792453,30.2923177)
(0.6830189,30.4547119) (0.6867925,30.5017497) (0.6905660,30.6843669) (0.6943396,30.8340658)
(0.6981132,30.8408610) (0.7018868,31.0081380) (0.7056604,31.2393392) (0.7094340,31.3528239)
(0.7132075,31.5452067) (0.7169811,31.6818848) (0.7207547,31.8369954) (0.7245283,32.0401204)
(0.7283019,32.2005208) (0.7320755,32.3207601) (0.7358491,32.4592692) (0.7396226,32.5658773)
(0.7433962,32.7019450) (0.7471698,32.7375895) (0.7509434,32.9110921) (0.7547170,32.9371338)
(0.7584906,32.9627686) (0.7622642,33.0158691) (0.7660377,32.9835205) (0.7698113,32.9754232)
(0.7735849,33.0354818) (0.7773585,32.9520264) (0.7811321,32.9538167) (0.7849057,32.9140625)
(0.7886792,32.8122152) (0.7924528,32.7875977) (0.7962264,32.6962077) (0.8000000,32.6488851)
(0.8037736,32.5646973) (0.8075472,32.5131022) (0.8113208,32.4045410) (0.8150943,32.2758789)
(0.8188679,32.1663005) (0.8226415,32.0603841) (0.8264151,31.9167887) (0.8301887,31.8016764)
(0.8339623,31.6809082) (0.8377358,31.5498861) (0.8415094,31.4149984) (0.8452830,31.2813721)
(0.8490566,31.1450602) (0.8528302,30.9861247) (0.8566038,30.8194173) (0.8603774,30.6606852)
(0.8641509,30.5258382) (0.8679245,30.3672689) (0.8716981,30.2103271) (0.8754717,30.0372314)
(0.8792453,29.8578695) (0.8830189,29.6517334) (0.8867925,29.5153402) (0.8905660,29.2987467)
(0.8943396,29.1053467) (0.8981132,28.8996582) (0.9018868,28.7022705) (0.9056604,28.5061849)
(0.9094340,28.3022868) (0.9132075,28.0893962) (0.9169811,27.8656413) (0.9207547,27.6511230)
(0.9245283,27.3716227) (0.9283019,27.1555583) (0.9320755,26.9147949) (0.9358491,26.6534831)
(0.9396226,26.3705648) (0.9433962,26.0991211) (0.9471698,25.8257243) (0.9509434,25.5182292)
(0.9547170,25.2169189) (0.9584906,24.9090169) (0.9622642,24.5746663) (0.9660377,24.2125244)
(0.9698113,23.8598226) (0.9735849,23.4622803) (0.9773585,23.0762939) (0.9811321,22.6293132)
(0.9849057,22.1769613) (0.9886792,21.6709798) (0.9924528,21.1288656) (0.9962264,20.5274658)
(1.0000000,19.8913574)
}
\def\traceFiveAncestors{%
(0.0037736,11.8169836) (0.0075472,11.1867333) (0.0113208,10.8486229) (0.0150943,10.4604559)
(0.0188679,10.2276159) (0.0226415,10.0484869) (0.0264151,9.8641861) (0.0301887,9.7125270)
(0.0339623,9.5961898) (0.0377358,9.4898480) (0.0415094,9.3923174) (0.0452830,9.2784495)
(0.0490566,9.1947569) (0.0528302,9.0874628) (0.0566038,9.0056245) (0.0603774,8.9336907)
(0.0641509,8.8548684) (0.0679245,8.7813597) (0.0716981,8.7108064) (0.0754717,8.6366246)
(0.0792453,8.5849625) (0.0830189,8.5196363) (0.0867925,8.4512111) (0.0905660,8.4008794)
(0.0943396,8.3442959) (0.0981132,8.2946207) (0.1018868,8.2526654) (0.1056604,8.2045711)
(0.1094340,8.1598713) (0.1132075,8.1085245) (0.1169811,8.0660892) (0.1207547,8.0168083)
(0.1245283,7.9886847) (0.1283019,7.9541963) (0.1320755,7.9068906) (0.1358491,7.8703647)
(0.1396226,7.8517490) (0.1433962,7.8008999) (0.1471698,7.7681843) (0.1509434,7.7279205)
(0.1547170,7.7004397) (0.1584906,7.6653359) (0.1622642,7.6366246) (0.1660377,7.6073303)
(0.1698113,7.5849625) (0.1735849,7.5468945) (0.1773585,7.5313815) (0.1811321,7.4998459)
(0.1849057,7.4594316) (0.1886792,7.4429435) (0.1924528,7.4093909) (0.1962264,7.3923174)
(0.2000000,7.3663222) (0.2037736,7.3398500) (0.2075472,7.3128830) (0.2113208,7.2946207)
(0.2150943,7.2761244) (0.2188679,7.2384047) (0.2226415,7.2288187) (0.2264151,7.1996723)
(0.2301887,7.1699250) (0.2339623,7.1598713) (0.2377358,7.1395514) (0.2415094,7.1085245)
(0.2452830,7.0768156) (0.2490566,7.0552824) (0.2528302,7.0443941) (0.2566038,7.0112273)
(0.2603774,6.9886847) (0.2641509,6.9657843) (0.2679245,6.9541963) (0.2716981,6.9307373)
(0.2754717,6.9188632) (0.2792453,6.8948178) (0.2830189,6.8703647) (0.2867925,6.8454901)
(0.2905660,6.8201790) (0.2943396,6.8073549) (0.2981132,6.7813597) (0.3018868,6.7548875)
(0.3056604,6.7414670) (0.3094340,6.7142455) (0.3132075,6.7004397) (0.3169811,6.6865005)
(0.3207547,6.6724253) (0.3245283,6.6438562) (0.3283019,6.6293566) (0.3320755,6.6147098)
(0.3358491,6.5999128) (0.3396226,6.5849625) (0.3433962,6.5698556) (0.3471698,6.5698556)
(0.3509434,6.5545889) (0.3547170,6.5391588) (0.3584906,6.5235620) (0.3622642,6.5235620)
(0.3660377,6.5077946) (0.3698113,6.4918531) (0.3735849,6.4757334) (0.3773585,6.4757334)
(0.3811321,6.4594316) (0.3849057,6.4429435) (0.3886792,6.4262648) (0.3924528,6.4093909)
(0.3962264,6.3923174) (0.4000000,6.3923174) (0.4037736,6.3750394) (0.4075472,6.3750394)
(0.4113208,6.3575520) (0.4150943,6.3398500) (0.4188679,6.3398500) (0.4226415,6.3219281)
(0.4264151,6.3037807) (0.4301887,6.3037807) (0.4339623,6.2854022) (0.4377358,6.2854022)
(0.4415094,6.2667865) (0.4452830,6.2667865) (0.4490566,6.2479275) (0.4528302,6.2288187)
(0.4566038,6.2288187) (0.4603774,6.2288187) (0.4641509,6.2094534) (0.4679245,6.2094534)
(0.4716981,6.1898246) (0.4754717,6.1699250) (0.4792453,6.1699250) (0.4830189,6.1699250)
(0.4867925,6.1699250) (0.4905660,6.1292830) (0.4943396,6.1292830) (0.4981132,6.1292830)
(0.5018868,6.1085245) (0.5056604,6.1085245) (0.5094340,6.1085245) (0.5132075,6.0874628)
(0.5169811,6.0874628) (0.5207547,6.0874628) (0.5245283,6.0443941) (0.5283019,6.0443941)
(0.5320755,6.0443941) (0.5358491,6.0443941) (0.5396226,6.0443941) (0.5433962,6.0223678)
(0.5471698,6.0223678) (0.5509434,6.0000000) (0.5547170,6.0000000) (0.5584906,5.9772799)
(0.5622642,5.9772799) (0.5660377,5.9772799) (0.5698113,5.9541963) (0.5735849,5.9307373)
(0.5773585,5.9307373) (0.5811321,5.9307373) (0.5849057,5.9068906) (0.5886792,5.9068906)
(0.5924528,5.8826430) (0.5962264,5.8826430) (0.6000000,5.8826430) (0.6037736,5.8579810)
(0.6075472,5.8579810) (0.6113208,5.8579810) (0.6150943,5.8579810) (0.6188679,5.8328900)
(0.6226415,5.8073549) (0.6264151,5.8073549) (0.6301887,5.8073549) (0.6339623,5.8073549)
(0.6377358,5.8073549) (0.6415094,5.7813597) (0.6452830,5.7813597) (0.6490566,5.7548875)
(0.6528302,5.7548875) (0.6566038,5.7548875) (0.6603774,5.7279205) (0.6641509,5.7279205)
(0.6679245,5.7279205) (0.6716981,5.7004397) (0.6754717,5.7004397) (0.6792453,5.6724253)
(0.6830189,5.6438562) (0.6867925,5.6438562) (0.6905660,5.6147098) (0.6943396,5.6147098)
(0.6981132,5.5849625) (0.7018868,5.5849625) (0.7056604,5.5545889) (0.7094340,5.5545889)
(0.7132075,5.5235620) (0.7169811,5.4918531) (0.7207547,5.4594316) (0.7245283,5.4594316)
(0.7283019,5.4262648) (0.7320755,5.3923174) (0.7358491,5.3923174) (0.7396226,5.3575520)
(0.7433962,5.3219281) (0.7471698,5.2854022) (0.7509434,5.2479275) (0.7547170,5.2094534)
(0.7584906,5.1699250) (0.7622642,5.1292830) (0.7660377,5.1292830) (0.7698113,5.0874628)
(0.7735849,5.0443941) (0.7773585,4.9541963) (0.7811321,4.9068906) (0.7849057,4.8579810)
(0.7886792,4.8073549) (0.7924528,4.7004397) (0.7962264,4.6438562) (0.8000000,4.5235620)
(0.8037736,4.3923174) (0.8075472,4.3219281) (0.8113208,4.2479275) (0.8150943,4.1699250)
(0.8188679,4.0874628) (0.8226415,4.0000000) (0.8264151,3.9068906) (0.8301887,3.9068906)
(0.8339623,3.7004397) (0.8377358,3.7004397) (0.8415094,3.5849625) (0.8452830,3.5849625)
(0.8490566,3.4594316) (0.8528302,3.4594316) (0.8566038,3.4594316) (0.8603774,3.4594316)
(0.8641509,3.3219281) (0.8679245,3.3219281) (0.8716981,3.3219281) (0.8754717,3.3219281)
(0.8792453,3.3219281) (0.8830189,3.1699250) (0.8867925,3.1699250) (0.8905660,3.1699250)
(0.8943396,3.1699250) (0.8981132,3.1699250) (0.9018868,3.1699250) (0.9056604,3.1699250)
(0.9094340,3.1699250) (0.9132075,3.1699250) (0.9169811,3.0000000) (0.9207547,3.0000000)
(0.9245283,3.0000000) (0.9283019,3.0000000) (0.9320755,3.0000000) (0.9358491,3.0000000)
(0.9396226,3.0000000) (0.9433962,3.0000000) (0.9471698,3.0000000) (0.9509434,3.0000000)
(0.9547170,3.0000000) (0.9584906,3.0000000) (0.9622642,3.0000000) (0.9660377,3.0000000)
(0.9698113,3.0000000) (0.9735849,3.0000000) (0.9773585,3.0000000) (0.9811321,3.0000000)
(0.9849057,2.8073549) (0.9886792,2.8073549) (0.9924528,2.8073549) (0.9962264,2.8073549)
(1.0000000,2.8073549)
}

\begin{tikzpicture}[font=\small,x=4.5cm,
   one/.style={line width=0.95pt,blue!65!black},
   three/.style={line width=0.8pt,black,dash pattern=on 3pt off 2pt},
   five/.style={line width=1pt,red!65!black,dash pattern=on 0.9pt off 1.6pt}]
\begin{scope}[y=.033cm]
\node at (0.5,111) {Accepted moves (\%)};
\foreach \t in {0,20,...,100}{
  \draw[black!17] (0,\t)--(1,\t);
  \node[left] at (0,\t) {\t};
}
\draw[black!55] (0,100)--(0,0)--(1,0);
\draw[one] plot coordinates {\traceOneAccept};
\draw[three] plot coordinates {\traceThreeAccept};
\draw[five] plot coordinates {\traceFiveAccept};
\end{scope}
\begin{scope}[xshift=5.95cm,y=.275cm]
\node at (0.5,13.32) {Distinct ancestors};
\foreach \t/\v in {0/1,2/4,4/16,6/64,8/256,10/1024,12/4096}{
  \draw[black!17] (0,\t)--(1,\t);
  \node[left] at (0,\t) {\v};
}
\draw[black!55] (0,12)--(0,0)--(1,0);
\draw[one] plot coordinates {\traceOneAncestors};
\draw[three] plot coordinates {\traceThreeAncestors};
\draw[five] plot coordinates {\traceFiveAncestors};
\end{scope}
\foreach \offset in {0,5.95}{
  \begin{scope}[xshift=\offset cm,y=1cm]
  \foreach \u/\v in {0/0,.25/0.25,.5/0.5,.75/0.75,1/1}{
     \draw[black!55] (\u,0)--(\u,-.06);
     \node[below] at (\u,-.06) {\(\v\)};
  }
  \node at (.5,-.75) {Fraction of levels \(j/J\)};
  \end{scope}
}
\foreach \x/\sty/\nm in {.26/one/1,.99/three/3,1.72/five/5}{
   \draw[\sty] (\x,-1.28)--++(.18,0) node[right,black] {HQC-\nm};
}
\end{tikzpicture}
\caption{Progress through the formal runs of Table~\ref{tab:formal}.
Each point is a median over runs at the given level. Left,
the fraction of the \(5Ns\) attempted moves that met the
threshold. Right, the number of distinct initial slots with
at least one descendant after the update. Each step on the
right vertical axis multiplies the count by four.}
\label{fig:ancestry}
\end{figure}
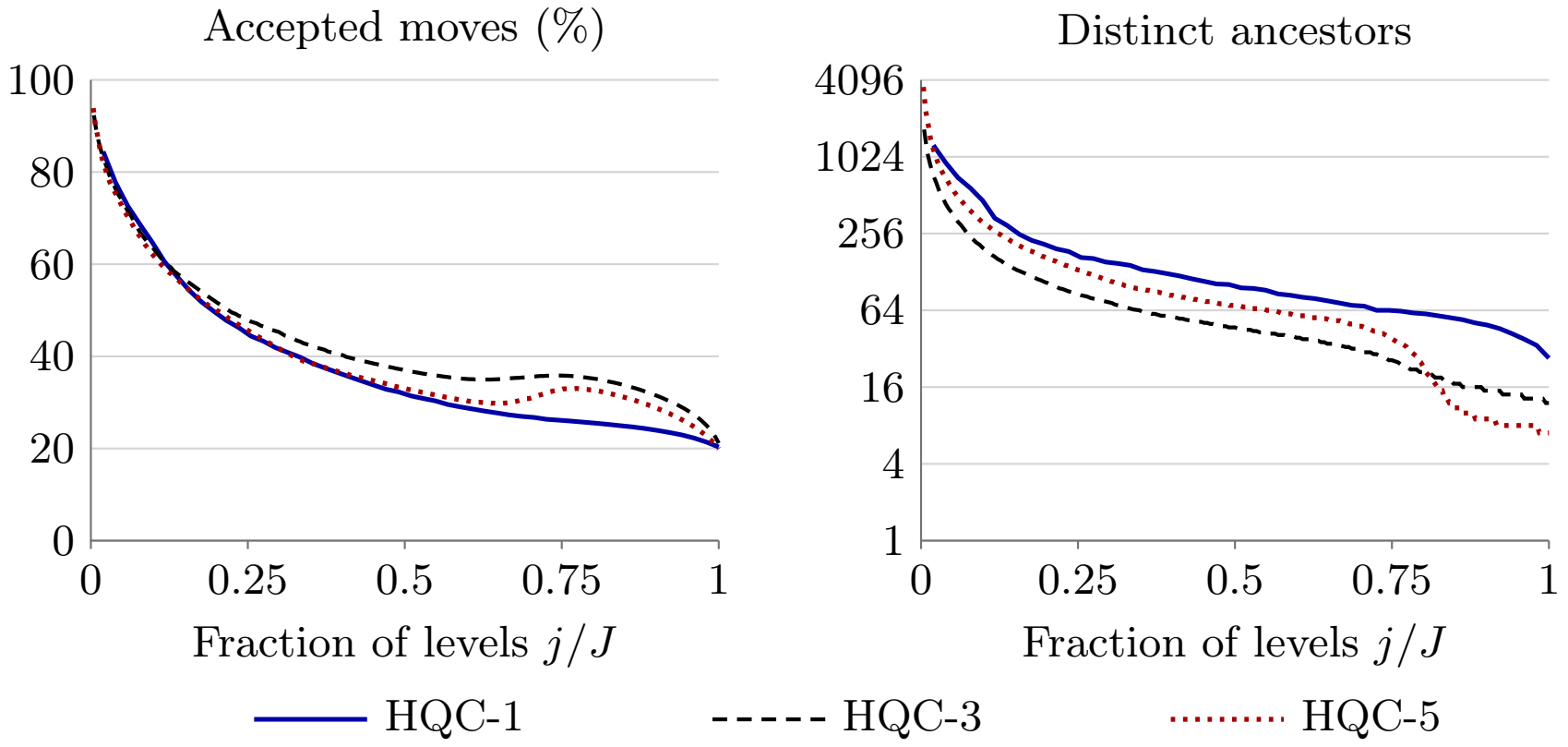
\par

The two panels of Figure~\ref{fig:ancestry} measure different
things. A successful swap changes the particle's state but
cannot give it a new ancestor. For example, at the last HQC-5
level about one proposed move in five was accepted in a typical
run. Yet the 8192 final particles came from as few as three
and at most twelve initial slots across the 79 runs.
Neither statistic alone measures how closely the surviving
particles resemble independent conditional draws.
\par

Why is the gap between the mean and the bound in
Table~\ref{tab:headline} larger than the penalty
\(\log_2(300)/R\)? The bound uses the geometric mean
\(M_{\mathrm{geo}}=(\prod_r X_r)^{1/R}\), which cannot exceed the arithmetic
mean \(\bar X\). When positive estimates differ greatly,
a few large terms can raise \(\bar X\) much more than \(M_{\mathrm{geo}}\).
Table~\ref{tab:gap} separates these two contributions before
rounding the results for display. For HQC-5 the difference
between the two means accounts for about \(0.49\) bits of
the gap, nearly five times the cost of the confidence penalty.
\par

\begin{table}[tb]
\caption{Formal joint runs with no permutation. CPU hours
exclude training. Share is the largest run output divided
by the sum of all outputs. The last two columns add to the
log gap between the point estimate and the bound, in bits,
up to rounding.}
\label{tab:gap}
\centering
\setlength{\tabcolsep}{7pt}
\begin{tabular}{@{}lrrrrr@{}}
\toprule
& \(R\) & CPU hours & Share & \(\log_2(\bar X/M_{\mathrm{geo}})\) & \(\log_2(300)/R\)\\
\midrule
HQC-1 & 401 & 39.75 & 1.44\% & 0.406 & 0.021\\
HQC-3 & 164 & 58.40 & 2.09\% & 0.150 & 0.050\\
HQC-5 & 79 & 76.23 & 4.88\% & 0.491 & 0.104\\
\bottomrule
\end{tabular}
\end{table}
\par

\subsection{Further joint runs for the fixed-layout comparisons}
{\setlength{\tabcolsep}{5pt}\begin{table}[!htbp]
\caption{Joint runs for the three fixed public permutations in
Table~\ref{tab:fixed-joint}. Hours exclude calibration. Share is
defined in Table~\ref{tab:gap}. The last two columns give the
median number of surviving ancestors and the median number of
incorrectly decoded messages at the final test.}
\label{tab:comparison-runs}
\centering
\begin{tabular}{@{}lrrrrrr@{}}
\toprule
& \(N\) & \(R\) & CPU hours & Share & Ancestors & Failures\\
\midrule
HQC-1 & 8192 & 379 & 31.73 & 0.47\% & 51 & 113\\
HQC-3 & 4096 & 160 & 80.65 & 1.17\% & 19 & 62.5\\
HQC-5 & 8192 & 78 & 154.40 & 2.81\% & 27 & 10\\
\bottomrule
\end{tabular}
\end{table}
\par
}
{\interlinepenalty=10000 All 617 runs in Table~\ref{tab:comparison-runs} gave positive
estimates. For HQC-5 with a fixed permutation the median number
of failures among the 8192 messages tested after the final
resampling and update was ten. The corresponding median in
the original order was 107. Why is \(10/107\) so different
from the ratio of about \(2^{-33}\) in Table~\ref{tab:fixed-joint}?
The two medians describe only the decoder test. To estimate
the overall DFR, each run multiplies its own final failure
fraction by \emph{all} its survival fractions. We then average
those products.
\par
}

\section{Variation across uniformly drawn cases}\label{supp:uniform}
\subsection{The distribution of the conditional estimates}
The study of uniformly drawn cases uses six groups of 64
cases each. Within a group, sort the 64 estimated conditional
DFRs in increasing order as \(d_0,\ldots,d_{63}\). To find the
quantile at fraction \(p\), locate \(63p\) in this list and
interpolate linearly between adjacent entries. For example,
the median is \((d_{31}+d_{32})/2\). We take logarithms only
after this interpolation. These quantiles describe the spread
of the estimates, which includes variation between simulation
runs as well as differences between cases.
\par

{\setlength{\tabcolsep}{2.5pt}\begin{table}[!htbp]
\caption{Conditional DFR estimates for 64 uniformly drawn cases
per row. The first five numbers are the base-two logarithms of
the indicated percentiles. Min and Max give the smallest and
largest log lower bounds in the row, rounded down. The 384
lower bounds have simultaneous 99\% coverage.}
\label{tab:quantile}
\centering
\begin{tabular}{@{}llrrrrrrr@{}}
\toprule
& & \multicolumn{5}{c}{Estimated DFR} & \multicolumn{2}{c}{Lower bounds}\\
\cmidrule(lr){3-7}\cmidrule(lr){8-9}
& Fixed & 5th & 25th & 50th & 75th & 95th & Min & Max\\
\midrule
HQC-1 & Key & \(-133.62\)&\(-130.90\)&\(-129.20\)&\(-127.14\)&\(-124.37\)&\(-137.40\)&\(-118.08\)\\
      & Tuple & \(-132.57\)&\(-131.62\)&\(-129.31\)&\(-127.60\)&\(-123.52\)&\(-135.51\)&\(-124.08\)\\
HQC-3 & Key & \(-200.79\)&\(-197.98\)&\(-195.69\)&\(-193.60\)&\(-190.09\)&\(-204.12\)&\(-183.87\)\\
      & Tuple & \(-199.96\)&\(-197.95\)&\(-194.89\)&\(-192.15\)&\(-187.66\)&\(-203.39\)&\(-184.01\)\\
HQC-5 & Key & \(-263.03\)&\(-261.53\)&\(-259.63\)&\(-257.42\)&\(-255.32\)&\(-265.93\)&\(-253.31\)\\
      & Tuple & \(-264.01\)&\(-261.33\)&\(-259.23\)&\(-257.48\)&\(-251.45\)&\(-268.00\)&\(-249.07\)\\
\bottomrule
\end{tabular}
\end{table}
\par
}
Why is the median for the HQC-1 keys in Table~\ref{tab:quantile}
so far below the overall estimate in Table~\ref{tab:headline}?
The identity \(Q=\E_K D_K(K)\) concerns a mean. In our sample
the median estimate was \(2^{-129.20}\), while the largest
was \(2^{-116.16}\), over 8000 times as large. That single
estimate supplied \(97.12\%\) of the sum of the 64 estimates.
Their arithmetic mean, about \(2^{-122.12}\), therefore depends
heavily on which keys we happened to draw. This example
illustrates why we use the separate joint experiment for
Table~\ref{tab:headline}.
\par

{\setlength{\tabcolsep}{5pt}\begin{table}[!htbp]
\caption{Computational cost and zero estimates for each group of
\(64\cdot64=4096\) runs. The range of list lengths \(J\) is over
the 64 cases. CPU hours exclude training. RSE is the median of
the 64 relative standard errors, each computed from one case's
64 outputs. The last two columns count zero outputs and the
cases with at least one zero output.}
\label{tab:zeros}
\centering
\begin{tabular}{@{}llrrrrr@{}}
\toprule
& Fixed & \(J\) & CPU hours & RSE & Zeros & Cases affected\\
\midrule
HQC-1 & Key & 49--57 & 49.36 & 5.05\% & 0 & 0\\
      & Tuple & 52--57 & 49.50 & 5.29\% & 0 & 0\\
HQC-3 & Key & 78--85 & 108.52 & 7.65\% & 0 & 0\\
      & Tuple & 76--86 & 108.68 & 8.05\% & 0 & 0\\
HQC-5 & Key & 104--111 & 225.36 & 13.44\% & 43 & 33\\
      & Tuple & 101--111 & 225.78 & 16.47\% & 139 & 57\\
\bottomrule
\end{tabular}
\end{table}
\par
}
{\interlinepenalty=10000 How did a run give zero? For one HQC-5 tuple, no particle in
one run reached its last threshold. This occurred at level 106
of 106 and concerned a different tuple from the one whose
calibration lost all particles. In the other 181 runs with zero output, at
least one particle reached the last threshold but the decoder
returned the correct message in all 4000 final tests. Without
the grouping in Theorem~\ref{thm:markov}, the product in
\eqref{eq:markov} would have vanished for 90 of the 128 HQC-5
cases in Table~\ref{tab:zeros}.
\par
}
\subsection{How stable are the rank comparisons?}
If \(\Sblk\) ranks the cases better than a competing summary,
does this depend on a few cases? Within each group of \(64\) cases,
we resample \(64\) cases uniformly with replacement while keeping each
case's summaries and DFR estimate together. We recompute average-tie ranks and Spearman
correlations for every draw, subtracting each competing summary's
correlation from that for \(\Sblk\). A positive difference favours
\(\Sblk\) under this criterion.
\par

We generate 10,000 such lists per group. If either ranking
is constant, its correlation is undefined. We count these
occurrences separately and report the 2.5th and 97.5th
percentiles of the defined differences. We hold each case's
simulation outputs fixed throughout. These ranges describe
sensitivity to the composition of our sample. They provide
no simultaneous coverage guarantee and do not account for how
the rankings might change with more simulation runs per case.
\par

{\setlength{\tabcolsep}{4pt}\begin{table}[!htbp]
\caption{Rank-correlation differences from Table~\ref{tab:ranks},
subtracting Total (\(\sum_{i,j}\Sigma_{ij}\)) from Block (\(\Sblk\))
before rounding. Each range gives the middle 95\% across 10,000
resamples with replacement.}
\label{tab:rank-diffs}
\centering
\begin{tabular}{@{}llrc@{}}
\toprule
 & Fixed & \(\Sblk\) minus Total & 95\% range\\
\midrule
HQC-1 & Key   & \(0.693\) & \([0.473,\,0.915]\)\\
      & Tuple & \(1.048\) & \([0.800,\,1.277]\)\\
HQC-3 & Key   & \(0.876\) & \([0.626,\,1.101]\)\\
      & Tuple & \(0.875\) & \([0.614,\,1.122]\)\\
HQC-5 & Key   & \(0.736\) & \([0.496,\,0.990]\)\\
      & Tuple & \(0.649\) & \([0.407,\,0.903]\)\\
\bottomrule
\end{tabular}
\end{table}
\par
}
Every resampled list gave defined correlations. Across all six groups
in Table~\ref{tab:rank-diffs}, the observed lead of \(\Sblk\) over
Total ranged from \(0.649\) to \(1.048\), and every middle 95\%
resampling range stayed strictly above \(+0.40\). A difference can exceed one
when the two correlations have opposite signs (as on HQC-1 tuples,
where Total gave \(-0.083\) and \(\Sblk\) gave \(0.965\)).
\par

We also evaluated three secondary summaries on the same \(384\)
unscreened cases: the full-ring error-weight variance \(\Stot\)
(including the \(n-Bb\) truncated coordinates), the root mean
square (RMS) of the off-diagonal block covariances
\[
 \left(\frac{1}{B(B-1)}\sum_{i\ne j}\Sigma_{ij}^2\right)^{1/2},
\]
and, for fixed encryption tuples, the standard deviation (SD)
of the \(B\) block means \(\eta_i\) (which is identically zero
for every fixed key).
\par

\newpage
{\setlength{\tabcolsep}{4.1pt}\begin{table}[!htbp]
\caption{Secondary summaries on the same \(384\) cases. Correlation is
the Spearman rank correlation with estimated DFR; Difference and Range
subtract each summary's correlation from that of \(\Sblk\) across 10,000
resamples with replacement. RMS refers to off-diagonal covariances and
SD to the block means.}
\label{tab:secondary}
\centering
\begin{tabular}{@{}lllrrc@{}}
\toprule
 & Fixed & Summary & Correlation & \(\Sblk\) minus & 95\% range\\
\midrule
HQC-1 & Key   & Full-ring variance & \(0.230\)  & \(0.693\) & \([0.473,\,0.915]\)\\
      &       & RMS                & \(0.786\)  & \(0.136\) & \([0.021,\,0.281]\)\\
      & Tuple & Full-ring variance & \(-0.083\) & \(1.048\) & \([0.800,\,1.277]\)\\
      &       & RMS                & \(0.832\)  & \(0.133\) & \([0.040,\,0.261]\)\\
      &       & SD                 & \(-0.049\) & \(1.014\) & \([0.780,\,1.234]\)\\
\addlinespace
HQC-3 & Key   & Full-ring variance & \(0.037\)  & \(0.876\) & \([0.626,\,1.101]\)\\
      &       & RMS                & \(0.865\)  & \(0.048\) & \([-0.052,\,0.157]\)\\
      & Tuple & Full-ring variance & \(0.029\)  & \(0.875\) & \([0.614,\,1.122]\)\\
      &       & RMS                & \(0.843\)  & \(0.060\) & \([-0.046,\,0.178]\)\\
      &       & SD                 & \(0.225\)  & \(0.679\) & \([0.398,\,0.961]\)\\
\addlinespace
HQC-5 & Key   & Full-ring variance & \(0.220\)  & \(0.736\) & \([0.496,\,0.990]\)\\
      &       & RMS                & \(0.744\)  & \(0.212\) & \([0.090,\,0.367]\)\\
      & Tuple & Full-ring variance & \(0.256\)  & \(0.651\) & \([0.409,\,0.906]\)\\
      &       & RMS                & \(0.744\)  & \(0.163\) & \([0.024,\,0.325]\)\\
      &       & SD                 & \(-0.126\) & \(1.032\) & \([0.765,\,1.275]\)\\
\bottomrule
\end{tabular}
\end{table}
\par
}
Computing the total variance over the full ring changed the rank
correlation by less than \(0.002\) in every group
(Table~\ref{tab:secondary}). The observed correlations for the
off-diagonal covariance RMS ranged from \(0.744\) to \(0.865\);
\(\Sblk\) exceeded RMS in all six groups, with middle 95\% resampling
ranges strictly above zero on HQC-1 and HQC-5 and spanning zero on
HQC-3. Block-mean SD correlated weakly (\(-0.126\) to \(0.225\)) on
uniform tuples, lagging \(\Sblk\) by \(0.679\) to \(1.032\).
\par

\newpage
\subsection{Numerical checks on the block statistics}
Can numerical error change the ranks? We checked all 384 cases
using a second way to compute the summaries. In~\eqref{eq:parity}
we fixed a set of size \(d\) and chose \(q\) positions at
random. We can exchange their roles. If we choose both sets
independently and uniformly, the size of their intersection
has the same distribution for every choice of the first set,
and likewise for the second. Now fix the \(q\) positions. To build a set of size \(d\),
give each position we include a factor \(-z\) if it belongs
to the fixed set and \(z\) otherwise. Each position we leave
out contributes \(1\). Thus the coefficient of \(z^d\) in
\[
       (1-z)^q(1+z)^{n-q}
\]
counts the sets of size \(d\) with even intersection minus
those with odd intersection. Dividing by \(\binom nd\) therefore
gives \(\psi_q(d)\). The check computes these coefficients
with integer arithmetic.
\par

For the second calculation we represented each block by a
vector of length \(n\), zero outside the block and one inside.
With a fixed encryption tuple we changed the ones to minus ones
at positions where \(e\) is one. These signs account for the
factors in~\eqref{eq:moments}. We summed the contributions at
each cyclic lag by convolution, using the fast Fourier transform.
Across the six groups, the largest absolute difference between
corresponding summaries from the two calculations was below
\(5\cdot10^{-10}\). Two values rounded differently at eight
decimal places, one variance over the whole ring for a key
and one variance over the retained positions for a tuple.
Neither difference changed any rank, including ties.
\par

\section{Complete Weak-Key and Weak-Ciphertext Tables}\label{supp:screened}

This appendix records the full per-instance diagnostics for the \(48\) keys evaluated in Section~\ref{sec:weak-keys} (Table~\ref{tab:weak-keys}) and the \(48\) encryption tuples evaluated in Section~\ref{sec:weak-rho} (Table~\ref{tab:weak-rho}), together with the paired conditional SMC estimates behind Figure~\ref{fig:paired}. Every conditional lower bound uses Theorem~\ref{thm:markov} with \(R=64\) runs partitioned into \(G=8\) groups of \(8\) runs and \(\delta=0.01/48\), certified from exact integer survivor and failure counts.

\begin{table}[p]
\caption{Complete weak-key and \(\Stot\) baseline results (all \(48\) instances; \(R=64\) runs, \(G=8, m_{\mathrm{grp}}=8\), \(\delta=0.01/48\)).}
\centering\scriptsize
\setlength{\tabcolsep}{3.2pt}
\begin{tabular}{@{}llrr rrrrrrr@{}}
\toprule
Set & Group & \# & Index & \(\Sblk\) & \(\Stot\) & \(J\) & Zeros & RSE & \(\log_2\bar X\) & \(\log_2 L_\delta\)\\
\midrule
HQC-1 & \(\Sblk\) & 1 & 54165562 & 109.74 & 3010.5 & 45 & 0 & 5.1\% & \(-107.74\) & \(-109.28\)\\
HQC-1 & \(\Sblk\) & 2 & 72155611 & 109.73 & 2982.6 & 46 & 0 & 5.3\% & \(-109.76\) & \(-111.31\)\\
HQC-1 & \(\Sblk\) & 3 & 98322778 & 106.63 & 2998.3 & 48 & 0 & 4.6\% & \(-113.80\) & \(-115.33\)\\
HQC-1 & \(\Sblk\) & 4 & 33317200 & 106.15 & 3001.8 & 47 & 0 & 4.4\% & \(-113.41\) & \(-114.95\)\\
HQC-1 & \(\Sblk\) & 5 & 22952354 & 106.07 & 2990.2 & 47 & 0 & 4.0\% & \(-111.67\) & \(-113.21\)\\
HQC-1 & \(\Sblk\) & 6 & 68214718 & 105.93 & 2975.8 & 47 & 0 & 3.8\% & \(-113.68\) & \(-115.22\)\\
HQC-1 & \(\Sblk\) & 7 & 9189136 & 105.86 & 2983.7 & 47 & 0 & 4.6\% & \(-113.22\) & \(-114.76\)\\
HQC-1 & \(\Sblk\) & 8 & 16456386 & 105.84 & 3016.0 & 45 & 0 & 5.8\% & \(-109.43\) & \(-110.97\)\\
HQC-1 & \(\Stot\) & 1 & 45332414 & 85.63 & 3052.7 & 54 & 0 & 5.5\% & \(-128.52\) & \(-130.07\)\\
HQC-1 & \(\Stot\) & 2 & 66383817 & 86.17 & 3048.4 & 54 & 0 & 5.1\% & \(-128.41\) & \(-129.95\)\\
HQC-1 & \(\Stot\) & 3 & 50824175 & 85.44 & 3046.2 & 54 & 0 & 6.1\% & \(-128.59\) & \(-130.14\)\\
HQC-1 & \(\Stot\) & 4 & 2339361 & 85.85 & 3044.5 & 54 & 0 & 5.0\% & \(-127.99\) & \(-129.53\)\\
HQC-1 & \(\Stot\) & 5 & 20862771 & 87.80 & 3044.4 & 53 & 0 & 6.8\% & \(-125.66\) & \(-127.22\)\\
HQC-1 & \(\Stot\) & 6 & 47304878 & 88.96 & 3043.9 & 52 & 0 & 6.4\% & \(-125.33\) & \(-126.89\)\\
HQC-1 & \(\Stot\) & 7 & 26920877 & 91.24 & 3043.6 & 51 & 0 & 6.0\% & \(-122.20\) & \(-123.75\)\\
HQC-1 & \(\Stot\) & 8 & 35523745 & 85.83 & 3043.4 & 54 & 0 & 3.7\% & \(-129.16\) & \(-130.70\)\\
HQC-3 & \(\Sblk\) & 1 & 25588192 & 174.26 & 6518.5 & 73 & 0 & 11.6\% & \(-173.99\) & \(-175.64\)\\
HQC-3 & \(\Sblk\) & 2 & 258056 & 173.28 & 6543.5 & 71 & 0 & 10.1\% & \(-172.57\) & \(-174.14\)\\
HQC-3 & \(\Sblk\) & 3 & 53415011 & 173.10 & 6538.4 & 75 & 0 & 8.4\% & \(-177.30\) & \(-178.86\)\\
HQC-3 & \(\Sblk\) & 4 & 9136669 & 173.08 & 6540.0 & 74 & 0 & 8.0\% & \(-175.07\) & \(-176.64\)\\
HQC-3 & \(\Sblk\) & 5 & 49928924 & 173.01 & 6528.7 & 73 & 0 & 13.6\% & \(-169.99\) & \(-171.59\)\\
HQC-3 & \(\Sblk\) & 6 & 60103843 & 172.96 & 6532.3 & 70 & 0 & 10.3\% & \(-167.96\) & \(-169.54\)\\
HQC-3 & \(\Sblk\) & 7 & 1906428 & 172.93 & 6540.5 & 73 & 0 & 7.5\% & \(-173.05\) & \(-174.63\)\\
HQC-3 & \(\Sblk\) & 8 & 53355814 & 172.90 & 6518.4 & 74 & 0 & 7.6\% & \(-176.78\) & \(-178.35\)\\
HQC-3 & \(\Stot\) & 1 & 61597961 & 153.34 & 6626.7 & 80 & 0 & 7.9\% & \(-190.91\) & \(-192.46\)\\
HQC-3 & \(\Stot\) & 2 & 32809216 & 150.06 & 6626.7 & 80 & 0 & 8.6\% & \(-190.63\) & \(-192.21\)\\
HQC-3 & \(\Stot\) & 3 & 71687106 & 146.39 & 6626.3 & 82 & 0 & 7.6\% & \(-196.96\) & \(-198.52\)\\
HQC-3 & \(\Stot\) & 4 & 80030372 & 149.78 & 6624.4 & 83 & 0 & 7.8\% & \(-193.76\) & \(-195.31\)\\
HQC-3 & \(\Stot\) & 5 & 7788240 & 152.50 & 6623.1 & 79 & 0 & 17.6\% & \(-187.85\) & \(-189.49\)\\
HQC-3 & \(\Stot\) & 6 & 77581615 & 145.28 & 6621.4 & 84 & 0 & 7.6\% & \(-196.95\) & \(-198.49\)\\
HQC-3 & \(\Stot\) & 7 & 74194396 & 146.81 & 6621.0 & 82 & 0 & 7.6\% & \(-195.80\) & \(-197.36\)\\
HQC-3 & \(\Stot\) & 8 & 77346714 & 145.29 & 6620.9 & 83 & 0 & 6.7\% & \(-196.95\) & \(-198.49\)\\
HQC-5 & \(\Sblk\) & 1 & 83145061 & 168.55 & 11012.7 & 99 & 0 & 13.9\% & \(-235.91\) & \(-237.56\)\\
HQC-5 & \(\Sblk\) & 2 & 24528287 & 166.71 & 10973.8 & 99 & 2 & 12.5\% & \(-244.07\) & \(-245.67\)\\
HQC-5 & \(\Sblk\) & 3 & 68109382 & 166.69 & 10957.1 & 99 & 0 & 17.2\% & \(-239.68\) & \(-241.35\)\\
HQC-5 & \(\Sblk\) & 4 & 77342688 & 166.67 & 11020.6 & 96 & 0 & 35.9\% & \(-233.98\) & \(-235.94\)\\
HQC-5 & \(\Sblk\) & 5 & 65778770 & 166.56 & 10993.1 & 99 & 0 & 12.2\% & \(-242.29\) & \(-243.90\)\\
HQC-5 & \(\Sblk\) & 6 & 2437915 & 166.44 & 11025.0 & 100 & 0 & 10.3\% & \(-243.14\) & \(-244.71\)\\
HQC-5 & \(\Sblk\) & 7 & 45665782 & 166.24 & 10993.2 & 98 & 0 & 11.5\% & \(-241.76\) & \(-243.34\)\\
HQC-5 & \(\Sblk\) & 8 & 71714455 & 166.19 & 10988.8 & 100 & 0 & 12.6\% & \(-244.05\) & \(-245.74\)\\
HQC-5 & \(\Stot\) & 1 & 92220363 & 150.91 & 11089.3 & 107 & 1 & 11.7\% & \(-258.89\) & \(-260.49\)\\
HQC-5 & \(\Stot\) & 2 & 81709078 & 149.27 & 11088.8 & 106 & 0 & 12.9\% & \(-257.70\) & \(-259.27\)\\
HQC-5 & \(\Stot\) & 3 & 82026266 & 150.48 & 11085.9 & 108 & 1 & 16.8\% & \(-258.70\) & \(-260.38\)\\
HQC-5 & \(\Stot\) & 4 & 38810607 & 150.83 & 11085.1 & 108 & 0 & 11.8\% & \(-256.89\) & \(-258.48\)\\
HQC-5 & \(\Stot\) & 5 & 48638539 & 150.86 & 11084.8 & 108 & 0 & 12.0\% & \(-258.69\) & \(-260.32\)\\
HQC-5 & \(\Stot\) & 6 & 90747316 & 149.51 & 11084.5 & 107 & 0 & 10.7\% & \(-259.85\) & \(-261.56\)\\
HQC-5 & \(\Stot\) & 7 & 99360531 & 147.41 & 11084.5 & 109 & 1 & 11.3\% & \(-262.27\) & \(-263.94\)\\
HQC-5 & \(\Stot\) & 8 & 45160173 & 148.54 & 11084.4 & 108 & 0 & 15.4\% & \(-260.87\) & \(-262.51\)\\
\bottomrule
\end{tabular}
\end{table}

\begin{table}[p]
\caption{Complete weak-ciphertext and \(\Sden\) baseline results (all \(48\) instances; \(R=64\) runs, \(G=8, m_{\mathrm{grp}}=8\), \(\delta=0.01/48\)).}
\centering\scriptsize
\setlength{\tabcolsep}{3.2pt}
\begin{tabular}{@{}llrr rrrrrrr@{}}
\toprule
Set & Group & \# & Index & \(\Sblk\) & \((c,\text{sp})\) & \(J\) & Zeros & RSE & \(\log_2\bar X\) & \(\log_2 L_\delta\)\\
\midrule
HQC-1 & \(\Sblk\) & 1 & 18696983 & 109.93 & (3,24) & 46 & 0 & 5.1\% & \(-108.96\) & \(-110.50\)\\
HQC-1 & \(\Sblk\) & 2 & 63473291 & 108.36 & (4,28) & 47 & 0 & 5.0\% & \(-110.30\) & \(-111.84\)\\
HQC-1 & \(\Sblk\) & 3 & 25810428 & 108.36 & (3,15) & 47 & 0 & 4.1\% & \(-110.74\) & \(-112.28\)\\
HQC-1 & \(\Sblk\) & 4 & 15194372 & 106.74 & (2,2) & 47 & 0 & 4.0\% & \(-112.59\) & \(-114.13\)\\
HQC-1 & \(\Sblk\) & 5 & 36698313 & 106.47 & (3,21) & 47 & 0 & 4.3\% & \(-113.44\) & \(-114.98\)\\
HQC-1 & \(\Sblk\) & 6 & 46567565 & 106.41 & (3,24) & 48 & 0 & 4.2\% & \(-114.51\) & \(-116.06\)\\
HQC-1 & \(\Sblk\) & 7 & 24771600 & 105.96 & (3,17) & 47 & 0 & 4.5\% & \(-115.16\) & \(-116.70\)\\
HQC-1 & \(\Sblk\) & 8 & 22997007 & 105.64 & (4,16) & 48 & 0 & 4.6\% & \(-114.59\) & \(-116.13\)\\
HQC-1 & \(\Sden\) & 1 & 65327262 & 89.95 & (8,26) & 52 & 0 & 4.6\% & \(-126.20\) & \(-127.74\)\\
HQC-1 & \(\Sden\) & 2 & 52598377 & 100.06 & (7,24) & 49 & 0 & 5.4\% & \(-116.12\) & \(-117.68\)\\
HQC-1 & \(\Sden\) & 3 & 32808703 & 89.19 & (7,26) & 54 & 0 & 4.8\% & \(-125.71\) & \(-127.26\)\\
HQC-1 & \(\Sden\) & 4 & 70637421 & 92.51 & (7,26) & 52 & 0 & 5.4\% & \(-123.13\) & \(-124.67\)\\
HQC-1 & \(\Sden\) & 5 & 11361727 & 89.15 & (7,27) & 52 & 0 & 6.1\% & \(-124.80\) & \(-126.35\)\\
HQC-1 & \(\Sden\) & 6 & 23562403 & 88.21 & (7,28) & 54 & 0 & 4.8\% & \(-126.92\) & \(-128.46\)\\
HQC-1 & \(\Sden\) & 7 & 39547976 & 92.67 & (7,28) & 52 & 0 & 5.3\% & \(-122.54\) & \(-124.09\)\\
HQC-1 & \(\Sden\) & 8 & 97162378 & 87.01 & (7,28) & 54 & 0 & 5.4\% & \(-128.64\) & \(-130.18\)\\
HQC-3 & \(\Sblk\) & 1 & 1947718 & 173.81 & (3,33) & 71 & 0 & 10.7\% & \(-167.95\) & \(-169.55\)\\
HQC-3 & \(\Sblk\) & 2 & 86753709 & 173.51 & (3,41) & 72 & 0 & 11.6\% & \(-174.68\) & \(-176.26\)\\
HQC-3 & \(\Sblk\) & 3 & 71130193 & 172.98 & (3,26) & 72 & 0 & 13.6\% & \(-169.30\) & \(-170.94\)\\
HQC-3 & \(\Sblk\) & 4 & 62750060 & 172.60 & (3,39) & 74 & 0 & 7.9\% & \(-177.40\) & \(-179.00\)\\
HQC-3 & \(\Sblk\) & 5 & 34249405 & 172.55 & (4,39) & 71 & 0 & 12.5\% & \(-170.51\) & \(-172.13\)\\
HQC-3 & \(\Sblk\) & 6 & 46684555 & 172.47 & (3,14) & 70 & 0 & 9.9\% & \(-169.77\) & \(-171.31\)\\
HQC-3 & \(\Sblk\) & 7 & 4907216 & 172.41 & (5,28) & 73 & 0 & 7.3\% & \(-174.92\) & \(-176.48\)\\
HQC-3 & \(\Sblk\) & 8 & 65734739 & 172.10 & (3,41) & 72 & 0 & 7.5\% & \(-177.39\) & \(-178.97\)\\
HQC-3 & \(\Sden\) & 1 & 2241 & 149.33 & (8,45) & 82 & 0 & 7.7\% & \(-194.58\) & \(-196.16\)\\
HQC-3 & \(\Sden\) & 2 & 2349850 & 149.88 & (7,26) & 83 & 0 & 7.5\% & \(-194.95\) & \(-196.51\)\\
HQC-3 & \(\Sden\) & 3 & 63157403 & 154.64 & (7,27) & 81 & 0 & 8.1\% & \(-191.82\) & \(-193.37\)\\
HQC-3 & \(\Sden\) & 4 & 50258158 & 152.03 & (7,30) & 79 & 0 & 6.7\% & \(-191.45\) & \(-193.00\)\\
HQC-3 & \(\Sden\) & 5 & 26391813 & 150.36 & (7,31) & 82 & 0 & 6.9\% & \(-195.02\) & \(-196.58\)\\
HQC-3 & \(\Sden\) & 6 & 1294984 & 155.27 & (7,32) & 80 & 0 & 6.9\% & \(-189.36\) & \(-190.92\)\\
HQC-3 & \(\Sden\) & 7 & 26906631 & 146.93 & (7,32) & 82 & 0 & 9.9\% & \(-193.73\) & \(-195.30\)\\
HQC-3 & \(\Sden\) & 8 & 60745211 & 146.54 & (7,33) & 82 & 0 & 8.3\% & \(-195.90\) & \(-197.50\)\\
HQC-5 & \(\Sblk\) & 1 & 49679044 & 167.06 & (3,39) & 98 & 0 & 22.0\% & \(-238.34\) & \(-240.02\)\\
HQC-5 & \(\Sblk\) & 2 & 67465829 & 166.75 & (3,54) & 95 & 1 & 30.7\% & \(-233.19\) & \(-235.08\)\\
HQC-5 & \(\Sblk\) & 3 & 62107981 & 166.71 & (3,50) & 99 & 0 & 11.2\% & \(-241.83\) & \(-243.45\)\\
HQC-5 & \(\Sblk\) & 4 & 59407950 & 166.71 & (4,28) & 97 & 0 & 25.5\% & \(-237.82\) & \(-239.68\)\\
HQC-5 & \(\Sblk\) & 5 & 45630316 & 166.53 & (3,15) & 99 & 0 & 17.5\% & \(-242.77\) & \(-244.40\)\\
HQC-5 & \(\Sblk\) & 6 & 93854032 & 166.46 & (3,10) & 98 & 0 & 20.7\% & \(-233.36\) & \(-235.17\)\\
HQC-5 & \(\Sblk\) & 7 & 87118587 & 166.12 & (3,24) & 98 & 2 & 11.9\% & \(-240.45\) & \(-242.00\)\\
HQC-5 & \(\Sblk\) & 8 & 56175374 & 165.91 & (3,23) & 98 & 0 & 15.9\% & \(-239.51\) & \(-241.09\)\\
HQC-5 & \(\Sden\) & 1 & 63353852 & 154.86 & (8,65) & 104 & 5 & 13.8\% & \(-255.27\) & \(-256.84\)\\
HQC-5 & \(\Sden\) & 2 & 48101376 & 155.15 & (7,29) & 106 & 4 & 10.3\% & \(-254.41\) & \(-256.02\)\\
HQC-5 & \(\Sden\) & 3 & 26714378 & 151.93 & (7,34) & 107 & 2 & 22.3\% & \(-252.02\) & \(-253.78\)\\
HQC-5 & \(\Sden\) & 4 & 90779767 & 156.31 & (7,34) & 105 & 2 & 11.6\% & \(-253.73\) & \(-255.31\)\\
HQC-5 & \(\Sden\) & 5 & 62911922 & 155.87 & (7,35) & 104 & 0 & 18.4\% & \(-252.79\) & \(-254.48\)\\
HQC-5 & \(\Sden\) & 6 & 59403154 & 152.24 & (7,36) & 105 & 3 & 13.8\% & \(-256.81\) & \(-258.50\)\\
HQC-5 & \(\Sden\) & 7 & 89763290 & 152.69 & (7,36) & 104 & 1 & 29.1\% & \(-255.19\) & \(-257.12\)\\
HQC-5 & \(\Sden\) & 8 & 96955137 & 152.62 & (7,36) & 105 & 2 & 22.0\% & \(-257.09\) & \(-259.05\)\\
\bottomrule
\end{tabular}
\end{table}

\begin{table}[p]
\caption{Paired conditional DFR point estimates (\(\log_2\) arithmetic mean over \(64\) runs each) behind Figure~\ref{fig:paired}.}
\centering\scriptsize
\begin{tabular}{@{}llrrrr@{}}
\toprule
Set & Instance & Index & Original & Fixed \(\pi_1\) & Change\\
\midrule
HQC-1 & Weak key \#1 & 54165562 & -107.74 & -130.57 & -22.83\\
HQC-1 & Weak key \#2 & 72155611 & -109.76 & -130.86 & -21.10\\
HQC-1 & Weak key \#3 & 98322778 & -113.80 & -130.77 & -16.97\\
HQC-1 & Weak key \#4 & 33317200 & -113.41 & -130.89 & -17.47\\
HQC-1 & Re-screened \#1 & 989807 & -127.46 & -130.60 & -3.15\\
HQC-1 & Re-screened \#2 & 720811 & -129.23 & -130.77 & -1.54\\
HQC-1 & Re-screened \#3 & 1469658 & -128.50 & -131.02 & -2.53\\
HQC-1 & Random key & --- & -128.43 & -130.96 & -2.53\\
HQC-1 & Weak ctxt \#1 & 18696983 & -108.96 & -130.89 & -21.93\\
HQC-3 & Weak key \#1 & 25588192 & -173.99 & -198.39 & -24.40\\
HQC-3 & Weak key \#2 & 258056 & -172.57 & -198.48 & -25.91\\
HQC-3 & Weak key \#3 & 53415011 & -177.30 & -198.68 & -21.38\\
HQC-3 & Weak key \#4 & 9136669 & -175.07 & -198.64 & -23.57\\
HQC-3 & Re-screened \#1 & 1949847 & -199.55 & -198.34 & +1.21\\
HQC-3 & Re-screened \#2 & 1444484 & -196.97 & -198.53 & -1.56\\
HQC-3 & Re-screened \#3 & 216266 & -194.70 & -198.32 & -3.61\\
HQC-3 & Random key & --- & -193.88 & -198.37 & -4.49\\
HQC-3 & Weak ctxt \#1 & 1947718 & -167.95 & -198.39 & -30.45\\
HQC-5 & Weak key \#1 & 83145061 & -235.91 & -261.95 & -26.03\\
HQC-5 & Weak key \#2 & 24528287 & -244.07 & -262.10 & -18.03\\
HQC-5 & Weak key \#3 & 68109382 & -239.68 & -262.28 & -22.60\\
HQC-5 & Weak key \#4 & 77342688 & -233.98 & -262.11 & -28.13\\
HQC-5 & Re-screened \#1 & 640077 & -261.93 & -261.92 & +0.01\\
HQC-5 & Re-screened \#2 & 1275773 & -259.81 & -261.90 & -2.09\\
HQC-5 & Re-screened \#3 & 1401350 & -259.89 & -262.63 & -2.74\\
HQC-5 & Random key & --- & -261.94 & -262.54 & -0.60\\
HQC-5 & Weak ctxt \#1 & 49679044 & -238.34 & -261.84 & -23.50\\
\bottomrule
\end{tabular}
\end{table}

\clearpage
\section{Storage and timing of coordinate permutations}\label{supp:timing}
The two fixed implementations use exactly the same permutation
for each parameter set. The table implementation stores two
lists of positions, one for each direction. Each list contains
\(Bb\) unsigned 16-bit integers. To produce one output byte,
the code looks up eight input positions, fetches the words
containing those positions and packs the eight bits. Storing
both lists takes \(4Bb\) bytes, or \(69\), \(140\) and \(225\)
KiB for HQC-1, HQC-3 and HQC-5. The network in
Section~\ref{sec:performance} instead stores which pairs to
exchange at each stage. Both storage counts exclude the
ordinary HQC code and working memory.
\par

For a given operation let \(T_0\) be the elapsed time of 128 calls
in the original layout and \(T_v\) the time of 128 calls with
variant \(v\) in the same batch. We compute
\[
        100\,\frac{T_v-T_0}{T_0}
\]
for each batch before taking any quantiles. For example, if the
two times are 10 and 11 milliseconds, that batch contributes
\(10\%\) regardless of what happened in other batches.
This pairing matters because changes in machine speed can
affect all variants. Balancing the execution order also gives
each variant the same number of turns in each position.
\par

Each of the two KEM series used each of the six possible orders
of its three implementations six times per operation. The PKE
experiment used all \(5!=120\) orders of its five implementations
once per operation. For comparison across batches we give the
25th and 75th percentiles, using linear interpolation at positions
\(0.25(m-1)\) and \(0.75(m-1)\) in a sorted list of \(m\)
measurements indexed from zero. These endpoints describe
variation on one machine. They give no confidence guarantee
for the overhead on a different machine.
\par

{\setlength{\tabcolsep}{6pt}\begin{table}[!htbp]
\caption{Variation in KEM overhead across batches. Each pair gives
the lower and upper quartiles of the percentage increase in elapsed
time for the corresponding operation in Table~\ref{tab:timings}.}
\label{tab:kem-quartiles}
\centering
\begin{tabular}{@{}llrrr@{}}
\toprule
& Operation & Fixed network & Fresh tables & Fresh swaps\\
\midrule
HQC-1 & Encapsulate & 8.02--10.25 & 159.83--166.32 & 129.41--134.26\\
      & Decapsulate & 6.72--8.67 & 91.60--93.86 & 61.29--64.60\\
HQC-3 & Encapsulate & 6.46--8.05 & 149.18--151.43 & 125.74--130.14\\
      & Decapsulate & 5.61--7.40 & 92.77--96.28 & 61.85--64.23\\
HQC-5 & Encapsulate & 4.67--6.33 & 118.99--122.82 & 95.63--99.45\\
      & Decapsulate & 4.17--5.41 & 77.04--78.34 & 49.71--51.36\\
\bottomrule
\end{tabular}
\end{table}
\par
}
{\setlength{\tabcolsep}{3.3pt}\begin{table}[!htbp]
\caption{Lower and upper quartiles of the PKE overheads in
Table~\ref{tab:timings}. Each interval describes the middle half of
the 120 percentage increases for one operation and implementation.}
\label{tab:pke-quartiles}
\centering
\begin{tabular}{@{}llrrrr@{}}
\toprule
& & \multicolumn{2}{c}{Fixed} & \multicolumn{2}{c}{Fresh}\\
\cmidrule(lr){3-4}\cmidrule(lr){5-6}
& Operation & Network & Tables & Tables & Swaps\\
\midrule
HQC-1 & Encrypt & 12.57--12.92 & 52.54--53.85 & 202.99--207.83 & 164.87--169.08\\
      & Decrypt & 14.86--15.08 & 63.68--65.06 & 279.39--285.23 & 198.16--202.43\\
HQC-3 & Encrypt & 10.72--10.92 & 45.10--45.49 & 184.51--185.03 & 158.37--158.90\\
      & Decrypt & 15.91--16.12 & 68.20--68.50 & 333.87--334.93 & 235.69--236.70\\
HQC-5 & Encrypt & 7.79--8.12 & 34.52--35.03 & 141.16--142.21 & 122.45--123.55\\
      & Decrypt & 11.65--11.90 & 51.90--53.00 & 262.34--264.07 & 184.07--185.29\\
\bottomrule
\end{tabular}
\end{table}
\par
}
{\interlinepenalty=10000 The PKE experiment recorded both elapsed time and the CPU
time consumed by the benchmarking thread. Using the latter
excludes time when the thread was waiting to run. Recomputing
all 24 median percentage increases in Table~\ref{tab:timings}
with CPU time changed none by more than \(0.11\) percentage
points. We timed encryption and decryption separately
for all 230,400 round trips. Outside the timed intervals, we
checked that every recovered message matched the one sent.
\par
}

\fi

\begin{thebibliography}{10}
\providecommand{\url}[1]{\texttt{#1}}
\providecommand{\urlprefix}{URL }
\providecommand{\doi}[1]{https://doi.org/#1}

\bibitem{HQCCodes2024}
Aguilar-Melchor, C., Aragon, N., Deneuville, J.C., Gaborit, P., Lacan, J.,
  Z{\'e}mor, G.: Efficient error-correcting codes for the {HQC} post-quantum
  cryptosystem. Designs, Codes and Cryptography  \textbf{92},  4511--4530
  (2024). \doi{10.1007/s10623-024-01507-6}

\bibitem{OriginalHQC2018}
Aguilar-Melchor, C., Blazy, O., Deneuville, J.C., Gaborit, P., Z{\'e}mor, G.:
  Efficient encryption from random quasi-cyclic codes. IEEE Transactions on
  Information Theory  \textbf{64}(5),  3927--3943 (2018).
  \doi{10.1109/TIT.2018.2804444}

\bibitem{NIST2025}
Alagic, G., Bros, M., Ciadoux, P., Cooper, D., Dang, Q., Dang, T., Kelsey, J.,
  Lichtinger, J., Liu, Y.K., Miller, C., Moody, D., Peralta, R., Perlner, R.,
  Robinson, A., Silberg, H., Smith-Tone, D., Waller, N.: Status report on the
  fourth round of the {NIST} post-quantum cryptography standardization process.
  NIST IR~8545, National Institute of Standards and Technology (2025).
  \doi{10.6028/NIST.IR.8545}

\bibitem{Annechini2026}
Annechini, A., Barenghi, A., Pelosi, G.: On the decoding failure rate of {HQC}.
  In: 2026 IEEE International Symposium on Information Theory (ISIT). pp.~1--6.
  IEEE (2026). \doi{10.1109/ISIT62367.2026.11654110}

\bibitem{AuBeck2001}
Au, S.K., Beck, J.L.: Estimation of small failure probabilities in high
  dimensions by subset simulation. Probabilistic Engineering Mechanics
  \textbf{16}(4),  263--277 (2001). \doi{10.1016/S0266-8920(01)00019-4}

\bibitem{Baldi2025}
Baldi, M., Bitzer, S., Lilla, N., Santini, P.: {HQC} beyond the {BSC}: Towards
  error structure-aware decoding. In: Code-Based Cryptography -- CBCrypto 2024.
  pp. 1--24. LNCS, Springer (2025). \doi{10.1007/978-3-031-90229-1_1}

\bibitem{Ballandras2026}
Ballandras, M., Orfila, J.B., Tap, S.: Concrete estimation of correctness and
  {IND-CPA-D} security for {FHE} via rare event simulation. Cryptology ePrint
  Archive, Paper 2026/610 (2026), \url{https://eprint.iacr.org/2026/610}

\bibitem{Benes1964}
Bene{\v{s}}, V.E.: Optimal rearrangeable multistage connecting networks. Bell
  System Technical Journal  \textbf{43}(4),  1641--1656 (1964).
  \doi{10.1002/j.1538-7305.1964.tb04103.x}

\bibitem{Bitzer2026}
Bitzer, S., Deneuville, J.C., Munisamy, E., Purtipli, B., Ritterhoff, S.,
  Wachter-Zeh, A.: {HQC} beyond the standard: Ciphertext compression and
  refined {DFR} analysis. In: Advances in Cryptology -- EUROCRYPT 2026. LNCS,
  vol. 16546, pp. 544--574. Springer (2026). \doi{10.1007/978-3-032-25333-0_19}

\bibitem{Bombar2025}
Bombar, M., Resch, N., Wiedijk, E.: On the independence assumption in
  quasi-cyclic code-based cryptography. In: 2025 IEEE International Symposium
  on Information Theory (ISIT). pp.~1--6. IEEE (2025).
  \doi{10.1109/ISIT63088.2025.11195347}

\bibitem{Cerou2012}
C{\'e}rou, F., Del~Moral, P., Furon, T., Guyader, A.: Sequential {Monte Carlo}
  for rare event estimation. Statistics and Computing  \textbf{22}(3),
  795--808 (2012). \doi{10.1007/s11222-011-9231-6}

\bibitem{DauChopin2022}
Dau, H.D., Chopin, N.: Waste-free sequential {Monte Carlo}. Journal of the
  Royal Statistical Society, Series B  \textbf{84}(1),  114--148 (2022).
  \doi{10.1111/rssb.12475}

\bibitem{DelMoral2004}
Del~Moral, P.: Feynman--Kac Formulae: Genealogical and Interacting Particle
  Systems with Applications. Springer (2004). \doi{10.1007/978-1-4684-9393-1}

\bibitem{FO1999}
Fujisaki, E., Okamoto, T.: Secure integration of asymmetric and symmetric
  encryption schemes. In: Advances in Cryptology -- CRYPTO '99. LNCS,
  vol.~1666, pp. 537--554. Springer (1999). \doi{10.1007/3-540-48405-1_34}

\bibitem{Furon2009}
Furon, T., P{\'e}rez-Freire, L., Guyader, A., C{\'e}rou, F.: Estimating the
  minimal length of {Tardos} code. In: Information Hiding. LNCS, vol.~5806, pp.
  176--190. Springer (2009). \doi{10.1007/978-3-642-04431-1_13}

\bibitem{Guan2026}
Guan, C., Luo, L., Jiang, H., Hou, J., Yu, T., Wang, H., Li, K., Qu, L.:
  Compact {HQC} with new (un)balance. Cryptology ePrint Archive, Paper 2026/461
  (2026), \url{https://eprint.iacr.org/2026/461}

\bibitem{GuoJohansson2020}
Guo, Q., Johansson, T.: A new decryption failure attack against {HQC}. In:
  Advances in Cryptology -- ASIACRYPT 2020, Part I. LNCS, vol. 12491, pp.
  353--382. Springer (2020). \doi{10.1007/978-3-030-64837-4_12}

\bibitem{GJS2016}
Guo, Q., Johansson, T., Stankovski, P.: A key recovery attack on {MDPC} with
  {CCA} security using decoding errors. In: Advances in Cryptology -- ASIACRYPT
  2016. LNCS, vol. 10031, pp. 789--815. Springer (2016).
  \doi{10.1007/978-3-662-53887-6_29}

\bibitem{HHK2017}
Hofheinz, D., H{\"o}velmanns, K., Kiltz, E.: A modular analysis of the
  {Fujisaki--Okamoto} transformation. In: Theory of Cryptography -- TCC 2017.
  LNCS, vol. 10677, pp. 341--371. Springer (2017).
  \doi{10.1007/978-3-319-70500-2_12}

\bibitem{HQC51}
{HQC Team}: {Hamming Quasi-Cyclic (HQC)} (2026),
  \url{https://pqc-hqc.org/doc/hqc_specifications_v5.1.pdf}, version 5.1, 9
  November 2026

\bibitem{HQCref}
{HQC Team}: {HQC} reference implementation, release {v5.1.0} (2026),
  \url{https://gitlab.com/pqc-hqc/hqc/-/tree/v5.1.0}, commit
  \texttt{06567ccbad10}

\bibitem{JangKwon2026}
Jang, J., Kwon, D.: Finite-sample lower confidence bounds on {HQC} decryption
  failure rates via multilevel splitting. Cryptology ePrint Archive, Paper
  2026/3423 (2026), \url{https://eprint.iacr.org/2026/3423}

\bibitem{Mesnard2026}
Mesnard, A., Tillich, J.P., Vasseur, V.: The syndrome weight distribution in
  quasi-cyclic codes, applications to {BIKE} and {HQC}. In: Post-Quantum
  Cryptography -- PQCrypto 2026. LNCS, vol. 16491, pp. 156--187. Springer
  (2026). \doi{10.1007/978-3-032-22695-2_6}

\bibitem{Zuev2012}
Zuev, K.M., Beck, J.L., Au, S.K., Katafygiotis, L.S.: {Bayesian} post-processor
  and other enhancements of subset simulation for estimating failure
  probabilities in high dimensions. Computers \& Structures  \textbf{92--93},
  283--296 (2012). \doi{10.1016/j.compstruc.2011.10.017}

\end{thebibliography}
\end{document}